\documentclass[aps,prx,twocolumn,superscriptaddress,longbibliography,floatfix]{revtex4-2}
\usepackage{amsmath,amssymb,graphicx,bm,xcolor,dsfont}
\usepackage[colorlinks=true,linkcolor=blue,citecolor=blue,urlcolor=blue]{hyperref}
\newcommand{\ii}{\mathrm{i}}
\newcommand{\YCOB}{YCu$_3$(OH)$_6$Br$_2$[Br$_x$(OH)$_{1-x}$]}
\newcommand{\HS}{ZnCu$_3$(OH)$_6$Cl$_2$}
\newcommand{\ZnB}{Cu$_3$Zn(OH)$_6$FBr}
\makeatletter
\def\l@f@section{\addpenalty{\@secpenalty}\addvspace{0.8em plus\p@}}
\makeatother
\begin{document}
\title{Spin--orbit coupling, stacking and disorder in kagome Dirac spin liquid candidates: tests in herbertsmithite, yttrium bromide and Zn-barlowite}

\author{Yasir Iqbal}
\email{yiqbal@physics.iitm.ac.in}
\affiliation{Department of Physics, Indian Institute of Technology Madras, Chennai 600036, India}

\begin{abstract}
Power-law specific heats and neutron continua underpin many spin-liquid candidates, but whether such data single out the
kagome Dirac spin liquid depends, as we show, on crystal symmetry. Because spin--orbit coupling ties every lattice rotation
to a spin rotation, it reaches only a few operators of the Dirac theory, as do stacking and disorder. These operators confine
the clean liquid's low-energy weight to $\Gamma$ and $M$ and leave it a single allowed spinon mass, a quantum spin Hall mass,
which on a fixed mean-field state a weak field closes only along c. Stacking preserves both constraints unless this mass is
small, since at illustrative tunneling amplitudes it gaps each plane before the planes order. In \YCOB{}, conical neutron
continua and a field-induced linear specific heat have been read as Dirac spinons. Yet the neutron weight lies on six momenta
where the clean liquid has none and disordered free spinons form no peaks, and the linear term, 7--15 times below the
free-Dirac value, leaves only a small part of the spectral weight Dirac-like. Nor does field direction decide the mass, since
one crystal shows the same specific heat for both directions within 2--3\%, which alone excludes no mass, while
nanocalorimetry finds an in-plane excess, opposite to the c-axis term it predicts. Neither signature therefore requires Dirac
spinons. The nearest alternative, a Y-kapellasite antiferromagnet, reproduces the relative peak intensities but gives too
little specific heat and, at face value, too weak a first-zone peak, so the ground state remains unidentified. In
herbertsmithite the mass at its ESR value makes the in-plane oxygen Knight shift flatter in temperature than measured, while
free spinons with interlayer Cu or kagome Zn miss the gapless response. Nuclear relaxation in both field directions would
test this mass directly in either material.
\end{abstract}

\maketitle
\begin{figure*}
\includegraphics[width=\textwidth]{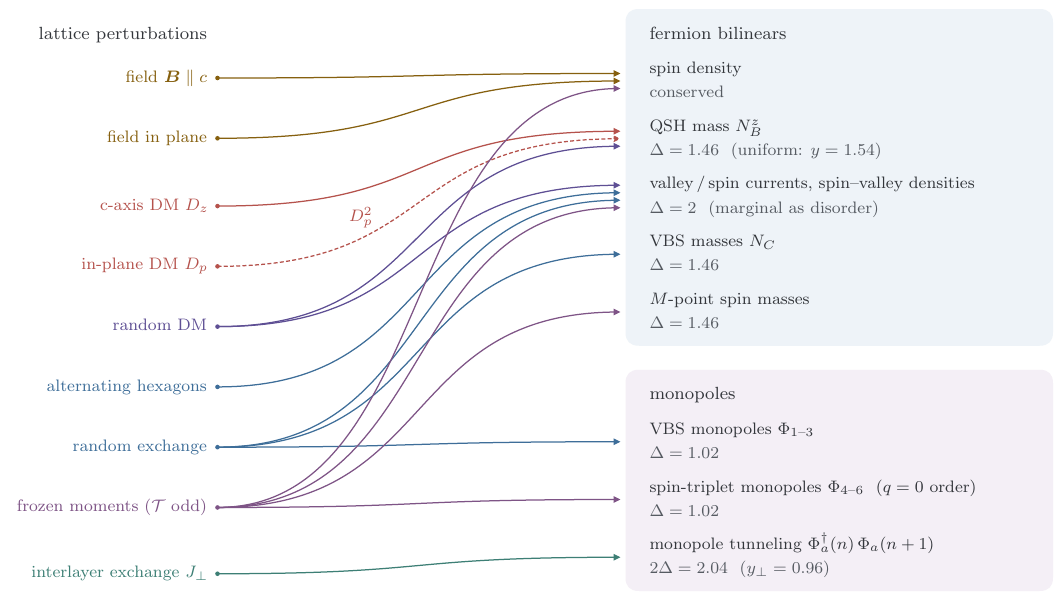}
\caption{The perturbations present in the materials reach the operators of the kagome Dirac spin liquid shown here.
Each line connects a perturbation to the operators it reaches at lowest order, and dashed lines indicate second order.
The dimensions are the large-$N_f$ values. The renormalization-group (RG) eigenvalue is $3-\Delta$ for a uniform
coupling and $4-2\Delta$ for a static random coupling.}
\label{fig:opmap}
\end{figure*}

\tableofcontents
\section{Introduction}
\label{sec:intro}

The spin-1/2 Heisenberg antiferromagnet on the kagome lattice has resisted a definitive solution for more than three
decades. Among the proposed ground states, the gapless U(1) Dirac spin liquid (DSL)~\cite{Hastings2000,Ran2007,Hermele2008}
has gained support from variational Monte Carlo~\cite{Iqbal2013,Iqbal2014,Iqbal2021} and density-matrix renormalization
group~\cite{He2017} studies. More recent neural-network states find correlations consistent with its monopole
multiplet~\cite{Sun2026} and a triplet gap that extrapolates to zero~\cite{Raikos2026}, and infinite tensor networks
indicate a stable gapless spin liquid~\cite{Zhang2026TN}. He \textit{et al.} name the gapped $\mathbb{Z}_2$ spin liquid, which earlier DMRG
studies appeared to support, as the main alternative~\cite{He2017}, and the analysis below assumes the Dirac parent.

Its low-energy theory is compact quantum electrodynamics in
2+1 dimensions (QED$_3$), in which $N_f=4$ flavors of two-component Dirac fermions couple to an emergent U(1) gauge
field. The operator content of this theory is now well understood~\cite{Hermele2008,Song2019,Song2020}. Among the
fermion bilinears are the masses that open a gap for the spinons, while the monopole operators, which insert $2\pi$
flux of the gauge field, carry the quantum numbers of the competing orders of the kagome lattice, namely the
valence-bond solids (VBS) at the $M$ points and the $q=0$ 120$^\circ$ state. In this sense the DSL is a parent state,
and the fate of any material that realizes it depends on which of these operators its perturbations reach. Which
operators a material reaches is a timely question, because the measurements read as Dirac signatures in a candidate material are only a few
years old~\cite{Zeng2022,Zeng2024}.

Three families of materials have been proposed as realizations. Herbertsmithite, \HS, is the oldest and best studied
candidate~\cite{Shores2005,Norman2016,Han2012,Fu2015,Khuntia2020}, and Zn-barlowite, \ZnB, has a different stacking
of the kagome planes~\cite{Feng2017,Smaha2020,Tustain2020,Wang2021}. In \YCOB{} (YCOB), by contrast, the kagome plane is
not diluted by Zn/Cu site mixing~\cite{Chen2020,Zeng2022,Liu2022}. Recent experiments on YCOB have reported a specific
heat quadratic in temperature with a field-induced linear term~\cite{Zeng2022} and conical continua in inelastic
neutron scattering~\cite{Zeng2024}, and both observations have been read as signatures of Dirac spinons. The lutetium
analogue forms two structures, an $R\bar3$ structure with an ordered hexagon pattern and a $P\bar3m1$ structure that
orders near 1.5~K~\cite{Li2025CPL}.

The candidates, however, pose two riddles. Zeng \textit{et al.} themselves noted that the conical continua of YCOB do
not appear at $(1/2,0)$, where the nearest-neighbor model would place them~\cite{Zeng2024}, so the signatures of Dirac
spinons arise at momenta that the parent state does not obviously select. In herbertsmithite, electron spin resonance (ESR) points to a c-axis Dzyaloshinskii--Moriya (DM)
interaction strong enough to open a spinon gap, within the wide range of computed onsets of
order~\cite{Zorko2008,ElShawish2010,Lee2018,Ferrari2023,Jiang2026,HeringReuther2017}. Yet no order
appears~\cite{Mendels2007}, the gaps reported by NMR and neutron scattering~\cite{Fu2015,Han2016} have not been
identified with the spinon gap that this interaction implies, and oxygen NMR far from defects finds gapless
relaxation~\cite{Khuntia2020}. Both puzzles thus concern what a real crystal adds to the Heisenberg model.

What a real crystal adds are spin--orbit coupling, stacking and disorder. Spin--orbit coupling produces
DM interactions, with a component $D_z$ along the c axis and a component $D_p$ in the
plane~\cite{Elhajal2002,Zorko2008,Arh2020}. The kagome planes are stacked, and the interlayer exchange paths that couple them
differ from one structure to the next~\cite{Jeschke2013,Guterding2016}. Every candidate is also disordered, through Zn/Cu mixing
in herbertsmithite and Zn-barlowite~\cite{Freedman2010,Kremer2025,Smaha2020} and through Br/OH mixing with displaced yttrium in
YCOB~\cite{Liu2022,Zeng2022,Xu2024}.

Each of these perturbations has been studied, mostly one at a time. Hermele \textit{et al.}~\cite{Hermele2008} showed that $D_z$
generates a quantum spin Hall (QSH) mass for the spinons and drives $q=0$ order, and DM interactions in the clean DSL have since
been treated with many methods~\cite{Cepas2008,Huh2010,Lee2018,Ferrari2023,He2024,KangLee2024,Jiang2026}. A c-axis field
together with $D_z$ induces gauge flux and favors spinon Landau levels~\cite{Pan2025}. Interlayer monopole tunneling has been
studied in bilayers of the triangular-lattice DSL~\cite{Luo2022}. Quenched disorder has been analyzed in
QED$_3$~\cite{Thomson2017,Dey2020}, including the random-bond instability of the kagome DSL~\cite{Thomson2017}, and so have
nonmagnetic impurities in the kagome antiferromagnet~\cite{Gregor2008} and the coupling of the DSL to lattice
distortions~\cite{Seifert2024,Ferrari2024}. A few works combine two ingredients, DM interactions with a field~\cite{Pan2025} or
with nonmagnetic impurities~\cite{Rousochatzakis2009}. In real materials all three perturbations act at once, and their
magnitudes are now known or constrained from structure refinements, ESR and first-principles
calculations.

In this work we treat the three perturbations together, under the symmetry group of the refined structures, and confront their
consequences with the measurements, reanalyzing the available experimental data. Because spin--orbit coupling ties
every lattice rotation to a spin rotation, the perturbations reach only a small set of operators under this locked symmetry
(Fig.~\ref{fig:opmap}). Two selection rules among them carry most of the argument. All operators of the clean $[0,\pi]$ DSL carry
crystal momentum $\Gamma$ or $M$, so the clean state cannot put low-energy neutron weight on the six momenta of a $3\times3$
superstructure, where the weight of YCOB and of an $R\bar3$ lutetium crystal lies. The only mass that the crystal allows, the
QSH mass~\cite{Hermele2008}, has its spin axis locked along c by the three-fold rotation, so on a fixed mean-field ansatz a weak
field closes the spinon gap only when it points along c.

Applied to YCOB, the rules test both readings, beginning with the specific heat. In YCOB the field-induced specific heat carries only a small part of the
free-spinon weight, and the specific heat at 9--14~T differs by no more than 2--3\% between fields along and
perpendicular to c~\cite{LiPrivate}. This small difference constrains the mass and the Dirac weight only jointly, so by
itself it rules out no QSH mass, and for $J=56$--62~K it disfavors a Dirac weight as large as that measured on
another crystal. If the crystal nevertheless had that weight, and if disorder suppressed the spinon Landau levels while keeping
the cones, masses of 3--4.6~K would be ruled out, and masses of 1--2~K would
become unlikely to a degree that depends on how the calorimetric errors are modeled. The field-induced specific heat of YCOB
therefore does not require Dirac spinons.

\begin{table*}[t]
\caption{For each of the three candidate families, the table lists the perturbations that constrain it, the status of
the evidence and the measurement that would address the case.}
\label{tab:verdict}
\begin{ruledtabular}
\footnotesize
\begin{tabular}{p{2.5cm}p{3.6cm}p{5.4cm}p{4.7cm}}
\raggedright Material & \raggedright Constraining perturbations & \raggedright Evidence & \raggedright Proposed measurement\tabularnewline
\hline
\raggedright Y and Lu bromides ($P\bar3m1$, $R\bar3$) & \raggedright $D_z$ (QSH mass); alternating-bond hexagons, which if random reach only the valley currents at linear order &
\raggedright Neutron weight on the six $(1/3,0)$-family momenta in $P\bar3m1$ and $R\bar3$ crystals, with an intensity ratio matched by a Y-kapellasite
antiferromagnet whose first-zone weight, unless an unexplained fall-off persists, and specific heat fall short; equal specific heat in both field directions, which alone excludes no QSH mass and, if the term measured on another crystal carries over, which these data disfavor for most $J$, excludes 3--4.6~K and disfavors 1--2~K & \raggedright Nuclear relaxation with the field along and perpendicular to c through the expected onset;
exchange couplings of the bromides\tabularnewline
\raggedright Zn-barlowite ($P6_3/mmc$) & \raggedright Interlayer Cu (random bonds); largest computed interlayer exchange of the three &
\raggedright Singlets with inhomogeneous gaps in NQR; no order & \raggedright ESR determination of $D_z$; Bragg search at $(1,1,L)$, odd $L$, in samples with reduced site mixing\tabularnewline
\raggedright Herbertsmithite ($R\bar3m$) & \raggedright Interlayer Cu (Jahn--Teller bonds, mainly valley currents); kagome Zn (bound spinons); $D_z$ from ESR, an upper bound &
\raggedright No order; reported gaps not identified with the QSH gap; temperature dependence of the in-plane Knight shift disfavors the clean QSH state for
the ESR $D_z$; free-spinon models with interlayer Cu or kagome Zn do not match the NMR &
\raggedright Kagome Zn content to about 0.1\%; oxygen NMR relaxation in both field directions through the onset field\tabularnewline
\end{tabular}
\end{ruledtabular}
\end{table*}

The neutron weight is harder to place. The clean $[0,\pi]$ state cannot put it on the six momenta, an ordered modulation brings
it there only with the wrong intensity ratios, and in our free-spinon calculations hexagon disorder spreads it over many momenta
without forming peaks there. The relative intensities of the peaks then form a quantitative test. An antiferromagnet on the
Y-kapellasite pattern, proposed for these crystals before, passes it in the ratio of radial to off-axis intensity when its
uniform hexagons are 1.0--1.3 times as strong as its strong alternating bonds. Its first-zone peak, however, is too weak unless an
unexplained decline of the measured intensity with momentum extends there, its spin waves account for 20--25\% of the
quadratic specific heat at the exchange scale of the susceptibility, or 40--70\% if a minority of hexagons is misplaced, and its
ground state orders. No description we have tested
therefore accounts for the neutron and thermal data together without several favorable assumptions.

Herbertsmithite poses the opposite problem, since there the ESR value of $D_z$ predicts a QSH gap, whereas the oxygen NMR far
from defects is gapless. A clean QSH state does not fit these data, because its in-plane oxygen Knight shift would vary less
with temperature than the measured one. Disorder could reconcile the two if it filled the gap, and kagome Zn does bind spinon
levels inside it. In a locally constrained free-spinon model, however, these levels act as nearly free spins that do not
reproduce the NMR, so the origin of the gapless response remains open.

Disorder and stacking could still undo the rules themselves. The alternating bonds of YCOB couple at linear order
to the valley currents alone, so at this order they create no random mass that could fill the QSH gap, although the strong
alternation reported for YCOB goes beyond it. Stacking lets monopoles tunnel between neighboring planes. If the monopole
dimension lies below 3/2, this tunneling grows at low energy and would eventually order the stack, but for illustrative
amplitudes the QSH mass gaps each plane before that happens, unless $D_z$ is small. Under these conditions the rules derived
for a single plane therefore hold in the stacked crystals, and Table~\ref{tab:verdict} collects the resulting constraints on
each candidate.

Power-law specific heats and neutron continua are the evidence on which many spin-liquid candidates rest. In the kagome
candidates the symmetry and the perturbations of each crystal decide whether such data can single out a Dirac spin liquid, and
in YCOB neither does. Nuclear relaxation with the field along c and in the plane would test the QSH mass directly in both YCOB
and herbertsmithite.

We begin in Sec.~\ref{sec:materials} with the structures, the parameters and the conventions, and in
Sec.~\ref{sec:theory} we construct the continuum theory under the spin--orbit-locked symmetry group.
Sections~\ref{sec:field}, \ref{sec:stack} and \ref{sec:disorder} treat spin--orbit coupling, stacking and disorder in
turn, Sec.~\ref{sec:herbert} collects their consequences for herbertsmithite, and in Sec.~\ref{sec:ins} we compare the theory
with the neutron spectrum of YCOB. Section~\ref{sec:conclusions}
separates what rests on symmetry from what is conditional, and Table~\ref{tab:probes} lists the tests for each probe. We give the
technical details in the Appendices.
\section{Materials, structures and conventions}
\label{sec:materials}

\begin{figure*}
\includegraphics[width=\textwidth]{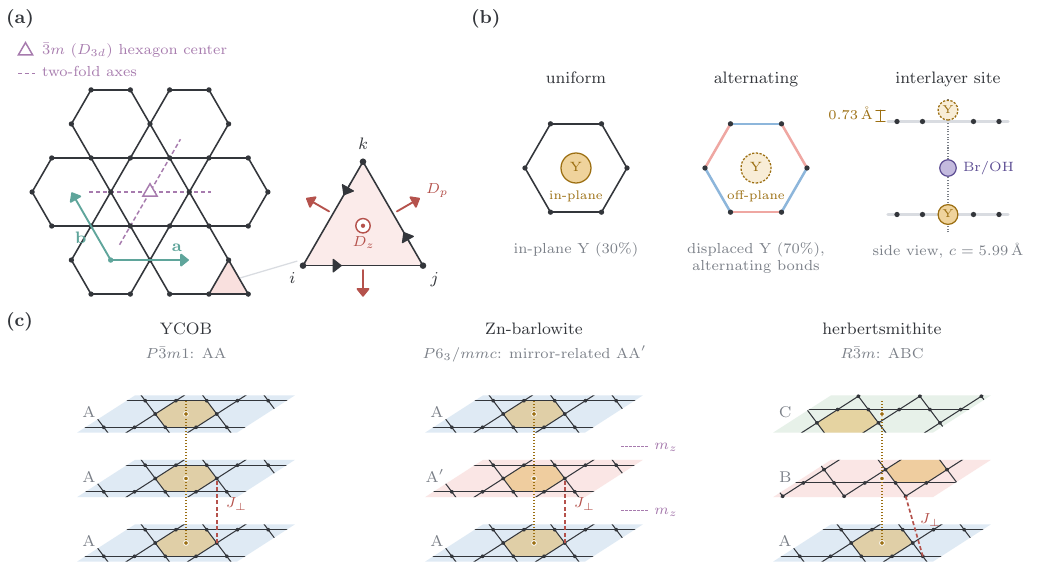}
\caption{(a) The kagome plane is drawn with the conventions of this work. The hexagon center has point group $\bar3m$ ($D_{3d}$),
with two-fold axes through the Cu sites (dashed). On every triangle the bonds are oriented counterclockwise. $D_z$ is the
component of the DM vector along c and $D_p$ the in-plane component along the outward normal of the bond, on the triangle
whose bridging oxygen lies above the plane. (b) YCOB has two hexagon types, drawn with a side view in which c is vertical. Hexagons with yttrium
in the plane are uniform, and hexagons with yttrium displaced along c by 0.73~\AA{} carry alternating exchange around the ring
\cite{Liu2022}. The interlayer site on the hexagon axis carries Br or OH. (c) The kagome planes stack directly in YCOB ($P\bar3m1$), with two planes
per cell related by a horizontal mirror in Zn-barlowite ($P6_3/mmc$), and in ABC order in herbertsmithite ($R\bar3m$). Dashed lines indicate interlayer exchange paths.}
\label{fig:structures}
\end{figure*}

The argument of this paper rests on a few properties of the crystals, namely the c-axis DM component $D_z$, which
sets the spinon mass, the way the kagome planes are stacked, and the structural disorder, which differs between the
yttrium bromide and the two Zn-containing materials. We collect them here, together with the conventions that we use
throughout.

\paragraph*{Crystal structures.} In all three materials the Cu$^{2+}$ ions form kagome planes that are undistorted in
the average structure (Fig.~\ref{fig:structures}). YCOB crystallizes in $P\bar3m1$ with one kagome plane per unit cell,
$a=6.678$~\AA{} and $c=5.990$~\AA{}~\cite{Zeng2022}. Its disorder sits at the hexagon centers. The yttrium ion at the
center occupies the plane in about 30\% of the hexagons and is displaced along c by 0.73~\AA{} in the remaining 70\%.
The refinement of Zeng \textit{et al.}~\cite{Zeng2022} and two further refinements, of a second hydrogenated crystal and
of a deuterated crystal~\cite{LiPrivate}, agree within errors. The interlayer site on the hexagon axis, midway between
neighboring planes, carries Br or OH, and in the crystals studied by neutrons the interlayer Br fraction is $x\simeq1/3$.
Liu \textit{et al.}~\cite{Liu2022} associate the displaced yttrium with hexagons of alternating exchange, $J(1\pm\delta)$
with $\delta\simeq0.7$. An alternation this strong on most hexagons is a large modulation of the exchange, so whether
the two hexagon types are random or ordered decides whether it acts as strong bond disorder (Sec.~\ref{sec:disorder}) or
as a superstructure (Sec.~\ref{sec:ins}).

Diffraction gives a partial answer to whether the hexagon types order. Single-crystal x-ray diffraction on a large crystal shows weak reflections indexed by
an $R\bar3$ cell, together with further reflections that suggest an incommensurate modulation~\cite{Chen2020}.
Synchrotron diffraction on a chlorine-free YCOB crystal shows sharp, resolution-limited superstructure reflections at
$(\tfrac13,\tfrac13,L)$ and $(-\tfrac23,-\tfrac23,L)$ with $L=n+\tfrac23$~\cite{LiPrivate}. These are the positions
expected from a single rhombohedral domain of a $\sqrt3\times\sqrt3$ cell, the cell of the ordered hexagon pattern of
Y-kapellasite, Y$_3$Cu$_9$(OH)$_{19}$Cl$_8$, in which one hexagon in three is uniform and the other two
alternate~\cite{Hering2022,Chatterjee2023}. Their intensities differ from those of the $R\bar3$ lutetium compound.
Together they suggest that the two hexagon types order in part of that crystal, although these reflections have not
been refined in $R\bar3$~\cite{LiPrivate}. The magnetic correlations of Sec.~\ref{sec:ins} have a larger, $3\times3$
period, which should not be confused with this structural cell.

The two Zn-containing materials differ from YCOB in their stacking and in their disorder. Zn-barlowite crystallizes in
$P6_3/mmc$ with two kagome planes per cell related by a horizontal mirror, so that the Cu ions of neighboring planes lie
directly above each other~\cite{Feng2017,Smaha2020}. Herbertsmithite crystallizes in $R\bar3m$ with three planes per
hexagonal cell in ABC stacking, $a=6.845$~\AA{} and $c=14.09$~\AA{}~\cite{Kremer2025}. In both materials Zn and Cu can
exchange places, with different consequences. Cu on an interlayer site, reported in both
compounds~\cite{Freedman2010,Kremer2025,Smaha2020}, adds a spin between the planes and makes nearby bonds random. Zn on a
kagome site removes a spin from the plane, and in the locally constrained free-spinon model of Sec.~\ref{sec:herbert} each such
vacancy binds a nearly free spin that decides the comparison with the oxygen NMR. The amount of kagome Zn therefore matters. In
Zn-barlowite only interlayer Cu has been found~\cite{Smaha2020,SmahaPRM2020}, but in herbertsmithite the amount is disputed.

\begin{table*}
\caption{The table collects the parameters used in this work. $J$ is the nearest-neighbor exchange, $D_z$ the c-axis DM component,
$\lambda_{\rm cell}$ the first-order interlayer monopole tunneling per cell obtained from the first-principles
interlayer couplings (Sec.~\ref{sec:stack}), and the last column lists the dominant structural disorder. The sign of
$\lambda_{\rm cell}$ is uncertain in YCOB and herbertsmithite (Sec.~\ref{sec:stack}).}
\label{tab:params}
\begin{ruledtabular}
\footnotesize
\begin{tabular}{lcccccp{4.2cm}}
Material & Space group & $J$ (K) & $D_z/J$ & $g_c$ & $\lambda_{\rm cell}$ (K) & Structural disorder\\
\hline
YCOB ($x\simeq1/3$) & $P\bar3m1$ & 50--62 \cite{Liu2022} & --$^a$ & 2.19 \cite{Liu2022} & 2.1 & displaced Y on 70\% of hexagons \cite{Zeng2022,Liu2022}\\
Zn-barlowite & $P6_3/mmc$ & 179--240 \cite{Guterding2016} & -- & -- & 25--46 & interlayer Cu \cite{Smaha2020}\\
Herbertsmithite & $R\bar3m$ & 182 \cite{Jeschke2013} & 0.044--0.079 \cite{Zorko2008,ElShawish2010} & 2.25 \cite{Zorko2008} & $-29$ to $+14$$^b$ & interlayer Cu \cite{Freedman2010,Kremer2025}, kagome Zn (disputed) \cite{Kremer2025,deVries2008}\\
YCu$_3$(OH)$_6$Cl$_3$ & $P\bar3m1$ & 82 \cite{Arh2020} & 0.25 \cite{Arh2020} & -- & -- & none; orders at 15 K \cite{Zorko2019}\\
\end{tabular}
\end{ruledtabular}
\footnotesize{$^a$Not determined by ESR. Sec.~\ref{sec:field} and Table~\ref{tab:cvtest} give the conditional constraints of the
specific heat on the QSH mass.}
\footnotesize{$^b$Partial sums for one to five shells, which do not converge (Sec.~\ref{sec:stack}).}
\end{table*}

The estimates for herbertsmithite differ in what they assume. Anomalous x-ray scattering distinguishes Zn from Cu and determines the two sites
separately, without fixing the overall ratio of Zn to Cu. It finds Cu on 15\% of the interlayer sites and at most about 1\% Zn
on the kagome sites, with a total uncertainty of about 3\%~\cite{Freedman2010}. X-ray absorption at the Zn edge agrees, with no
kagome Zn in either compound within its sensitivity~\cite{SmahaPRM2020}, and Wang \textit{et al.} cite the 1\% bound, confirmed
for samples from the same synthesis batches as their powders~\cite{Wang2021}. In conventional x-ray diffraction, by contrast, Zn
and Cu scatter almost equally, so the refinement imposes equal numbers of exchanged Zn and Cu. Under this assumption
single-crystal diffraction finds 11\% kagome Zn and hence 32\% interlayer Cu~\cite{Kremer2025}, close to the 9\% and 27\% that
de Vries \textit{et al.} obtained from neutron powder diffraction with the same constraint~\cite{deVries2008}. The
estimates of kagome Zn therefore range from at most about 1\% to 9--11\%, according to whether the refinement imposes equal
numbers of exchanged Zn and Cu.

\paragraph*{Local symmetry.} The local symmetry decides which DM components the structures allow. In every refinement
in $P\bar3m1$, $P6_3/mmc$ and $R\bar3m$ the Cu site has symmetry $2/m$ and the hexagon center has point group $\bar3m$,
with in-plane two-fold axes through the Cu sites. A mirror plane containing the kagome plane would force every DM vector
to point along c, and since no such mirror exists, the in-plane component is allowed as well. The same site symmetry
allows an off-diagonal component of the $g$ tensor, which enters in Sec.~\ref{sec:field}. A displaced yttrium lowers the
symmetry of its own hexagon to $3m$. It thereby removes the inversion center locally and allows additional, random DM
components.

\paragraph*{Hamiltonian and conventions.} With these symmetries in mind, we write the Hamiltonian as
\begin{align}
H={}&\sum_{\langle ij\rangle}\left[J\,\mathbf{S}_i\cdot\mathbf{S}_j+\mathbf{D}_{ij}\cdot(\mathbf{S}_i\times\mathbf{S}_j)\right]\nonumber\\
&+\sum_{ij}J^\perp_{ij}\,\mathbf{S}_i\cdot\mathbf{S}_j+\mu_B\sum_i\mathbf{B}\cdot\mathsf{g}_i\cdot\mathbf{S}_i
\label{eq:H}
\end{align}
with spin-1/2 operators, the nearest-neighbor exchange $J$ and DM vectors $\mathbf{D}_{ij}$ in the plane, the interlayer
exchange $J^\perp_{ij}$ and the $g$ tensor $\mathsf{g}_i$ of site $i$ in the field $\mathbf{B}$. We count every bond once.
We order the pair $(i,j)$ counterclockwise around each triangle seen from $+z$ and set $D_z=\hat z\cdot\mathbf{D}_{ij}$.
The in-plane component $D_p$ is the projection of $\mathbf{D}_{ij}$ on the outward in-plane normal of the bond on the
triangle whose bridging oxygen lies above the plane. With this orientation $D_z>0$ selects the negative vector chirality,
the sense in which the spins of the $q=0$ state turn around each triangle, as observed in
YCu$_3$(OH)$_6$Cl$_3$~\cite{Zorko2019,Arh2020}.

We quote momenta in reciprocal lattice units of the hexagonal cell,
$\mathbf{Q}=H\mathbf{a}^*+K\mathbf{b}^*+L\mathbf{c}^*$, with the zone-boundary point $M=(1/2,0)$, the zone corner
$K=(1/3,1/3)$ and the neighboring zone center $\Gamma'=(1,0)$. We collect the parameters used in this work in
Table~\ref{tab:params} and give the conversions to the conventions of the cited papers in
Appendix~\ref{app:conventions}. Section~\ref{sec:theory} asks what these ingredients, the DM interaction, the stacking
and the disorder, do to the Dirac spin liquid.

\section{Continuum theory and the spin--orbit-locked symmetry}
\label{sec:theory}

Spin--orbit coupling lowers the symmetry of the problem, so it allows couplings that the Heisenberg model forbids. To
find which of them the crystals permit, we need the operators of the clean DSL and the symmetry group that remains once
spin and lattice rotate together, and from them which operators each perturbation of Sec.~\ref{sec:materials} reaches.

\subsection{Dirac spin liquid}

We represent the spins by fermionic partons, $\mathbf{S}_i=\tfrac12 f^\dagger_i\bm\sigma f_i$, and start from the
$[0,\pi]$ flux state~\cite{Hastings2000,Ran2007,Hermele2008}, with real hopping amplitudes $-t\,s_{ij}$ ($s_{ij}=\pm1$),
zero flux through the triangles and $\pi$ flux through the hexagons. At half filling the Fermi level lies at two Dirac
points per spin, at energy $E_D=(\sqrt3-1)t$, where the spinons disperse as cones with velocity $v$. Since the hopping
amplitude depends on the decoupling of the exchange, we quote mean-field energies in units of $t$ and use $t=\chi J$
with $\chi=0.221$, the value of the self-consistent state~\cite{Hermele2008}. Other decouplings rescale $t$ and $v$ by
$3/4$ and change $m$ by at most $4/3$ (Appendix~\ref{app:conventions}).

The low-energy spinons form an eight-component field $\Psi$ that carries a Dirac index ($\tau$), a valley index ($\mu$)
and a spin index ($\sigma$)~\cite{Hermele2008}. Once we include the emergent U(1) gauge field, the low-energy theory is
QED$_3$ with $N_f=4$ flavors, the two valleys times the two spin states, and the 64 fermion bilinears
$\Psi^\dagger\tau^d\mu^v\sigma^s\Psi$ organize into masses, densities and currents. A mass opens a gap at the Dirac
points, whereas the densities and currents shift the cones of different flavors in energy and in momentum. Each class
comes as an SU(4) singlet, which treats the four flavors alike, and an adjoint, which distinguishes them. The singlet
mass is the chiral mass of a chiral spin liquid, and the adjoint masses include the VBS masses at the $M$ points and the
spin-triplet masses. On the lattice the valley currents are bond modulations at the $M$ points that are odd under the
two-fold rotation about a hexagon center, whereas the spin--valley densities at the same momenta are even under it. Their
parity decides in Sec.~\ref{sec:disorder} which channel the alternating hexagons of YCOB can feed.

The theory also contains monopole operators, which insert $2\pi$ flux of the emergent gauge field. Each monopole binds
spinon zero modes, and the ways of filling them give six monopoles with the quantum numbers of the competing orders,
three VBS monopoles at the $M$ points and three spin-triplet monopoles that carry the $q=0$ order~\cite{Song2019,Song2020}.
A monopole that symmetry allows in the action would confine the spinons and order the plane.

Whether a perturbation grows at low energy depends on the scaling dimension $\Delta$ of the operator it reaches. A uniform
coupling grows if $\Delta<3$, and a static random coupling if $\Delta<2$, since their renormalization-group eigenvalues
are $3-\Delta$ and $4-2\Delta$ (Fig.~\ref{fig:opmap}). We use the large-$N_f$ dimensions as a reference and note in
Secs.~\ref{sec:stack} and \ref{sec:disorder} where a larger $\Delta_\Phi$ would change the conclusions. At this order the
adjoint masses have dimension $\Delta_{\rm adj}=2-64/(3\pi^2N_f)\simeq1.46$~\cite{HermeleSenthilFisher2005,Nambiar2023},
the singlet mass $2+128/(3\pi^2N_f)\simeq3.08$, the flavor densities and currents, which are conserved, 2, and the monopoles
$\Delta_\Phi\simeq1.02$~\cite{Dyer2013,Song2019,Luo2022,Nambiar2023}. At this order uniform adjoint masses and monopoles are
therefore strongly relevant and the singlet mass irrelevant, and random densities and currents are marginal at tree level.

The monopole dimension matters most for stacked planes. Two monopoles of neighboring planes form an operator of
dimension $2\Delta_\Phi$, so interlayer tunneling grows if $\Delta_\Phi<3/2$. Estimates at $N_f=4$ place $\Delta_\Phi$
above the large-$N_f$ value. Conformal bootstrap studies constrain these dimensions~\cite{HeRongSu2022,Albayrak2022},
and He, Rong and Su find that the kagome DSL can be a stable phase only if $\Delta_\Phi>1.105$, a bound that the
large-$N_f$ value violates. They quote lattice Monte Carlo estimates $\Delta_\Phi=1.26(8)$ and $\Delta_{\rm adj}=1.4(2)$
by Karthik and Narayanan~\cite{HeRongSu2022,KarthikNarayanan2019} (Appendix~\ref{app:cmf}), and we quote our stacking
results at 1.26 as well. The bootstrap result bounds $\Delta_\Phi$ from below and the Monte Carlo value is an estimate,
so neither guarantees $\Delta_\Phi<3/2$. If the monopole dimension lies between 1 and 3/2, as the Monte Carlo estimate
suggests, interlayer tunneling is relevant, while random interlayer tunneling and a single isolated interlayer spin are
irrelevant (Sec.~\ref{sec:stack}).

Neural-network variational states of the Heisenberg model point to a still larger value. Their correlations in the
spin-triplet and VBS monopole channels decay as $r^{-3.1}$ and $r^{-3.0}$ between one and five lattice constants on
a 300-site torus~\cite{Sun2026}, which corresponds to $\Delta_\Phi\simeq1.5$ if the decay is asymptotic and would make
interlayer tunneling marginal. These fits use axial shells of a single torus and weight the shortest distances, and an
exponential decay also fits the points, with a slightly lower coefficient of determination~\cite{Sun2026}. These dimensions set how fast an operator grows once it is present, and the symmetry that survives spin--orbit coupling decides which operators the crystal allows.

\subsection{Locked symmetry group}

Once spin--orbit coupling is present, every lattice operation is tied to a spin rotation. For the $\bar3m$ hexagon
center of Sec.~\ref{sec:materials}, the element of $\bar3m$ that turns the plane by $60^\circ$ is a rotation by
$240^\circ$ about $z$ followed by inversion. The spin, an axial vector, ignores the inversion, so the lattice rotation
by $60^\circ$ comes with a spin rotation by $240^\circ$. Each of the three in-plane two-fold axes comes with a spin
rotation by $\pi$ about the same axis. Together with translations and time reversal, these combined operations generate
the locked group. The spinons transform under it projectively, that is, up to the gauge transformations that keep the
mean-field state fixed. We construct this action on the Dirac modes numerically and decompose the
bilinears into irreducible representations (Appendix~\ref{app:psg}). Under the Heisenberg group the construction
reproduces the transformation of the bilinears found by Hermele \textit{et al.}~\cite{Hermele2008} and the monopole
quantum numbers of Song \textit{et al.}~\cite{Song2019,Song2020}. The same construction applied to the locked group sorts the masses and monopoles into those that the crystal allows and those that it forbids.

We find that only one Dirac mass is invariant under the locked group, the spin-$z$ component of the triplet mass
$N_B^z=\Psi^\dagger\tau^z\sigma^z\Psi$. The c-axis DM component produces it directly. On the lattice it enters the
hopping as a phase $e^{\pm\ii D_z/2J}$ of opposite sign for the two spin species, that is, as opposite fluxes. Each flux
gaps the cones of its spin species with a Chern number, and the two Chern numbers are opposite, so the state is a spinon
quantum spin Hall (QSH) insulator~\cite{Hermele2008,He2024}. The mass is linear in $D_z$,
\begin{equation}
m=\frac{1+\sqrt3}{2}\,\chi\,D_z\simeq0.30\,D_z ,
\label{eq:mass}
\end{equation}
and on the lattice this holds to leading order in $D_z/J$ (Appendix~\ref{app:disorder}). The in-plane component $D_p$
behaves differently. At linear order it is a sublattice-dependent spin rotation about the local two-fold axes, and it
therefore enters only at second order, as $D_z\to D_z-(\sqrt3/12)D_p^2/J$. At linear order the expansion produces no gradient
term other than the kinetic one, so neither DM component tilts or anisotropically deforms the cones at linear order, and the
cones that Sec.~\ref{sec:ins} compares with the neutron data stay isotropic.

The QSH insulator is only a mean-field state. Beyond mean field, the gapped spinons no longer suppress the monopoles, which
proliferate, confine the spinons and produce $q=0$ XY order~\cite{Hermele2008}. The photon of the emergent gauge field
then becomes the Goldstone mode of this order for $D_p=0$, which leaves a spin rotation about c, and it is gapped for
$D_p\neq0$. Estimates of where the order sets in differ between methods by an order of magnitude. Tensor-network
calculations place the onset at $D_z/J\simeq0.012$~\cite{Lee2018}, variational Monte Carlo and tensor networks at 0.03 and
0.04~\cite{Ferrari2023}, DMRG on cylinders up to width 12, extrapolated to two dimensions, at 0.063(4)~\cite{Jiang2026},
exact diagonalization of small clusters at about 0.1~\cite{Cepas2008,Rousochatzakis2009}, and the pseudofermion functional
renormalization group at 0.12(2)~\cite{HeringReuther2017}. The ESR value of $D_z$ in herbertsmithite lies inside this
range (Sec.~\ref{sec:herbert}), yet the material does not order.

In the gapless plane, by contrast, whether a single monopole can appear is a question of symmetry. The locked group with time
reversal allows none, so monopoles enter the
effective action only in pairs, in composites with masses, or across neighboring planes. Within one plane a monopole
therefore needs a second monopole or a mass to appear in the action, and the coupling of neighboring planes, which
Sec.~\ref{sec:stack} treats, is the channel that needs neither a second monopole in the same plane nor a mass. The charge-two monopole is allowed already in the
Heisenberg model, with one invariant term, and the locked group allows three. Its large-$N_f$ dimension $\Delta\simeq2.50$
lies below 3, so it is nominally relevant~\cite{Dyer2013,Song2019}. As for any realization of the DSL in the Heisenberg
model, we assume that its coefficient is small enough to act only below the scales considered here. If we remove time
reversal from the group, a single term built from one in-plane helicity of
the spin-triplet monopole becomes allowed (Appendix~\ref{app:psg}).

\subsection{Operator content}

With the locked group in hand, the spin content of a perturbation, its parity under time reversal and the lattice
momenta of the bilinears decide which operators it reaches. Table~\ref{tab:filter} lists the result for the 28
time-reversal-even bilinears and the monopoles, and Fig.~\ref{fig:opmap} summarizes it. Random exchange, for
example, carries spin zero and is even under time reversal, so it reaches the VBS masses at the three $M$ points,
the valley currents and the VBS monopoles. Frozen moments are odd under time reversal and reach the spin-triplet
monopoles, the triplet masses and spin currents at the $M$ points, and the uniform spin density. The chiral mass
requires a source that is odd under time reversal and even under spin rotations. None of these perturbations reaches
it, although a c-axis field together with $D_z$ reaches it at order $D_z$ times the magnetization~\cite{Pan2025}, a
term smaller than the QSH mass.

The operator content of Table~\ref{tab:filter} obeys two selection rules. Each of these operators carries
crystal momentum $\Gamma$ or $M$, so the clean $[0,\pi]$ state has no low-energy weight at other momenta, among them the
six momenta of the $(1/3,0)$ family at which the neutron weight of YCOB appears. The only mass that the crystal allows,
the QSH mass, has its spin axis locked along c by the three-fold rotation, so on a fixed mean-field ansatz a weak field
closes its gap only when it points along c. Section~\ref{sec:field} tests the second rule against the specific heat, and
Sec.~\ref{sec:ins} the first against the neutron spectrum.

\begin{table}
\footnotesize
\caption{The table lists the time-reversal-even fermion bilinears and the monopoles of the kagome DSL, with their
momenta, their scaling dimensions and the static perturbations that reach them at linear order. The VBS monopoles are
even and the spin-triplet monopoles odd under time reversal.}
\label{tab:filter}
\begin{ruledtabular}
\begin{tabular}{p{2.9cm}ccp{2.2cm}}
Operator & Momentum & $\Delta$ & Reached by\\
\hline
U(1) density & $\Gamma$ & -- & absorbed by the gauge field\\
VBS masses $N_C^i$ & $M_i$ & 1.46 & random exchange\\
valley currents & $M_i$ & 2 & random exchange\\
QSH masses $N_B^a$ & $\Gamma$ & 1.46 & $D_z$ (uniform), random DM\\
spin currents & $\Gamma$ & 2 & random DM\\
spin--valley densities & $M_i$ & 2 & random DM\\
VBS monopoles $\Phi_{1,2,3}$ & $M_i$ & 1.02 & random exchange\\
spin-triplet monopoles $\Phi_{4,5,6}$ & $\Gamma$ & 1.02 & frozen moments; $J_\perp$ in pairs across planes\\
charge-two monopoles & $\Gamma$ & 2.50 & present in the clean plane\\
\end{tabular}
\end{ruledtabular}
\end{table}
\section{Field-direction selection rule}
\label{sec:field}

The crystal allows a single spinon mass, the QSH mass, and Sec.~\ref{sec:theory} showed that its spin axis lies along c.
Here we work out how a magnetic field acts on this mass. The answer depends on the direction of the field, and that
dependence gives a thermodynamic test of a QSH mass, which we apply to YCOB and the lutetium bromide.

\subsection{Quantum spin Hall gap in a field}

The specific heat can reveal a QSH mass if a field closes the spinon gap, because the spinons then form Fermi pockets and
add a term linear in temperature. We therefore need the field at which the gap closes and the size of this term, and we
begin with a field along c. Such a field leaves the mass itself untouched. The mass of Eq.~\eqref{eq:mass} conserves the
$z$ component of the spinon spin, and a field along c couples to the same component, so it acts as a chemical potential
of opposite sign for the two spin species. On a fixed mean-field ansatz the spinon particle--hole gap therefore decreases
linearly with the field and closes at
\begin{equation}
g_c\mu_BB_0=2m .
\label{eq:B0}
\end{equation}
Throughout, $m$ denotes the spinon mass and $\Delta_{\rm ph}=2m$ the zero-field particle--hole gap, so that $m=3$~K
corresponds to $\Delta_{\rm ph}=6$~K and to a closing field near 4~T.

Two points matter when Eq.~\eqref{eq:B0} is compared with data. The values we quote from fits are masses, and the
activation energy of a given probe need not equal $m$ or $\Delta_{\rm ph}$ without a calculation of that observable. The
predicted closing field also depends on the spinon bandwidth. We therefore quote predictions for two bandwidths, the
mean-field one and that of the projected wave function, which multiplies $t$ and $v$ by 1.81, and $m$ by the same factor if
the DM term scales with the projected hopping~\cite{Hermele2008} (Appendix~\ref{app:field}).

Above $B_0$ this ansatz has small Fermi pockets around the Dirac points for each spin species, which give the specific heat
its linear term. We find that in the continuum its coefficient jumps to $\gamma=7.47\,N_Ak_B^2D_z/J^2$ per mole of Cu at
$B_0$ and then grows as $0.605\,N_Ak_B^2\,g_c\mu_BB/(\chi J)^2$. The growth law does not contain $m$. On a fixed ansatz a
field along c thus reveals the mass only through the closing field and the jump there, while the slope beyond it is set by
the spinon bandwidth.

A real crystal also has the in-plane DM component and an off-diagonal $g$ tensor (Sec.~\ref{sec:materials}), and both change
the spectrum near $B_0$. With $D_p\neq0$ the two spin species mix, so the gap closes at a field $h_c$ slightly below $2m$ and
reopens as a spinon Chern insulator with total Chern number $-4$, which reverses with the field. For $D_z/J=0.05$--0.1 and
$D_p/J=0.1$--0.3, $h_c/2m$ lies between 0.75 and 0.99, and near $h_c$ the reopened gap is
$(0.5$--$0.8)\,(D_z/J)(D_p/J)(h-h_c)$ (Appendix~\ref{app:field}). The staggered component $g_{\perp z}$ of the $g$ tensor
allowed at the $2/m$ site enters in the same way, through $D_p/\sqrt3J\pm g_{\perp z}/g_c$. The reopened gap is small. In
herbertsmithite, for $D_p=D_z=15$~K, the powder ESR magnitude of $D_z$~\cite{Zorko2008}, and twice the onset field, it
reaches about 60~mK at mean field and 110~mK with the projected bandwidth, where the prefactor grows to about 1. At accessible
temperatures the Fermi pockets therefore still control the specific heat, and the main effect of $D_p$ is to lower the closing
field.

\begin{figure*}
\includegraphics[width=\textwidth]{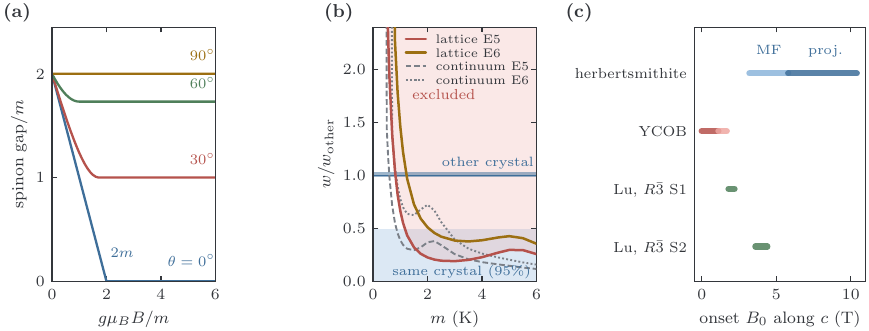}
\caption{(a) In the continuum Dirac model on a fixed ansatz (Appendix~\ref{app:field}), the spinon particle--hole
gap of the QSH state closes only for a field along c. The curves show the gap as a function of the Zeeman energy for
fields at an angle $\theta$ from the c axis. (b) Above each curve the fit penalty $\Delta(-2\ln L)$ exceeds 5.99 in
the plane of the QSH mass $m$ and the Dirac weight $w$. The penalty comes from the difference between the specific
heat of YCOB with the field perpendicular and parallel to c at 9, 12 and 14~T, measured between 0.4 and 2.6~K~\cite{LiPrivate}
($J=56$~K), for lattice and continuum predictions and correlated
systematics of 1\% (E5) or 2\% (E6) of $C/T$, with the nuisance terms of Table~\ref{tab:nuisance} profiled. The weight is given in units of $w_{\rm other}$, the field-induced weight of a
crystal measured along c in another laboratory, computed with the same prediction. The lower band marks the 95\%
upper limit on the weight of the crystal measured in both directions, 0.5 for the lattice prediction at $J=56$~K drawn here and 0.4--1.5 over the models and $J=50$--62~K. At $m=0$ the predicted difference vanishes, so
the test is silent there. (c) The onset fields along c are shown as predicted for herbertsmithite from the ESR values
of $D_z$ (Sec.~\ref{sec:herbgap}) with mean-field and projected bandwidths, for YCOB as the range that the lattice test of panel (b) still allows if the weight equals $w_{\rm other}$, for E5 (dark) and E6 (light), which are conditional bounds, and as quoted approximately for two samples of the $R\bar3$ lutetium
bromide~\cite{Li2025CPL}.}
\label{fig:field}
\end{figure*}

An in-plane field provides the contrast, because its spin axis is perpendicular to that of the mass, so it does not commute
with the mass. In the continuum the in-plane Zeeman term cannot cancel the mass, and the particle--hole gap stays at $2m$ for
all fields. On the lattice we find that the gap decreases gradually, to about 0.87 of its
zero-field value at $g\mu_BB=0.2\,J$, and closes only near $g\mu_BB\simeq2t\simeq0.44\,J$, where the Zeeman energy becomes
comparable to the spinon bandwidth. With the in-plane $g$ factors these fields correspond to 15--19~T in YCOB and about 56~T in
herbertsmithite. Between the two directions, for a field at an angle $\theta$ from the c axis, the gap decreases monotonically
and saturates at $2m|\sin\theta|$ (Fig.~\ref{fig:field}a and Appendix~\ref{app:field}). A weak field thus closes the QSH gap
only when it points along c.

The rule needs c to be a principal axis of the spin anisotropy, which the three-fold axis guarantees. In herbertsmithite this
condition needs a closer look, because torque magnetometry and ESR indicate a global reduction of the three-fold
symmetry~\cite{Zorko2017}. The torque data in the a--c plane remain consistent with c as a principal axis of the susceptibility,
so the rule should survive there with corrections of the order of the in-plane anisotropy.

The rule concerns the gap, whereas the experiment measures the specific heat, and an open gap does not make the in-plane specific
heat small at all temperatures. Consider a Zeeman energy that exceeds $m$. The in-plane spectrum is then a ring of
radius $h/2v$ on which the gap $m$ persists, and the density of states piles up at the gap edge. Consequently, the field-induced
specific heat is suppressed only for $k_BT\lesssim m/3$, and between about $m/3$ and a few $m$ it exceeds the value for a field
along c. The sign of the difference between the two directions therefore depends on the ratio of temperature to mass, and a test
must compare the full temperature dependence.

The closing at $2m$ assumes a fixed ansatz, but the gauge field can respond. The QSH
response ties the spin density to the flux, $S^z=b/2\pi$ \cite{Hermele2008,RanKoLeeWen2009}, so a field along c can lower the
energy by inducing flux. To lowest order the free energy per area is $b^2v^2/6\pi m-|hb|/2\pi$. Minimizing it, we find that a
field along c induces the flux $|b|=3mh/2v^2$, so the spinon gap grows. With $D_z$ this field also induces a chiral mass
proportional to $D_z$ and the magnetization, which a fixed QSH ansatz omits \cite{Pan2025}. The closing of the gap at $B_0$ thus
requires that something suppress the flux response.

An in-plane field, in contrast, has no linear coupling to the flux, and flux costs energy up to a first-order threshold between
$5.5m$ and $6m$ in the continuum, and between $2m$ and $4m$ on the lattice at $D_z/J=0.1$ (Appendix~\ref{app:field}). Symmetry
limits the coupling at higher orders as well. The three-fold axis, together with the two-fold axes, allows the gauge flux and a
planar thermal Hall signal to respond only at third order in an in-plane field, and both vanish when the field points along a
two-fold axis (Appendix~\ref{app:field}). The two field directions therefore remain inequivalent once the gauge field responds.

For $h\gg m$ the fixed ansatz fails in both directions. The induced flux then fills spinon Landau levels, and the gapped
Landau-level state with $q=0$ XY order takes over~\cite{RanKoLeeWen2009,Pan2025}. At mean field this state wins in YCOB below
about 2.5--4~K at 9~T, the lower value for the projected bandwidth, and at every temperature computed, up to 4~K, at 14~T. The
Fermi pockets that the specific-heat test below assumes therefore exist only if disorder or temperature suppresses Landau
quantization without destroying the Dirac cones.

In a model of alternating bonds on 70\% of the hexagons, with the mean-field bandwidth, disorder does weaken the Landau-level
state, but it destroys the cones first. The Landau-level gap at 9~T at the
optimal flux falls from 4--6~K to 1.6--2.3~K at $\delta=0.3$ for $m\le0.6$~K. It approaches the level spacing near $\delta=0.5$
and reaches it near $\delta=0.7$, where an induced flux still lowers the free energy at 14~T or for $m=0.6$~K. The Dirac cones of
the same model, however, fill in below 0.5~K already for $\delta\gtrsim0.1$--0.2, so no strength of this disorder removes the
Landau-level state and keeps the cones (Appendix~\ref{app:field}). The test of the next subsection is therefore conditional on a
form of disorder that this model does not provide.

\subsection{Comparison with the materials}

Three materials bear on the QSH mass and its field rule. In YCu$_3$(OH)$_6$Cl$_3$ we can compare the size of the mass with the
observed order, in YCOB the specific heat has been measured in both field directions, and the lutetium bromide could repeat the
test without random hexagons. Herbertsmithite follows in Sec.~\ref{sec:herbert}.

\paragraph*{YCu$_3$(OH)$_6$Cl$_3$.} In the theory $D_z$ produces a QSH mass and the mass produces $q=0$ order, and this chain is
easiest to check where the mass should be large. With $D_z\simeq0.25\,J$ \cite{Arh2020} we obtain from Eq.~\eqref{eq:mass}
$m\simeq6$--$11$~K, comparable to the N\'eel temperature of 15~K. A mass of this size is in line with the $q=0$ order produced
by monopole proliferation once the spinons are gapped \cite{Hermele2008}, and the DM energy favors the observed negative
chirality \cite{Zorko2019}. The chain is thus consistent with YCu$_3$(OH)$_6$Cl$_3$, the material of Table~\ref{tab:params} with
the largest $D_z$. In YCOB, by contrast, no order is seen and $D_z$ is not known, so the field direction is the most direct
probe of the mass.

\paragraph*{YCOB.} Section~\ref{sec:ins} finds that the neutron spectrum of YCOB does not resemble that of a Dirac spin
liquid. Here we grant the Dirac reading of the specific heat and test whether the field-induced specific heat along c can be the
closing of a QSH gap, through the onset of this term, its size and its dependence on the field direction.

The onset does not determine $m$. Zeng \textit{et al.} report a linear term in the specific heat above 2~T, with coefficients
that, in the fits of their Fig.~2(d), extrapolate to zero near 0.9--1.6~T \cite{Zeng2022}. The apparent onset in these
data~\cite{LiPrivate}, 6.2~T for the hydrogenated and
3.9~T for the deuterated crystal, moves between about 2 and 10~T with the fitting window and with the treatment of the nuclear
term and of the maximum of $C/T$ near 1.6~K. A linear fit would not measure $m$ in any case,
because above the closing field the pockets of a massive cone have the density of states of massless ones, and for Dirac pockets
the zero crossing of the fit lies at 0.3--0.7~T in the continuum and at 1--4~T on the lattice, nearly independently of $m$.

The size of the term shows how much of the spectral weight can be Dirac-like. We
measure it by the slope relative to the zero-field quadratic coefficient, which is 0.015--0.020~K\,T$^{-1}$ in our fits~\cite{LiPrivate} and
0.027--0.030~K\,T$^{-1}$ in the published ones~\cite{Zeng2022}. Both values lie 7 to 15 times
below the free-Dirac value $\pi^2g\mu_B/(54\zeta(3)k_B)=0.22$~K\,T$^{-1}$ in the same units, so only a
small part of the spectral weight behaves as free Dirac spinons.

The dependence on direction probes the origin of the term, because on a fixed ansatz a weak field closes a QSH gap only along c.
In a hydrogenated crystal from the same batch, with an interlayer Br fraction of
about 1/3 and measured in a different laboratory, the specific heat at 9, 12 and 14~T agrees along and perpendicular
to c within 2--3\% between 0.4 and 2.6~K~\cite{LiPrivate}. Below 0.4~K the nuclear term dominates. A field rescaling with
$g_{ab}/g_c\simeq0.97$--0.99 and a calibration difference of about 1\% describe most of the remaining difference, whose temperature
and field dependence Appendix~\ref{app:likelihood} gives. The c-axis data of the two crystals differ by up to 11\%, which is attributed to
variation between crystals grown under the same conditions~\cite{LiPrivate,Xu2024}, and the calorimeter does not reliably
resolve differences of a few percent~\cite{LiPrivate}. Within this accuracy the two directions agree.

Nanocalorimetry, however, finds a sizable difference at the low end of this temperature window. At 0.46~K and 9--12~T it
places the in-plane value 13--20\% above the c-axis value, as we read from Fig.~1(b) of Ref.~\cite{Zheng2025PRX}. Near the 1/9 magnetization
plateau~\cite{Jeon2024,Suetsugu2024} Zheng \textit{et al.} also report linear coefficients of $8.0(5)$ and
$38(1)$~mJ\,K$^{-2}$\,mol-Cu$^{-1}$ for fields along c and in the plane, which they tentatively relate to DM interactions
\cite{Zheng2025PRX}, and the plateau lies outside this analysis. The crystals may differ, since the
zero-field maximum of $C/T$ lies near 2.5~K in a second crystal of that study and at 1.6--1.8~K in these, and Zheng
\textit{et al.} restrict their own analysis to fields above 10~T~\cite{Zheng2025PRX}. Taken at face value, an
in-plane excess at 0.46~K has the sign that the QSH state predicts for masses between a few tenths of a kelvin and
about 1~K. The conflict is therefore open, and it bears directly on the masses that the test below probes only
weakly or not at all.

The predicted difference between the two directions is a
contrast set by $m$, multiplied by the Dirac weight $w$, the fraction of the free-spinon response that the crystal carries. A
bound on $m$ therefore needs a value for $w$, and a
natural reference is the field-induced term measured along c in the hydrogenated crystal of Ref.~\cite{Zeng2022}. If that term comes
from Dirac pockets, its size fixes this weight, $w_{\rm other}$, at $J=56$~K at 0.03--0.04 of the free-spinon value on the
lattice and 0.05--0.08 in the continuum. Unlike the ratio to the zero-field quadratic term above, this is an absolute weight. The
deuterated crystal of the same study shows no such gain at low temperature, as we discuss below, so this reference is the
most favorable case for a Dirac reading.

With this reference we fit the difference at each field between 0.4 and 2.6~K, profiling calibration, thermometer scale, nuclear
terms, the ratio $g_{ab}/g_c$ and correlated systematics of 1--2\% of $C/T$ under the priors of Appendix~\ref{app:likelihood}.
Without correlated systematics no fit describes the data. Unless stated, we quote correlated systematics of 2\%, the more
conservative choice. We take the lattice prediction as the baseline, because at 9--14~T
the Zeeman energy of 13--21~K is comparable to or larger than the hopping, $t\simeq12$~K at $J=56$~K, and we quote the continuum
for comparison.

\begin{table*}[t]
\caption{The table lists the assumptions of the specific-heat test of a QSH mass in YCOB (Sec.~\ref{sec:field} and
Appendix~\ref{app:likelihood}), the choice made in the baseline analysis and the effect of changing it. Significances
are in standard deviations, for correlated systematics of 2\% unless stated, and for the continuum prediction except where a row names the lattice.}
\label{tab:cvtest}
\begin{ruledtabular}
\footnotesize
\begin{tabular}{p{3.2cm}p{6.0cm}p{7.4cm}}
Assumption & Baseline & Effect of changing it\\
\hline
Dirac weight & field-induced term of another crystal, 0.03--0.04 of the free-spinon value on the lattice and 0.05--0.08 in the continuum & weight of the crystal measured in both
directions below 0.4--0.8 of it for $J=56$--62~K and up to 1.5 at 50--54~K (95\%); with the weight free no mass is excluded, and with its best-fit value at $J=56$~K only 3--3.5~K with a second-neighbor mass for either systematics, or about 2--5~K for systematics of 1\%, while at $J=50$~K the lattice excludes masses of a few kelvin\\
Spinon model & free spinons on a fixed ansatz; disorder suppresses the Landau levels and keeps the cones & alternating bonds with
$\delta=0.3$ reduce the contrast at $m=0.6$~K from 2.7--3.6\% to 0.8--0.9\% while a Landau-level gap of 1.6--2.3~K survives; no disorder strength removes it and keeps the cones; no cone and contrast below 0.4\% at $\delta\simeq0.7$ (Sec.~\ref{sec:disorder})\\
Prediction & lattice, $J=56$~K & continuum: smallest mass with penalty above 5.99 falls from 0.8--1.2~K to 0.6--0.8~K, and to
0.5--0.7~K on the lattice with a second-neighbor mass; $J=50$--62~K changes it by about 10\% (Fig.~\ref{fig:field}b); 1--2~K at
3.2--3.9 in the continuum against 1.7--4.3 on the lattice\\
Correlated systematics & 1--2\% of $C/T$, correlation length 0.3 in $\ln T$, 0.5 between fields & twice as large, which describes
the residuals less well: 1--2~K at 1.5--2.3, 3~K at about 4\\
Nuclear term & each coefficient 0.6--1.1 of the computed value & unbounded: penalty at 3~K from 58 to 44; true value at the center
of the range: 2~K at 3.7, against 3.3 at its bound\\
Temperature window & 0.4--2.6~K & without the points below 0.8~K: 1~K at about 1.2\\
Statistical errors & local scatter of each curve & scatter of the difference: penalties up to 3--4 times larger at 0.6--1~K and smaller at 2~K, significances up to twice as large\\
Significance & simulated with the tested mass true in the continuum, reliable to about 4 & 3--4.6~K above 4; larger values only by Gaussian
extrapolation\\
Not propagated & uncertainty of the weight of the other crystal, interpolation error & --\\
\end{tabular}
\end{ruledtabular}
\end{table*}

On its own, the crystal measured in both directions constrains $m$ and $w$ only jointly, and it excludes no mass. The best joint
fit, at the largest mass scanned, improves on $w=0$ by at most 2.0 in $-2\ln L$. The same crystal does limit the weight. Between 9
and 14~T its c-axis specific heat grows by no more than 0.4--0.8 of $w_{\rm other}$ at 95\%
confidence for $J=56$--62~K, so for these exchange values its own data disfavor a term of that size. For $J=50$--54~K the lattice
bound exceeds $w_{\rm other}$, because at 14~T the Fermi level of one spin species nears a van Hove singularity of the band and
the predicted increment changes shape. With the nuclear terms at their bound these limits cover only 85--87\% at $m=3$~K
(Appendix~\ref{app:likelihood}). The best-fit weight $w$ is positive by two to four standard deviations with the nuclear coefficient
fixed and consistent with zero when that coefficient is fitted. At this best-fit value no mass is excluded in the continuum or
on the lattice for $J=56$--62~K, whereas at $J=50$~K, where the best-fit weight is larger, the lattice excludes masses of a few
kelvin.

A bound on $m$ for $J=56$--62~K thus follows only if this crystal carries a Dirac weight as large as $w_{\rm other}$, and the rest of
this section assumes that it does. In the continuum, a QSH
mass of 3--4.6~K, which places the onset at 4.1--6.2~T, would make the
in-plane value smaller near 0.4--0.7~K by about 20--35\%, whereas the measured difference stays within 2.5\%. Masses of
0.6--1.5~K would make it larger by 2--8\%, the opposite sign to the measured difference below 1.2~K. On the lattice the
in-plane gap closes partly at these fields, and the sign of the predicted difference can change. At $w=w_{\rm other}$ the best
fit lies at $m=0$ and is typical of simulated data sets, with goodness-of-fit probabilities of 0.7--0.8.

The fit turns these differences into significances, which we take as $\sqrt{\Delta(-2\ln L)}$. Simulations with the continuum
prediction calibrate this measure to within 0.3 up to about four standard deviations, and we also use it for the lattice
(Appendix~\ref{app:likelihood}). Under the same premise the lattice prediction at $J=56$~K excludes masses of 3--4.6~K by more than
four standard deviations. The evidence weakens as the mass falls, to 3.1--4.3 standard deviations at 1.5--2~K and 1.7 at 1~K. In
the plane of $m$ and $w$, the 95\% level for two parameters, $\Delta(-2\ln L)=5.99$, is crossed at $m\simeq1.2$~K on the lattice
and at 0.8~K in the continuum (Fig.~\ref{fig:field}b). Masses of 1.5--6~K stay above it in every model even when the weight falls
to 0.1--0.7 of $w_{\rm other}$, so their exclusion does not need the full weight of the other crystal. At 0.6~K and below the test
loses its reach. Such masses, $D_z/J\lesssim0.04$ at mean field and 0.02 with the projected bandwidth, cannot be told apart from
$m=0$, and $m=0$ itself is untested, because the predicted difference vanishes there. Even under the favorable premise the test
thus reaches only masses above about 1~K.

How strongly masses of 1--2~K are disfavored depends on the analysis choices, which Table~\ref{tab:cvtest} varies for the
continuum prediction. Across these variants and the two predictions the significance spans 1.2 to 4.3 standard deviations. The
low end, 1.2 at 1~K, comes from dropping the points below 0.8~K. Statistical errors taken from the scatter of the difference move
the other way and can double the significance.

One of these choices is the size of the systematics, and the resolution of the calorimeter, a few percent, bears on it
directly. An error of that size that is uniform in temperature enters the calibration term, whose prior is 2\%, and changes the
test little. An error of the same size that varies with temperature acts as correlated systematics of a few percent, and masses
of 1--2~K are then disfavored by only 1.5--2.3 standard deviations in the continuum. The data prefer $f\simeq0.5\%$
(Appendix~\ref{app:likelihood}), but a single pair of runs on one crystal cannot demonstrate the reproducibility of the
instrument. The comparison therefore excludes a QSH mass of 3--4.6~K ($\Delta_{\rm ph}=6$--9~K) and disfavors one of 1--2~K only
if the field-induced term has the size measured in the other crystal. The two-direction data disfavor that premise for
$J=56$--62~K but do not rule it out.

The bound also rests on the nature of the excitations, and it disappears if the field-induced term has another origin or a much
smaller weight. The comparison treats the excitations as free spinons on a fixed ansatz, although at 9--14~T the Zeeman energy
exceeds the hopping $t$. It also needs disorder that suppresses the Landau-level state and preserves the Dirac cones, as any Dirac
description of YCOB requires. In our alternating-bond model no disorder strength does both. At the $\delta\simeq0.7$ proposed for
YCOB the cones are absent and the predicted contrast falls below 0.4\%, so the bound applies only if the disorder of YCOB is much
weaker than in that model. Table~\ref{tab:cvtest} collects these assumptions and the effect of changing each.

If the field-induced specific heat is not the closing of a sizable QSH gap, its origin lies elsewhere, and the c-axis data
constrain it. In the hydrogenated and deuterated YCOB crystals and in an $R\bar3$ lutetium bromide crystal~\cite{LiPrivate}, a
single temperature profile accounts for 98--99\% of the change of $C/T$ induced by a field along c between 2 and 9~T. Its
amplitude grows roughly linearly with field above a small offset. From 3 to 9~T its zero crossing remains at 1.0--1.1~K in the
hydrogenated and 1.3~K in the lutetium crystal, although $g\mu_BB/k_B$ grows by 9~K, and only between 9 and 14~T does it fall to
0.4--0.6~K. At 9~T the field moves an entropy of about 1\% of $3R\ln2$ from below to above 3~K. The negative part of the profile
suppresses the broad zero-field maximum of $C/T$ at 1.6--1.8~K, as Zeng \textit{et al.} noted for the hump near
1.5~K~\cite{Zeng2022}. In YCOB this maximum coincides with the partial freezing of the moments seen by muon spin relaxation,
although the Cu nuclear relaxation rate of a deuterated crystal shows no signature of it~\cite{LeeYCOB2024}. Any explanation must
therefore produce a profile that stays at a fixed temperature while the Zeeman energy triples.

Independent magnetic units in a field do not meet this requirement. Defect spins in internal fields, singlet pairs
with a distribution of gaps and Zeeman-split Dirac cones all fail to reproduce the pinned profile, even with implausibly large
concentrations (Appendix~\ref{app:likelihood}). The failure of
these models makes the case of Zeng \textit{et al.}~\cite{Zeng2022} against impurity spins quantitative. Only the gain
of $C/T$ below 0.8~K in the hydrogenated crystal, which sets in near 1.6~T and is absent in the deuterated one, can be
described in this way. It fits level crossings of singlet pairs involving about 1\% of the Cu spins if the nuclear term is
reduced by about 12\%. Because this gain lies below 0.8~K, it enters mainly the slope of the low-temperature fit of $C/T$ and
changes its intercept little. In the lutetium crystal a similar gain sets in near 2~T, but the pair description does not fit
it. The main part of the field-induced change thus remains unexplained by Dirac cones, dilute moments and pairs alike.

The specific heat leaves small masses untested, and the spin anisotropy seen by polarized neutrons does not fix
$m$ either. On deuterated YCOB these measurements
find in-plane spin fluctuations about 1.5 times stronger than out-of-plane ones near $(2/3,0)$ at 0.2~meV, which
Han \textit{et al.} attribute to DM interactions~\cite{Han2025}. Their classical model reproduces the ratio only
with both DM components and leaves $D_z/J$ open. In the mean-field spectrum of the uniform Dirac spin liquid the
two-spinon continuum at $(2/3,0)$ is empty below $0.60\,t\simeq0.64$~meV for any DM interaction, so the measured
anisotropy lies where the spinons carry no weight. Where they do carry weight, the QSH mass makes the response
anisotropic by an amount and with a sign that depend on momentum, while the momentum-integrated response stays
isotropic. At $M$ the ratio exceeds 1 by an amount of order $(2m/\omega)^2$, so a ratio of 1.5 there at 0.2~meV
would require $m\simeq0.8$~K, a mass the specific heat tests only weakly. Polarized data at $M$ could therefore reach masses that
the data near $(2/3,0)$ cannot.

The onset itself would give the sharpest form of the test, but the specific heat can hardly reach it. Reaching it requires in-plane and
c-axis data below 3~T and below about
0.1~K, where a QSH mass between a few tenths of a kelvin and 2~K suppresses the in-plane linear term. At these temperatures
the nuclear term dominates the specific heat, and the field-induced change is too small for standard
relaxation calorimetry \cite{LiPrivate}. In deuterated crystals the nuclear term is about four times smaller but still exceeds
the expected signal.

Thermal transport avoids the nuclear term, but the existing data do not decide the question. The in-plane thermal conductivity of
YCOB has no residual linear term within about 5~$\mu$W\,K$^{-2}$\,cm$^{-1}$. Phonon scattering in the same data points to a
putative spin gap of about 1.4~K, comparable to $2m$ for $m\simeq0.7$~K, that decreases in a field applied out of the
plane~\cite{Hong2022}. A gapped QSH state gives no residual thermal conductivity either, and the field was applied in one direction
only, so these data cannot separate the two field directions. Nuclear relaxation in both field directions, swept through the
expected onset, is a more direct test. In a clean crystal, however, the gauge flux alters this signature by inducing $q=0$ order
in a field~\cite{RanKoLeeWen2009}, so the absence of a closing gap along c would not by itself exclude the mass. In zero field, the absence of order in YCOB points
either to a $D_z$ below the computed onsets of Sec.~\ref{sec:theory} or to disorder, which may also explain the absence of
order in herbertsmithite.

\paragraph*{The lutetium bromide.} The same test could be made in the $R\bar3$ form of
LuCu$_3$(OH)$_6$Br$_2$[Br$_x$(OH)$_{1-x}$], whose hexagons are arranged in the Y-kapellasite pattern and which shows no magnetic
order down to 0.15~K. The linear coefficient of its specific heat is reported to grow with a c-axis field above about 2~T in one
sample and 4~T in another~\cite{Li2025CPL}. In an $R\bar3$ sample~\cite{LiPrivate}, most of the field-induced increase goes into
the slope of $C/T$. Whether the intercept also rises depends on how the slope is treated in the fit, and in the analysis of these
data it does~\cite{LiPrivate}. Applied to these data, the procedure we use for YCOB defines no onset, so the c-axis data do not
determine a mass here either. In-plane data do not exist. Data in both directions on these crystals would test the selection rule
without the random hexagon disorder of YCOB.

The field rule treats each kagome plane on its own. In the crystals the planes are stacked, and Sec.~\ref{sec:stack} asks
whether they stay independent.
\section{Stacking and interlayer monopole tunneling}
\label{sec:stack}

All three candidates are stacks of kagome planes, and Sec.~\ref{sec:theory} showed that the monopoles of neighboring
planes can couple. The rules of Secs.~\ref{sec:theory} and \ref{sec:field} hold only if this coupling does not order the stack
before the spinon mass gaps each plane. The coupling is allowed in every material and grows at low energy if $\Delta_\Phi<3/2$.
For the illustrative amplitudes we use, the QSH mass nevertheless gaps each plane first, unless $D_z/J$ lies below a threshold
between about $6\times10^{-6}$ and $10^{-2}$. The stacking then fixes only how the $q=0$ order repeats from plane to plane, and we
give the Bragg peaks at which it would appear. Site mixing finally makes the interlayer coupling random, which leads into the
disorder analysis of Sec.~\ref{sec:disorder}.

\subsection{Allowed couplings}

Two neighboring kagome planes, each described by QED$_3$, can exchange monopoles. In the tunneling channels such an exchange moves
$2\pi$ flux of the emergent gauge field from one plane to the next. The space group of the crystal decides which of these terms are
allowed. We derive them by reducing every operation that preserves a pair of planes to an operation of a single plane, for the
direct stacking of YCOB, the mirror-related stacking of Zn-barlowite and the rhombohedral stacking of herbertsmithite. In all three cases the locked group allows
four real tunneling channels $\Phi_a^\dagger(n)\Phi_b(n+1)$ and three pair channels $\Phi_a^\dagger(n)\Phi_b^\dagger(n+1)$, compared
with two and one for full spin-rotation symmetry, and the ABC stacking forbids none of them. Because each channel contains one monopole
from each plane, its dimension is $2\Delta_\Phi\simeq2.04$, which gives the RG eigenvalue $3-2\Delta_\Phi\simeq0.96$. The
decoupled-plane fixed point is therefore unstable in every material, as for the trivially stacked triangular-lattice bilayer
\cite{Luo2022} and the rhombohedrally stacked Yb delafossites, in which spin--orbit coupling opens a triplet-monopole
channel~\cite{IqbalYbLetter,IqbalYbPRB}. Symmetry thus allows the tunneling everywhere, and only its size remains to be found.

The size follows from the interlayer exchange. Of the seven channels that the locked group allows, first-order interlayer
exchange generates only the spin-rotation-invariant
triplet tunneling. The adjoint
masses at the $M$ points of neighboring planes couple at the same order, but their coupling has the eigenvalue
$3-2\Delta_{\rm adj}\simeq+0.08$ and grows only at temperatures far below $J_\perp$. To find the tunneling amplitude, we
write the lattice spin operator as $\mathbf{S}_i=c_\Phi(e^{\ii\theta_i}\bm\Phi+\mathrm{h.c.})+\dots$, where $\theta_i$ is the angle of
the $q=0$ pattern on site $i$ and $c_\Phi$ is the amplitude of the spin-triplet monopole. Inserted into the interlayer exchange, this
expansion gives
\begin{align}
\mathcal{L}_\perp&=\lambda\sum_{a=4}^{6}\left[\Phi_a^\dagger(n)\Phi_a(n+1)+\mathrm{h.c.}\right],\quad
\lambda=\frac{c_\Phi^2}{A_{\rm cell}}\lambda_{\rm cell},\nonumber\\
\lambda_{\rm cell}&=\sum_{ij}J^\perp_{ij}\cos(\theta_i-\theta_j) ,
\label{eq:lambda}
\end{align}
with $n$ the plane index and $A_{\rm cell}=\sqrt3/2$ the area of the layer cell in units of $a^2$. The tunneling amplitude is thus a
sum of interlayer exchanges, each weighted by the alignment of the two spins it joins. A bond contributes $+1$ to
$\lambda_{\rm cell}$ when it joins equal sublattices and $-1/2$ when it joins different ones. The coefficient of the pair channels
vanishes, so the tunneling reduces to the single amplitude $\lambda$, which the interlayer couplings of each material fix.

Table~\ref{tab:shells} gives this sum shell by shell. The couplings come from first-principles calculations
\cite{Liu2022,Guterding2016,Jeschke2013}, and, following Liu \textit{et al.}~\cite{Liu2022}, we assign the YCOB interlayer coupling
to the vertical Cu--Cu path. The sum is then $\lambda_{\rm cell}=+2.1$~K for YCOB and $+25$ to $+46$~K for Zn-barlowite, where the
range reflects the choice of Coulomb interaction and the number of shells included. In herbertsmithite it does not converge. With
the couplings for $U=6$~eV it runs through $-16$, $-29$, $+9$, $-9$ and $+14$~K as one to five shells are included. The other
values of $U$ behave alike, so the available couplings determine neither its sign nor its size. The published uncertainties, about
1~K per coupling in herbertsmithite \cite{Jeschke2013} and a fit deviation of 0.9~K in YCOB \cite{Liu2022}, are comparable to the
sums themselves, so the sign is not settled in YCOB either. In Zn-barlowite the size rests on the relaxed structure, since the
vertical coupling of 5~K computed for barlowite \cite{Jeschke2015} gives only $\lambda_{\rm cell}\simeq2$--14~K. The tunneling is
thus largest in Zn-barlowite, if its relaxed structure holds, small in YCOB and undetermined in herbertsmithite.

\begin{table}
\caption{The table lists the interlayer exchange shells, their $q=0$ overlap coefficients per layer cell
[Eq.~\eqref{eq:lambda}] and the resulting monopole tunneling $\lambda_{\rm cell}$, with couplings from
first-principles calculations~\cite{Liu2022,Guterding2016,Jeschke2013}. Each range of $\lambda_{\rm cell}$ covers
the Coulomb parameter and up to five shells, of which the first three are listed, and for herbertsmithite it spans
the partial sums for one to five shells. In the fourth shell of herbertsmithite the refined structure gives eight
bonds per Cu, whereas Jeschke \textit{et al.}~\cite{Jeschke2013} count six.}
\label{tab:shells}
\begin{ruledtabular}
\footnotesize
\begin{tabular}{lp{1.5cm}p{2.6cm}c}
Material & Shell coefficients & Couplings (K) & $\lambda_{\rm cell}$ (K)\\
\hline
YCOB & $+3$ & 0.7 & $+2.1$\\
Zn-barlowite & $+3,\,-6,\,-6$ & 11.0--15.4, 0.5--0.8, $-$0.4 to $-$0.7 & $+25$ to $+46$\\
Herbertsmithite & $-3,\,+9,\,-6$ & 3.7--5.3, $-$0.8 to $-$1.5, $-$4.4 to $-$6.4 & $-29$ to $+14$$^a$\\
\end{tabular}
\end{ruledtabular}
\footnotesize{$^a$The sum is not converged in the number of shells, since its sign changes from shell to shell.}
\end{table}

\subsection{Conformal mean field for a stack}

The tunneling amplitude now gives the temperature at which the stack orders. A critical plane responds to a
field that couples to its monopoles with a susceptibility $\Pi(T)$ that grows on cooling, and the stack orders once the
tunneling from both neighbors times this response reaches one. We make this precise by generalizing the variational
conformal mean field of Luo, Seifert and Balents \cite{Luo2022} from a bilayer to an infinite stack. Each plane $n$ is coupled to a mean
field $\phi_n$ conjugate to its monopoles, and the saddle point of the variational free energy gives
\begin{align}
\phi_n&=-\lambda\left(\langle\Phi_{n+1}\rangle+\langle\Phi_{n-1}\rangle\right),\nonumber\\
\langle\Phi_n\rangle&=\Pi(T)\,\phi_n+O(\phi^3),
\end{align}
where $\Pi(T)\propto T^{2\Delta_\Phi-3}$ is the integrated thermal monopole correlator of a single plane. The mean field of each plane is
set by the response of its neighbors. With $\phi_n\propto e^{\ii kn}$ the stack becomes unstable when $2|\lambda|\Pi(T_\perp)=1$,
and for $\lambda>0$ the instability occurs at $k=\pi$. Solved for the temperature, this condition gives
\begin{align}
T_\perp&=\eta_\perp\,|\lambda_{\rm cell}|\left(\frac{|\lambda_{\rm cell}|}{v/a}\right)^{(2\Delta_\Phi-2)/(3-2\Delta_\Phi)},\nonumber\\
\eta_\perp&=\left(\frac{2A_\Phi c_\Phi^2}{A_{\rm cell}}\right)^{1/(3-2\Delta_\Phi)} ,
\label{eq:Tperp}
\end{align}
where $v$ is the spinon velocity and $A_\Phi$ the amplitude of $\Pi(T)$ in units of $(v/a)^{-1}(Ta/v)^{2\Delta_\Phi-3}$
(Appendix~\ref{app:cmf}), with $\hbar=k_B=1$. The factor $(2A_\Phi)^{1/(3-2\Delta_\Phi)}\simeq5$--$30$ at $\Delta_\Phi=1.02$ depends on the
thermal regularization of the monopole correlator. The ordering temperature thus has two inputs, the sum $\lambda_{\rm cell}$
of Table~\ref{tab:shells} and the prefactor $\eta_\perp$, which contains the poorly known monopole amplitude $c_\Phi$.

How strongly $T_\perp$ depends on $\lambda_{\rm cell}$ is set by the monopole dimension, and we quote ordering temperatures at
the large-$N_f$ value $\Delta_\Phi=1.02$ and at the Monte Carlo value 1.26. The exponent of the second factor in
Eq.~\eqref{eq:Tperp} grows quickly with $\Delta_\Phi$. It is 0.04 at 1.02, where $T_\perp$ is linear in $\lambda_{\rm cell}$ to a
few percent, 0.27 at the bootstrap bound $\Delta_\Phi=1.105$ for a stable kagome DSL~\cite{HeRongSu2022}, and 1.08 at 1.26, where
$T_\perp$ grows roughly as $\lambda_{\rm cell}^2$. For herbertsmithite, whose sum does not converge, we take
$|\lambda_{\rm cell}|=8$--14~K as an illustration. Over the ranges of $\lambda_{\rm cell}$ and $J$ in Table~\ref{tab:params},
$T_\perp/\eta_\perp$ is then about 2.0~K for YCOB, 7.6--14~K for herbertsmithite and 25--47~K for Zn-barlowite at
$\Delta_\Phi=1.02$. At 1.26 the same quantities are 0.4--0.5~K, 2.0--6.5~K and 16--79~K, and Appendix~\ref{app:cmf} gives the
ratio of the three ordering temperatures at equal $\eta_\perp$. The conformal treatment requires $T_\perp\ll v/a$, which the illustrative amplitudes below satisfy. The ordering temperature itself still needs $\eta_\perp$, and therefore the monopole amplitude $c_\Phi$.

The amplitude $c_\Phi$ is not known accurately, since the available estimates spread over more than two orders of
magnitude. Fits of a monopole tail to the Gutzwiller-projected $[0,\pi]$ state give $c_\Phi^2$ between about $3\times10^{-5}$ and
$9\times10^{-4}$. Neural-network correlations at four to five lattice constants~\cite{Sun2026} point higher, to
$2\times10^{-3}$--$10^{-2}$ depending on the decay exponent, and the correlation at $r=a$ sets only a lattice-scale estimate
$c_\Phi^2\sim10^{-2}$ (Appendix~\ref{app:cmf}). Correlations
of projected Dirac fermions tend toward free fermions at long distance~\cite{Sarma2026}, so none of these estimates
bounds $c_\Phi$ in the spin liquid itself. We therefore work with the illustrative values
$c_\Phi^2\simeq10^{-4}$--$2\times10^{-3}$, for which $\eta_\perp\simeq4\times10^{-4}$--0.05 at $\Delta_\Phi=1.02$ and
$4\times10^{-6}$--0.01 at 1.26. Tail fits with $\Delta_\Phi=1.26$ give amplitudes about twice as large, which does not change
this range.

These amplitudes place the instability of the massless stack at a few kelvin at most. At $m=0$ and $\Delta_\Phi=1.02$ the upper
values give $T_\perp\simeq0.7$~K for herbertsmithite at $|\lambda_{\rm cell}|=14$~K, 2.5~K for Zn-barlowite and 0.1~K for YCOB.
At 1.26 these fall to 0.08, 0.8 and 0.005~K. A small amplitude lowers the instability scale without removing the relevance of the
tunneling, and near the lower end of the range the scale falls below the temperatures of current experiments. The monopole
dimension matters as much as the amplitude. If the monopoles had the effective value $\Delta_\Phi\simeq1.5$ of the neural-network
correlations \cite{Sun2026}, the tunneling would be marginal or weakly irrelevant. At $\Delta_\Phi=3/2$ the conformal mean field
would then give at most an exponentially small ordering temperature for weak interlayer exchange. For $\Delta_\Phi>3/2$, where the
thermal susceptibility of a plane stays finite, it would give no ordering below a threshold coupling. Whether the tunneling orders
a massless stack at all therefore depends on $\Delta_\Phi$, and where it does, the ordering temperature is uncertain by orders of magnitude.

The spinon mass decides whether this instability is ever reached. Equation~\eqref{eq:Tperp} uses the susceptibility of the
massless plane and therefore requires $T_\perp\gg T_m$. Here $T_m\sim(v/a)\,[m/(v/a)]^{1/(3-\Delta_{\rm adj})}$, with
$v=ta/\sqrt2$, is the physical gap scale of QED$_3$ that follows from the bare coupling $m$ of Eq.~\eqref{eq:mass}. Below $T_m$
each plane leaves the critical regime, and the growth of $\Pi(T)$ on which the instability rests stops. For the amplitudes we
consider, $T_\perp$ exceeds $T_m$ only for $D_z/J$ of $10^{-2}$ or less. The gap scale is about 1.5~K in YCOB for $m=0.6$~K and
3.4~K for $m=2$~K. In herbertsmithite, with the masses of Sec.~\ref{sec:herbgap}, it is 6--8~K with the mean-field bandwidth and
10--15~K with the projected one. Unlike $T_\perp$, the gap scale does not inherit the uncertainty of the monopole amplitude.

Comparing the two scales gives the condition for the tunneling to act first. Even with the largest illustrative amplitude,
$T_\perp>T_m$ holds only for $D_z/J$ below about $6\times10^{-4}$ in YCOB, $2\times10^{-3}$ in herbertsmithite and $10^{-2}$ in
Zn-barlowite at $\Delta_\Phi=1.02$. At 1.26 the thresholds drop to about $6\times10^{-6}$, $6\times10^{-5}$ and $2\times10^{-3}$.
A lattice-scale amplitude $c_\Phi^2\sim10^{-2}$ raises them about thirteenfold at $\Delta_\Phi=1.02$. The threshold of
herbertsmithite then reaches about $2\times10^{-2}$, still below its ESR range, and that of Zn-barlowite about 0.1, above it,
although $T_\perp$ in Zn-barlowite then reaches half of $v/a$. For $c_\Phi^2=2\times10^{-3}$, every threshold between the
bootstrap bound and $\Delta_\Phi=1.4$ lies below its value at 1.02 (Appendix~\ref{app:cmf}). The thresholds are thus examples for
a given amplitude and monopole dimension, and they place none of the materials on either side. Unless $D_z$ is below the relevant
threshold, the QSH mass gaps the planes before the massless instability is reached.

In that case each plane crosses over to the $q=0$ XY regime of Sec.~\ref{sec:theory} before the stack orders. The transition
temperature then depends on the stiffness and the anisotropies of that regime, which we do not compute. The interlayer coupling no
longer drives a transition, but it still fixes the stacking phase of the resulting order, given by the structures below. The
single-plane rules therefore carry over to the stacked crystals, and the stacking shows up only in how the $q=0$ order repeats along c.

The QSH mass also selects the helicity of the order, its vector chirality, which is the sense in which the spins turn around a
triangle. The mass enters through the three-point function $\langle\Phi_a\Phi_b^\dagger N_B^z\rangle$. SU(4) fixes this function
up to one coefficient, because the flavor matrix of $N_B^z$ is an SU(4) generator that rotates the two in-plane components of the spin monopole and annihilates the
third. The three-point function therefore splits the susceptibilities of the two in-plane helicities linearly in
$m$. Continuity with the gapped single plane, where the mass produces $q=0$ order~\cite{Hermele2008} and the DM
energy favors negative chirality~\cite{Zorko2019}, selects the negative chirality. With the chirality fixed in every plane, the interlayer coupling is left to set only the relative angle of the patterns in neighboring planes.

\subsection{Three-dimensional order}

\begin{figure*}
\includegraphics[width=\textwidth]{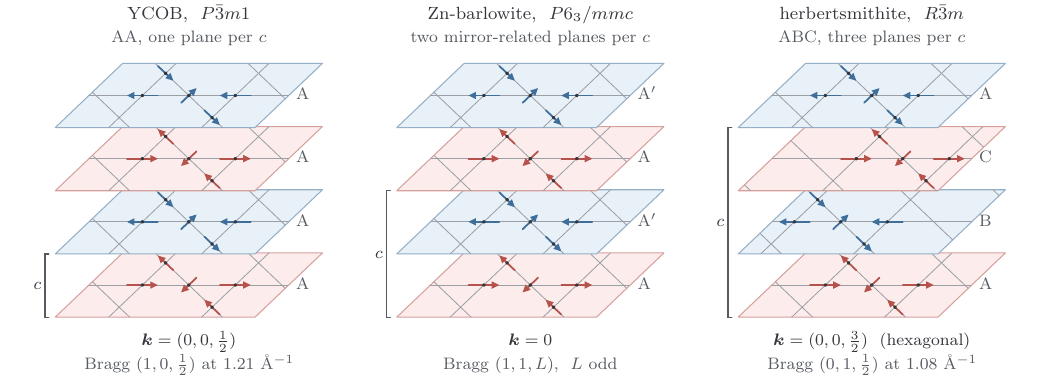}
\caption{Interlayer monopole tunneling with $\lambda>0$ selects the three-dimensional orders shown. Each plane carries the $q=0$ pattern of
negative vector chirality selected by $D_z>0$, and neighboring planes are reversed. The propagation vectors and strong
magnetic Bragg positions are indicated for each stacking.}
\label{fig:stacking}
\end{figure*}

The tunneling selects a three-dimensional structure with definite Bragg peaks. Consider
two negative-chirality planes with in-plane angles $\theta_1$ and $\theta_2$. Their interlayer energy is
$\lambda_{\rm cell}\cos(\theta_2-\theta_1)$, which is independent of the global spin angle and vanishes between planes of opposite
chirality. The interlayer coupling therefore does not compete with the chirality selected by $D_z$, whose sign is the same in all
planes, including the mirror-related planes of Zn-barlowite. For $\lambda>0$ the energy is lowest when neighboring planes carry reversed
patterns (Fig.~\ref{fig:stacking}).

The resulting magnetic reflections differ between the three stackings. In YCOB the propagation vector is $(0,0,1/2)$, with a strong
magnetic reflection at $(1,0,1/2)$, $|\mathbf{Q}|=1.21$~\AA$^{-1}$. In Zn-barlowite the magnetic cell equals the structural cell, and
the in-plane components of the two mirror-related planes are reversed. Magnetic intensity then appears at $(1,1,L)$ with odd $L$,
where the $c$-glide forbids nuclear scattering. In herbertsmithite, if $\lambda_{\rm cell}>0$, the propagation vector is $(0,0,3/2)$ in hexagonal axes, with
reflections at $-H+K+L=3n+3/2$, the first at $(0,1,1/2)$, $|\mathbf{Q}|=1.08$~\AA$^{-1}$. A search at these positions, in
samples with little site mixing, would test the predicted stacking phase and the sign of $\lambda_{\rm cell}$, although not monopole tunneling as such.

A related compound allows a comparison for direct stacking. YCu$_3$(OH)$_6$Cl$_3$ orders at 15~K with propagation vector $(0,0,1/2)$
and negative chirality \cite{Zorko2019}, which is the structure that our analysis predicts for direct stacking if
$\lambda_{\rm cell}>0$ in that compound. However, the same structure follows classically from $D_z>0$ and an antiferromagnetic
interlayer coupling, so it does not test monopole tunneling.

\subsection{Disorder in the interlayer coupling}

Site mixing makes the interlayer coupling random, both through a random tunneling amplitude and through interlayer Cu spins. Consider first a random tunneling
amplitude with zero mean. Its replica eigenvalue is $4-4\Delta_\Phi\simeq-0.08$, so it is weakly irrelevant. At second order,
however, it adds to the uniform coupling between the adjoint masses of neighboring planes. That coupling is present already at
first order, with eigenvalue $\simeq+0.08$, and grows only far below $J_\perp$. A random tunneling amplitude thus matters only
through this mass coupling.

An isolated interlayer Cu spin is irrelevant. Its coupling to the monopoles of the two planes it touches acts at a single point and
grows only if its local eigenvalue $1-\Delta_\Phi$ is positive. At the large-$N_f$ dimension this eigenvalue is $\simeq-0.02$, and
the one-loop flow $dg_{\rm imp}/d\ell=(1-\Delta_\Phi)g_{\rm imp}-g_{\rm imp}^3$ of this coupling to a real unit-normalized monopole
field keeps it irrelevant for $\Delta_\Phi\ge1$. For isotropic exchange on a three-fold axis the linear coupling vanishes
altogether, because the triplet monopole carries a nontrivial phase under $C_3$, and the remaining couplings to the triplet masses
and to the spin density are irrelevant. In-plane DM components restore the linear coupling with an amplitude of order $D_p/J$ and
the same eigenvalue. In herbertsmithite the Jahn--Teller distortion of an interlayer Cu does the same (Sec.~\ref{sec:disorder}),
since it breaks the three-fold axis locally. The amplitude is then set by the difference of the couplings to the kagome neighbors,
$-47.5$ and $-73.0$~K~\cite{HeullyAlary2025}, about 0.4 of their mean. In Zn-barlowite the interlayer Cu sits off the axis, so the
coupling is present from the start. Local symmetry thus decides whether an isolated interlayer spin couples linearly to the
monopoles, but where it does, the coupling stays irrelevant.

At the densities of the materials, however, the interlayer spins are not isolated. If they freeze or fluctuate
slowly, they act on the monopoles as a random field with the replica eigenvalue $4-2\Delta_\Phi\simeq1.96$, which
is strongly relevant. Defect spins dominate the low-temperature susceptibility of herbertsmithite and show
antiferromagnetic correlations~\cite{Norman2016}. In barlowite the off-axis interlayer Cu couples
ferromagnetically to its neighbors, with $J\simeq-205$~K~\cite{Jeschke2015}, far outside the weak-coupling regime assumed above. Frozen or
slow interlayer spins are one instance of quenched disorder acting on the Dirac theory, and Sec.~\ref{sec:disorder} asks
more generally which operators disorder reaches and how strongly.
\section{Quenched disorder}
\label{sec:disorder}

Every candidate is disordered, and this section determines which operators of the Dirac theory the disorder reaches, how strongly, and
whether it can fill the QSH gap. Random exchange grows into random masses and random VBS fields, and random DM into random masses.
Only random terms that commute with the uniform QSH mass can close its gap, and these are mainly the commuting masses, so the
disorder needed is larger than the total variance suggests. The alternating hexagons of YCOB reach at linear order only the valley
currents, which never generate a mass in the continuum. At the reported $\delta\simeq0.7$, however, lattice terms of order
$\delta^2$ feed VBS masses. For interlayer Cu in herbertsmithite the continuum criterion cannot decide, and
Sec.~\ref{sec:herbert} examines the question on the lattice.

\subsection{Which operators disorder can reach}
\label{sec:reach}

Whether a random coupling grows depends at tree level only on the dimension of the operator it reaches. In the replica description a static random coupling enters the replicated action through its covariance $\mathcal{W}$, and a
random field coupled to an operator of dimension $\Delta$ has the tree-level eigenvalue $4-2\Delta$ \cite{Thomson2017}. With the
operators of Table~\ref{tab:filter}, random exchange reaches two channels that grow, the VBS masses ($4-2\Delta=1.08$) and the VBS
monopoles ($1.96$). It also reaches the valley currents and the topological current of the gauge field~\cite{Thomson2017}, which
are marginal at tree level. Random DM interactions reach the QSH masses ($1.08$), the spin currents and the spin--valley densities. At the large-$N_f$
dimensions the VBS monopoles are thus the most relevant channel at tree level. Unless the pattern of the random exchange is protected by symmetry,
it acts as a random field on the VBS order parameter in addition to feeding random masses.

\subsection{Hexagon patterns}

\begin{figure}
\includegraphics[width=\columnwidth]{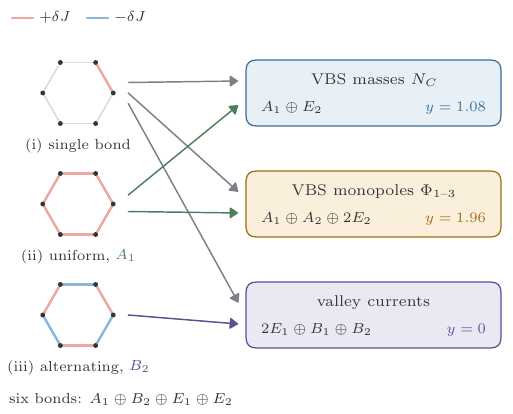}
\caption{At linear order, exchange modulations centered on a hexagon reach the continuum operators shown, labeled by
irreducible representations of the hexagon point group $C_{6v}$ and by the replica eigenvalue $y=4-2\Delta$. The alternating
pattern ($B_2$) is odd under the two-fold rotation about the hexagon center and reaches only the valley currents.}
\label{fig:hexagons}
\end{figure}

In the yttrium bromides the structural disorder sits at the hexagon centers, so the symmetry of a hexagon center decides which
operators it reaches (Fig.~\ref{fig:hexagons}). For spin-independent modulations of the exchange the relevant group is the
point group $C_{6v}$ of the ideal kagome plane, since the buckling of the oxygen ions, which reduces it to $\bar3m$, does not
distinguish bond patterns. Under this group any modulation of the six bonds of a hexagon is a sum of patterns of definite
symmetry, $A_1\oplus B_2\oplus E_1\oplus E_2$. On the
continuum side the VBS masses at the hexagon transform as $A_1\oplus E_2$, the VBS monopoles as $A_1\oplus A_2\oplus2E_2$ and the
valley currents as $2E_1\oplus B_1\oplus B_2$. A hexagon pattern can therefore reach an operator at linear order only if the two share a representation.

Whether hexagon disorder feeds random masses at linear order depends on its pattern. The alternating modulation, $\pm\delta J$
around the ring, is the pure $B_2$ pattern and is odd under the two-fold rotation about the hexagon center. Since this rotation
acts trivially on every mass and every monopole, the alternating pattern couples at linear order only to the valley currents.
The uniform modulation, in contrast, is the pure $A_1$ pattern and couples to the fully symmetric VBS mass and VBS monopole. A
single modulated bond contains all four patterns and so reaches all three channels. The alternating case applies to YCOB, where in the model of Liu \textit{et al.}~\cite{Liu2022} the displaced yttrium
produces alternating hexagons (Sec.~\ref{sec:dismat}), so at linear order its hexagon disorder reaches only the valley currents.

\subsection{Matching}

To fix the strengths of the couplings that the symmetry allows, we project local perturbations onto the Dirac zero modes of the
self-consistent mean-field state and read off the covariances of the continuum random fields (Appendix~\ref{app:disorder}). In
this bare projection a random exchange on a single bond feeds about 73\% of its variance into valley currents, 26\% into VBS
masses and 2\% into the density, which the gauge field absorbs. A random DM vector splits more evenly, with 50\% in spin--valley
densities, 25.9\% in spin currents and 24.1\% in QSH masses, independently of its orientation. The hexagon patterns behave as the
symmetry analysis requires. The alternating hexagon feeds only valley currents, and the uniform hexagon feeds only the symmetric
VBS mass once the density is removed. The VBS share of a random bond depends on the local constraint of one spinon per site.
Imposing $\langle n_i\rangle=1/2$ lowers it to about 6\% without relaxation of the hoppings, which makes the random-bond lengths
about five times longer and raises the mass thresholds by a factor of 1.5--2 (Appendix~\ref{app:disorder}). Unless stated
otherwise we quote the bare projection.

\subsection{Renormalization group}

\begin{figure*}
\includegraphics[width=0.9\textwidth]{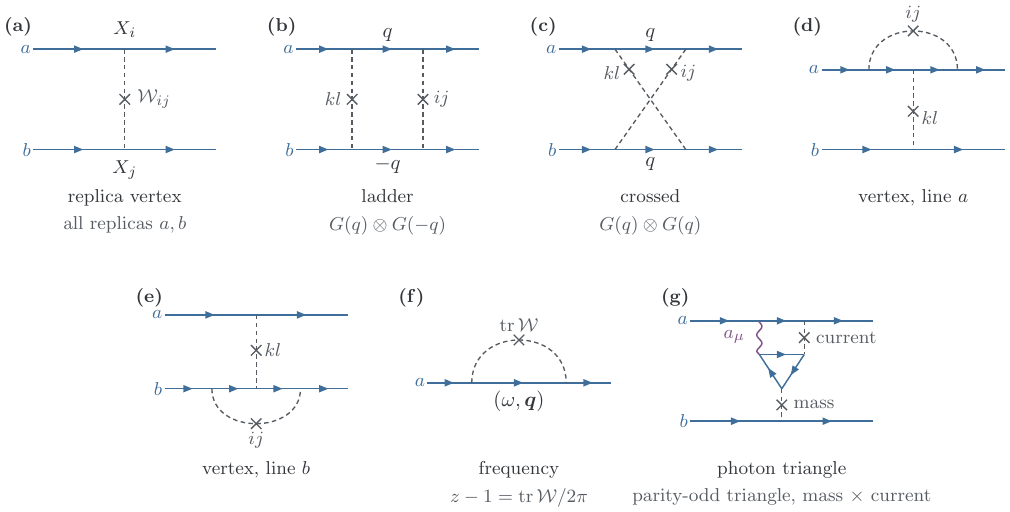}
\caption{The figure shows the one-loop diagrams of the replica renormalization group, namely the disorder vertex, the ladder
and crossed diagrams, the vertex corrections, the frequency renormalization and the parity-odd photon triangle that couples a
random mass to a random current carrying the same flavor matrix.}
\label{fig:diagrams}
\end{figure*}

The symmetry analysis gives the channels that each perturbation reaches, and the matching gives their initial strengths. Whether
these channels grow, and into what, follows from the one-loop replica renormalization group, evaluated with the large-$N_f$
dimensions of the clean theory. The flow includes the ladder, crossed and vertex diagrams, the frequency renormalization and the parity-odd
photon triangle of the emergent gauge field (Fig.~\ref{fig:diagrams}). The triangle couples each mass to the current that carries
the same flavor matrix. For isotropic disorder the flow closes on five variances, those of the VBS masses, valley currents, QSH
masses, spin currents and spin--valley densities (Appendix~\ref{app:disorder}). Its random-bond sector coincides with that of
Thomson and Sachdev~\cite{Thomson2017}, who found the random-bond instability of the kagome DSL. For random DM the two flows
differ. Our matching puts half of the DM variance into spin--valley densities, and these drive the flow off the fixed line that
Thomson and Sachdev find for random $D_z$ (Appendix~\ref{app:disorder}). For each kind of disorder the flow thus gives the length at
which it becomes strong and the channels that dominate there.

\begin{figure}[!tb]
\includegraphics[width=\columnwidth]{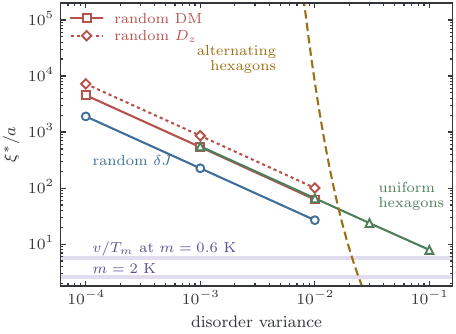}
\caption{The length $\xi^*$ at which disorder becomes strong ($\mathrm{tr}\,\mathcal{W}=1$) in the one-loop replica
renormalization group falls with the disorder variance. The curves show random exchange, with variance $(\delta J/J)^2$, random
DM taken isotropic in spin space, $\langle|\mathbf D|^2\rangle/J^2$, a random $D_z$ alone (dotted), $\langle D_z^2\rangle/J^2$,
uniform hexagon modulations occurring with probability $p$, which grow into random masses, $p(1-p)(\delta J/J)^2$, and
alternating hexagons, which feed only a random valley gauge field (dashed), $p(\delta J/J)^2$. The shaded bands mark the mass
length $\xi_m=v/T_m$ for masses $m=0.6$ and 2~K and $J=50$--62~K, with $v=ta/\sqrt2$ and $t=\chi J$. Smaller masses give larger
lengths.}
\label{fig:disorder}
\end{figure}

Random exchange and random DM grow into random masses. The disorder becomes strong at the length $\xi^*$ where
$\mathrm{tr}\,\mathcal{W}=1$, and there, for initial variances up to $10^{-2}$, the masses carry 85--92\% of the variance
(Fig.~\ref{fig:disorder}). A bond variance $(\delta J/J)^2=10^{-3}$ gives $\xi^*\simeq225$ lattice constants. Random DM, taken
isotropic in spin space, gives lengths 2.3--2.4 times longer at the same $\langle|\mathbf D|^2\rangle/J^2$. A random $D_z$ alone
keeps the spin-rotation symmetry about c and feeds a single QSH mass, the z spin currents and the z spin--valley densities. Its
lengths are about 1.6 times longer again, and at $\xi^*$ the masses carry 94--100\% of the variance (Appendix~\ref{app:disorder}).
Disorder of either kind therefore ends as random masses, at a few hundred lattice constants or more for variances of order
$10^{-3}$, and its effect on the QSH gap depends on how this length compares with the scale set by the uniform mass.

Whether disorder removes the QSH gap depends on which becomes strong first, the random couplings or the uniform mass, so
disorder can fill the gap only if $\xi^*\lesssim\xi_m$, the length at which the mass becomes strong. In the same flow the uniform
mass grows with the eigenvalue $3-\Delta_{\rm adj}=1.54$ (Appendix~\ref{app:disorder}), and the dimensionless coupling $ma/v$
therefore reaches unity at $\xi_m=a\,[v/(ma)]^{1/(3-\Delta_{\rm adj})}=v/T_m$, with $T_m$ the gap scale of Sec.~\ref{sec:stack}.
For a uniform QSH mass of 0.6~K this length is 5--6 lattice constants, and for 2~K it is 2.4--2.8. Because the mass grows under
the flow, both lie well below the free-spinon lengths $v/m$ of 13--16 and 4--5. Counting the total variance, the random couplings
reach $\mathrm{tr}\,\mathcal{W}=1$ before a uniform QSH gap of 0.6~K opens once $(\delta J/J)^2\gtrsim0.04$ or
$\langle|\mathbf D|^2\rangle/J^2\gtrsim0.1$. The total variance overstates the effect, however,
because only part of the disorder competes with the uniform mass $N_B^z$.

The part that competes is fixed by how each random term enters the squared Hamiltonian. A random term that anticommutes with
$N_B^z$ adds to the mass in quadrature, since the squared Hamiltonian is then the squared disorder term plus $m^2$, so it leaves
the gap open in every realization. A random mass $V$ that commutes with $N_B^z$, in contrast, adds to $m$ for half of the flavors
and subtracts from it for the other half, so the local gap $|m-|V||$ closes where $|V|$ reaches $m$. Only the commuting part
therefore fills the gap, and its share depends on the disorder. Random bonds generate only VBS masses, which commute with
$N_B^z$, whereas for isotropic random DM about two thirds of the mass variance anticommutes. Counting only the commuting masses,
bare random exchange fills the gap for $(\delta J/J)^2\gtrsim0.07$--0.09, a random $D_z$ for $\langle D_z^2\rangle/J^2\gtrsim0.3$
and isotropic DM for $\langle|\mathbf D|^2\rangle/J^2\gtrsim0.35$--0.4, and the commuting spin--valley densities, which act as
random potentials, lower the DM values. With $\langle n_i\rangle=1/2$ random bonds never fill the gap, because their VBS share
peaks only beyond $\xi_m$. In herbertsmithite the clean mass of Sec.~\ref{sec:herbgap} gives $\xi_m\simeq3.4$--5 lattice
constants and a bond threshold $(\delta J/J)^2\simeq0.05$--0.06 by the total variance and 0.10--0.19 by the commuting masses. At
the commuting thresholds $\mathrm{tr}\,\mathcal{W}$ is already 2--7, so all these thresholds lie at or beyond the edge of the
range where the one-loop flow is controlled and are only indicative (Appendix~\ref{app:disorder}). Random exchange and random DM
can therefore fill the QSH gap only when the disorder is strong.

The alternating hexagons of YCOB feed a different channel, the valley currents. These currents are marginally relevant,
$\pi\,dw_v/d\ell=\tfrac23w_v^2$ for the total valley-current variance $w_v$, and grow into a strong random non-Abelian gauge field
at a length that is exponentially large in $1/w_v$. Unlike random bonds and random DM, however, they never generate a mass in the
Dirac continuum. They respect a chiral symmetry of the continuum theory that every mass breaks, so diagrams built from currents
alone cannot generate a mass at any order, and the photon triangle cannot help since it requires a mass to begin with.
Valley-current disorder alone therefore cannot fill the QSH gap in the continuum. The chiral symmetry is emergent, and the
lattice breaks it at order $\delta^2$, so in YCOB a mass can enter only through these lattice terms.

Current disorder still changes the response to a uniform mass. It raises the dynamical exponent by
$z-1=\mathrm{tr}\,\mathcal{W}/2\pi$ and dresses a uniform mass by $\pm(z-1)$, with the positive sign for masses that commute with
the flavor matrix of the currents and the negative sign for those that anticommute, which generalizes the response of a Dirac
mass to a random U(1) vector potential \cite{Ludwig1994}. Valley-current disorder therefore enhances $m/v$ for the uniform QSH and
chiral masses. For the VBS masses the vertex contributes $-\tfrac13(z-1)$ and the photon triangle $-\tfrac43(z-1)$. A larger $m/v$
need not give a larger gap, however, because $z$ also enters the scaling of the gap.

The bilinear flow leaves out the VBS monopole, so the lengths of Fig.~\ref{fig:disorder} refer to the bilinears alone. At tree
level (Sec.~\ref{sec:reach}) the random VBS field has the eigenvalue $1.96$ and is the most relevant disorder channel whenever the
disorder contains $A_1$ or $E_2$ components. For the effective $\Delta_\Phi\simeq1.5$ of the neural-network wave function
\cite{Sun2026}, however, the eigenvalue drops to 0.9--1.0, slightly below the 1.08 of the masses. The scaling dimension alone
therefore does not order the two channels, and the outcome also depends on the lattice amplitude of the VBS monopole, which is
uncertain, as is that of the spin-triplet monopole in Sec.~\ref{sec:stack}. The $M$-point bond correlations of the projected
$[0,\pi]$ state show no resolvable VBS-monopole tail, which for $\Delta_\Phi=1.02$ limits the amplitude in this wave function to
$c_V^2\lesssim3\times10^{-4}$ (Appendix~\ref{app:cmf}). At the large-$N_f$ dimension and with this bound, the random VBS field
reaches strong coupling before the random masses for weak exchange disorder, but the bound alone does not settle the competition
in the materials.

A random VBS field also constrains the phases that disorder leaves behind. In two dimensions a continuously distributed random
field conjugate to the VBS order parameter excludes spontaneous bulk VBS order, including at zero temperature
\cite{ImryMa1975,AizenmanWehr1989,Greenblatt2009}. Where disorder reaches the VBS channel we therefore expect short-range
valence-bond domains, possibly with unpaired spins at defects \cite{Kimchi2018}, and whether power-law correlations survive is
open.

Taken together, random exchange and random DM fill the QSH gap only when they are strong, valley-current disorder alone does not
fill it in the continuum, and random VBS fields break any valence-bond order into domains. Section~\ref{sec:dismat} sets these
thresholds against the disorder of the three materials.

\subsection{Application to the materials}
\label{sec:dismat}

The bond disorder proposed for YCOB is too strong for the weak-disorder analysis. The model of Liu \textit{et al.}~\cite{Liu2022}
places alternating exchange with $\delta\simeq0.7$ on 70\% of the hexagons. For random orientations this amounts to a
valley-current variance $p\delta^2\simeq0.34$ in the units of Fig.~\ref{fig:disorder}, or $\mathrm{tr}\,\mathcal{W}\simeq12$, far
outside the perturbative regime, and free spinons at this strength have a finite density of states at the Fermi level and a mean
free path below one lattice constant. Symmetry still restricts what this disorder can do. The $B_2$ symmetry of these hexagons
protects the Dirac theory against random masses and random VBS monopole fields at linear order, and in the continuum the
protection of the masses extends to all orders. For $\delta\simeq0.7$, however, the lattice terms of order $\delta^2$ matter.
They make the occupation of a hexagon an $A_1$ source, and pairs of hexagons add $A_1\oplus E_2$ components. Together these give
a VBS-mass variance of about 0.3 for free spinons at fixed $\chi$, or 0.07--0.11 with the constraint $\langle n_i\rangle=1/2$, and
no symmetry forbids random VBS monopole fields at this order. Placed at random, the alternating hexagons therefore produce random
VBS masses through the lattice terms, at a strength that no perturbative treatment controls.

The randomness of the hexagons is itself in question. Li \textit{et al.}~\cite{Li2025CPL} argue that the two hexagon types are not
distributed at random, and the diffraction of Sec.~\ref{sec:materials} suggests partial long-range order. The hexagons also carry
disorder beyond the alternating bonds. The mean exchange differs between hexagons with displaced and with in-plane yttrium, a
uniform ($A_1$) modulation allowed by the local $3m$ symmetry. A displaced yttrium also removes the local inversion center and so
produces random DM interactions, and the Br/OH occupation adds bond randomness. Irradiation experiments indicate how much of this
disorder the crystals can contain. In electron-irradiated crystals point defects of at most 0.05\% suppress the magnetization
plateaus, and at most 0.26\% produce $T/H$ scaling of the specific heat, which pristine crystals do not show, so Tanaka
\textit{et al.} conclude that pristine YCOB is exceptionally clean \cite{Tanaka2026}. Random hexagons with $\delta\simeq0.7$ are
hard to reconcile with this conclusion, which therefore favors an ordered pattern. An ordered $\sqrt3\times\sqrt3$ pattern has no
component at the $M$ points and leaves the zero modes intact.

Local probes find no order and singlets with a distribution of gaps. Bromine NMR in YCOB finds no static order down to 50~mK and
a hump in the Knight shift and in $1/T_2$ near 2~K \cite{Li2024}, although by symmetry Br NMR is only weakly sensitive to the
interlayer order of Sec.~\ref{sec:stack} (Appendix~\ref{app:cmf}). In YCOB, copper nuclear quadrupole resonance (NQR) and muon
spin relaxation ($\mu$SR) find singlets alongside a majority gapless component \cite{LeeYCOB2024}. Copper NQR on powders of
Zn-barlowite and herbertsmithite finds singlets with inhomogeneous gaps, up to about half of the spins at 2~K, and rules out a
fully gapless reading of the oxygen NMR of herbertsmithite \cite{Wang2021}. These singlets with a spread of gaps are consistent
with the random VBS fields of this section acting locally, which break valence-bond order into short-range domains.

In herbertsmithite and Zn-barlowite the disorder comes from Zn/Cu site mixing, with the reported occupations collected in
Sec.~\ref{sec:materials}, and interlayer Cu enters as bond disorder around the triangles it caps. For its exchange we use the
embedded-cluster calculations of Heully-Alary \textit{et al.}~\cite{HeullyAlary2025}. The Jahn--Teller distortion of the
interlayer Cu turns each triangle it caps, one in each adjacent plane, from $J_1\simeq180$~K into two bonds of 92.9~K and one of
262.9~K, and the ion couples ferromagnetically to its six kagome neighbors with $-47.5$ and $-73.0$~K. A plane with a fraction $x$
of capped triangles therefore has an equivalent bond variance $(\delta J/J)^2\simeq0.23x$, of which the bare projection at linear
order sends 15\% into VBS masses and 84\% into valley currents. The flow gives $\xi^*\simeq11$ and 3 lattice constants for
$x=0.15$ and 0.32 with the bare projection, and 63 and 7 with the constraint, against $\xi_m\simeq3.4$--5. Because the bonds
change by about half, we also compute the full projection of a single capped triangle, which raises the VBS share of the bare
projection to about 25\% and lowers $\xi^*$ at $x=0.15$ to about 2 lattice constants without the constraint and 10 with it. The
disorder is thus strong close to the lattice scale. Valley currents, however, carry 70\% or more of the variance there, and
current disorder enhances $m/v$ for the QSH mass. The criterion $\xi^*\lesssim\xi_m$, derived for random masses, therefore cannot
decide whether interlayer Cu removes the gap, and Sec.~\ref{sec:herbdis} takes up this question on the lattice together with
kagome Zn.

\section{Herbertsmithite}
\label{sec:herbert}

In herbertsmithite the spin--orbit coupling and the ground state appear to disagree. ESR suggests a DM interaction large enough to gap the spinons
and within the computed range of onsets of order, yet no order appears, and the gaps reported by NMR and neutron scattering have
not been identified with the QSH gap. All three preceding analyses enter, the field rule of Sec.~\ref{sec:field}, the stacking
scale of Sec.~\ref{sec:stack} and the site disorder of Sec.~\ref{sec:disorder}. The temperature dependence of the oxygen Knight
shift disfavors the clean QSH state at the ESR masses. Interlayer Cu at the density of anomalous x-ray scattering leaves most of
the gap open for the larger mass and fills part of it for the smaller. Kagome Zn, in a locally constrained free-spinon model,
binds nearly free spins that do not reproduce the oxygen NMR either. These free-spinon models therefore leave the gapless
response unexplained.

\subsection{Mass and reported gaps}
\label{sec:herbgap}

The QSH mass of herbertsmithite follows from the uniform $D_z$, for which we use the ESR range $D_z=0.044$--$0.079\,J$
\cite{Zorko2008,ElShawish2010}, with $J$ the exchange that each analysis uses. The powder analysis gives $|D_z|=15(1)$~K and
$|D_p|=2(5)$~K~\cite{Zorko2008}, and the single-crystal linewidths match these values~\cite{Zorko2017}. Both analyses attribute
the room-temperature linewidth to the DM interaction, so the range is best read as an upper bound on the uniform $D_z$, and other
estimates are indeed smaller or differently oriented. Numerical linked-cluster expansions attribute the low-temperature upturn of
the bulk susceptibility to DM interactions with $D_p>|D_z|$~\cite{RigolSingh2007}, and embedded-cluster calculations give
$|D_z|\simeq1.7$~K and $|D_p|=4.73$~K~\cite{HeullyAlary2025}, a smaller value whose consequences Sec.~\ref{sec:herbknight}
examines. With $J=182$~K and $g_c=2.25$,
Eq.~\eqref{eq:mass} gives $m=2.4$--4.3~K with the mean-field bandwidth and 4.4--7.9~K with the projected one
(Sec.~\ref{sec:field}). A free-spinon QSH state with these masses makes a definite prediction. A field along c should close the
gap between 3.2 and 10.4~T, or between about 8 and 20~T if the physical gap is the scale $T_m$ of Sec.~\ref{sec:stack}, and
produce a linear specific heat with $\gamma(B_0^+)\simeq8$--27~mJ/(mol-Cu\,K$^2$), whereas an in-plane field should leave the
gap open.

The reported low-temperature gaps do not identify the QSH gap. Fu \textit{et al.}~\cite{Fu2015} measure an oxygen NMR gap in
in-plane fields of 3.2--9~T and extrapolate it to about 10~K at zero field, comparable to $2m$, but the gap shrinks as the field
grows, whereas an in-plane field leaves the QSH gap open. Neutron scattering at zero field finds a gap of 0.63(4)~meV, about 7~K,
once an impurity contribution is subtracted~\cite{Han2016}. This gap is also comparable to $2m$, and only its behavior in a field
along c could identify it with the QSH gap. The oxygen NMR of Khuntia \textit{et al.}~\cite{Khuntia2020}, taken with the field in
the plane on sites far from defects, shows a gapless response that bounds any gap below about 0.1~K. The same data limit the
spread of the exchange on those sites to $\delta J/J\le3.2\%$, and Khuntia \textit{et al.} tentatively assign a defect line to Zn
on about 6\% of the kagome sites of their sample, well above the anomalous x-ray bound. None of these measurements therefore
shows the clean QSH gap, and only the neutron gap remains a candidate for it.

Nor does the order that the QSH mass implies beyond mean field appear. For any $D_z$ the mass leads to $q=0$
order~\cite{Hermele2008}, but the computed lattice onsets of Sec.~\ref{sec:theory} lie at finite $D_z/J\simeq0.012$--0.12, a
range that contains the ESR range. Jiang \textit{et al.}~\cite{Jiang2026} place the onset at $D_z/J=0.063(4)$, inside that range,
and find the neutron structure factor of herbertsmithite, integrated over 2.5--6~meV, consistent with the spin-liquid phase of
their model, although they note that the fit does not bound $D_z$ from above. The calculations therefore leave open whether the
clean model orders at the ESR values, and the material does not order. The phase below the onset is also unsettled. Fermionic
variational states keep a small spinon gap~\cite{Ferrari2023}, as free spinons do, whereas tensor-network calculations describe
that phase as a gapless spin liquid~\cite{Lee2018}. If the clean model is gapped, the gapless oxygen NMR response points to
disorder.

\subsection{Knight shift}
\label{sec:herbknight}

The oxygen Knight shift tests the clean QSH state more directly than the gap measurements, through both its size and its
temperature dependence. An in-plane field does not commute with the QSH mass, so the in-plane spin susceptibility of the gapped
state stays finite as $T\to0$, while that of the massless state vanishes linearly in zero field. Khuntia \textit{et al.} measure
a main-line shift of about 0.20\% at 1.3~K in 2.6 and 6.7~T and 0.25\% in 4.3~T, each with an absolute uncertainty of about
0.05\%, and a chemical shift of 0.043(30)--0.096(26)\%~\cite{Khuntia2020}. The spin shift at 1.3~K and 6.7~T is therefore
0.10--0.15\%, and within these uncertainties it may lie anywhere from 0.02 to 0.23\%. With their hyperfine constant and the field
of 6.6~T, the ESR masses give 0.20--0.30\% with the projected bandwidth and 0.47--0.61\% with the mean-field one, and the massless
state gives 0.12\% and 0.39\%. The magnitude thus rules out the mean-field bandwidth for both states, and with the projected
bandwidth it separates them only weakly.

The temperature dependence is the sharper test. Between 1.3 and 4.2~K the measured shift rises linearly by 0.071(9)\% per
kelvin, a slope that does not depend on the chemical shift, and the ratio of the spin shifts at the two temperatures lies between
0.27 and 0.54 for any chemical shift within the errors. With the projected bandwidth the QSH state is nearly flat in this range,
with slopes of 0.017--0.036\% per kelvin and ratios of 0.61--0.86, whereas the massless state gives 0.048--0.058\% per kelvin and
0.30--0.46. The measured slope and ratio thus lie closer to the massless state than to the QSH state. With the mean-field
bandwidth the massless state and the QSH state at both ends of the ESR range rise about two to three times faster than measured.
The ratio alone also bounds the mass. For the model at 6.6~T and the 84th percentile of the measured ratio, it places the mass
below 3.2--3.3~K with the projected bandwidth and below 4.0~K with the mean-field one, and at the 97.5th percentile below
3.9--4.0 and 4.8~K. The zero-field model raises these bounds by up to 1~K.

The free-spinon susceptibility also overestimates the overall scale, since its maximum in
temperature, which does not depend on the mass, exceeds the measured maximum near $J/3$ by about half with the
projected bandwidth and by a factor of 2.7 with the mean-field one. Of the cases we computed (Appendix~\ref{app:field}), only the massless
state with the projected bandwidth follows the measured shift, so the Knight shift disfavors the clean QSH state at the ESR masses.

A smaller DM interaction weakens the arguments from the absence of order and from the Knight shift but leaves the gapless NMR
response. The computed $|D_z|\simeq1.7$~K~\cite{HeullyAlary2025} lies about five to eight times below the ESR range and gives
$m\simeq0.5$--1~K and $D_z/J\simeq0.009$, just below the lowest computed onset, so the argument from the absence of order needs
the ESR range. The Knight-shift test needs it as well, since the in-plane shift scales roughly with $m$, and the embedded-cluster
value lowers it to about 0.03--0.1\%, within the measured shift. The gapless oxygen NMR response, in contrast, survives the
smaller value, because the corresponding gap $2m\simeq1$--2~K still exceeds the bound of Khuntia \textit{et al.}~\cite{Khuntia2020}.
If the clean model is gapped, the gapless response therefore calls for another explanation at either value of $D_z$, and the site
disorder of Sec.~\ref{sec:disorder} is the first candidate.

\subsection{Site disorder on the lattice}
\label{sec:herbdis}

Section~\ref{sec:disorder} could not decide whether interlayer Cu fills the QSH gap, because this disorder becomes strong close to
the lattice scale and is carried mostly by valley currents. A lattice calculation is therefore needed, and it shows that interlayer
Cu alone leaves the topology of the QSH state intact and fills its spectral gap only in part (Appendix~\ref{app:disorder}). The
calculation diagonalizes the free-spinon Hamiltonian at fixed $\chi$ for the larger and smaller masses, $m=0.108t$ and $0.060t$, at
the upper and lower ends of the ESR range. How far the disorder fills the gap is measured by the density of states at the node,
which controls the low-temperature specific heat and NMR. The capped triangles shift the node and the Fermi level 0.1--0.2$t$ below
$(\sqrt3-1)t$, the energy of the clean Dirac points, so every density of states is quoted at the shifted node, as a fraction of the
massless model with the same disorder. The local constraint is omitted. Since it lowers the VBS share of the bond disorder, the flow
of Sec.~\ref{sec:dismat} implies that the omission overstates the effect of the bonds.

For the larger mass the topology survives. The Bott index \cite{LoringHastings2010} and the Chern marker of one spin species
\cite{BiancoResta2011}, which measure the quantized spin Hall response of a disordered sample, stay quantized up to $x=0.32$, an
occupation that no study reports without kagome Zn. The density of states at the node is 3--19\% of the massless value at
$x=0.15$, depending on the system size and on the energy resolution, and the disorder-averaged value is 25--30\% at $x=0.32$,
where localized states enter the gap. For the smaller mass the gap fills further. At $x=0.15$ the fraction is 15--30\% for
$L\ge36$ and larger at $L=24$, and at $x=0.32$ it reaches 65--80\%, with a Chern marker of 0.7 that rises with system size. For
the mean-field bandwidth the localized states in the gap give a linear specific heat between about 1 and
40~mJ/(mol-Cu\,K$^2$) across these cases.

The calculation omits two effects that could fill the gap further, the ferromagnetic coupling of the interlayer Cu to the plane
and the relaxation of the hoppings around it. Treated as a static moment, the interlayer Cu raises the spinon scattering rate near
the node two- to threefold through this coupling. An unconverged relaxation pushes the capped triangle toward an isolated dimer.
Within the calculation, interlayer Cu at the 15\% occupation of anomalous x-ray scattering therefore leaves most of the gap open
for the larger mass and fills part of it for the smaller, and the omitted effects could fill it further.

Kagome Zn acts differently, because it removes one spinon. In the mean field with fixed hoppings and the local constraint imposed
for each spin, each vacancy binds a free spin~1/2, a half-filled level that the constraint pins to the Fermi level, at an energy
inside the gap that depends on the size of the lattice. This level owes its existence to the way the occupation is fixed. With a
single chemical potential the vacancy binds no level in the gap, and the constraint for each spin separately is only one
spin-symmetric choice of saddle point among others (Appendix~\ref{app:disorder}), so other saddles or full projection may treat the
missing spinon differently.

The free spins dominate the density of states at low Zn fractions. From 0.1\% to 1\% Zn the thermally broadened density of
states at the Fermi level is close to that of the massless model with the same vacancies and grows with the Zn fraction without
a threshold. Unlike the massless density of states, however, it comes from the localized levels and falls roughly as $1/T$, the
response of free spins. At 5--11\%, a range that includes the 9--11\% of the diffraction studies, the levels overlap into a band
about $0.7t$ wide. Vacancies act similarly without a mass, where Gregor and Motrunich found that 5\% of vacancies give the Dirac
spin liquid a finite density of states at the Fermi level~\cite{Gregor2008}.

The bulk topology withstands the vacancies better than the gap does. For the larger mass the Bott index at half filling is 1 in
every sample up to 0.5\% Zn, although the density of states at the Fermi level is already near the massless value at 0.1\%, and it is 1
in only part of the samples from 1\% to 11\%. The Chern marker at that filling falls from about 0.8 at 0.5\% to 0.35 at 5\%, where
it ceases to grow with system size. For the smaller mass the Bott index already varies between samples at 0.5\% Zn. Above about
1\% Zn the topology therefore varies from sample to sample for both masses.

A local repulsion turns the vacancy levels into local moments. A Hartree term $Un_\uparrow n_\downarrow$ with $U=3t$, below the
bulk instability at $U_c\simeq4.3$--$4.7t$, gives moments of 0.5 to 0.9 of a spin~1/2. It also reopens a gap of 0.04--$0.1t$ at
the Fermi level on lattices of 18 and 24 cells, although this gap decreases with system size. The lowest Hartree state we found
lies 0.005--$0.013t$ per vacancy below the constrained saddle on 18 cells (Appendix~\ref{app:disorder}), so with the repulsion
the constrained saddle is not the lowest state we found.

The vacancies do not remove the disagreement between the clean QSH state and the oxygen NMR of Khuntia \textit{et al.}, taken
with the field in the plane near 6.7~T~\cite{Khuntia2020} (Sec.~\ref{sec:herbknight}). Each observable below is quoted first for
the mean-field and then for the projected bandwidth, with the constraint solved for each spin (Appendix~\ref{app:disorder}). The
main-line shift at 1.3~K is 0.55--0.68\% and 0.31--0.39\%, close to the clean in-plane value, and even the lowest 5\% of main-line
oxygens lie at 0.59\% and 0.28\%, whereas the measured spin shift is 0.10--0.15\% at 6.7~T and at most about 0.23\% within the
errors (Sec.~\ref{sec:herbknight}). The temperature dependence differs as well. The computed shift stays nearly constant below
1.3~K, whereas the measured one decreases nearly linearly down to 1.3~K, the lowest temperature measured, and extrapolates toward
zero~\cite{Khuntia2020}. Near the vacancies the disagreement is sharper. Oxygens bonded to a Cu next to a vacancy acquire shifts
with medians of 2.4--3.3\% at 6.6~T and 2.8--4.7\% in zero field, whereas the line that Khuntia \textit{et al.} assign to oxygens
next to kagome Zn is nearly unshifted. With a Hartree term the vacancy moments add a Curie susceptibility of 0.3 to 1 times the
measured maximum at 1.3~K already at 0.35\% Zn, and the same shift next to each vacancy.

The relaxation exponent gives the more model-dependent comparison. The rate of oxygens far from the vacancies, computed from the
hyperfine-weighted spin response of the two neighboring Cu, grows between 1.3 and 7~K with exponents of 2.7--3.7 and 1.8--2.8 for
every size, broadening and field we tried, faster than the measured $T^{0.84}$. Its absolute value at low temperature and its
ratio near and far from vacancies scale with the broadening, so they are not used. No treatment we tried, with either bandwidth
and with or without the Hartree term, therefore reproduces the NMR at the Zn fractions of 0.35--1\% for which we computed these
observables. The Curie term and the number of strongly shifted oxygens grow with the Zn fraction, so the disagreement only grows
toward the 6\% that Khuntia \textit{et al.} estimate for their sample.

The bound spins resemble the orphan spins that Murayama \textit{et al.} invoke for the $T/H$ scaling of the specific heat
\cite{Murayama2022}. The entropy of the orphan spins, 0.05 to 0.1 of $R\ln2$ per Cu between 1 and 5~K, would require 5--10\%
kagome Zn in this model, far above the bound of about 1\% from anomalous x-ray scattering. Murayama \textit{et al.}, however,
attribute the orphan spins to the bond randomness around interlayer Cu, which in this model adds localized states near the Fermi
level without binding a spin to each defect.

The locally constrained free-spinon description thus places vacancy-bound, nearly free moments at the Fermi level from the
smallest Zn fractions computed, but it does not reproduce the oxygen NMR. The model omits gauge fluctuations, correlations between
the Zn and Cu sites and interactions among the vacancy spins, so the gapless response of herbertsmithite remains unexplained by
these free-spinon models with kagome Zn, and other descriptions of the vacancies stay open. Exact diagonalization of the spin
model with DM interactions, for instance, finds the spins next to a nonmagnetic impurity frozen into dimers up to $D/J\simeq0.06$,
and these dimers stay strong far above the transition to the $q=0$ state at $D/J\simeq0.1$~\cite{Rousochatzakis2009}.

\subsection{High fields}
\label{sec:herbhf}

Neither the thermal conductivity nor the specific heat of herbertsmithite in high fields shows a sign of the Fermi pockets that
the free-spinon QSH state would develop above $B_0$. The pockets of the four cones would add a linear specific heat
$\gamma=(\pi/\sqrt3)N_Ak_B^2\,h/t^2$ per formula unit, independent of $m$, and a thermal conductivity
$\kappa/T=(\pi/3)(k_B^2/\hbar)\,k_Fl/d$, with $l$ the mean free path and $d$ the layer spacing. The thermal conductivity gives the
firmer limit. Huang \textit{et al.} measure it with the field along c up to 15~T and bound its residual linear term by their
resolution, 0.01~mW\,K$^{-2}$\,cm$^{-1}$, although their fitted intercepts in field lie between $-0.04$ and $-0.17$ with errors of
0.02--0.04 in the same units~\cite{Huang2021}. Murayama \textit{et al.} find no residual term at 14~T~\cite{Murayama2022}. One
unit of $k_Fl$ contributes 0.040~mW\,K$^{-2}$\,cm$^{-1}$, so these data limit coherent pockets to $k_Fl\lesssim1$--4, depending
on how the scatter of the intercepts is treated.

The specific heat points the same way, but less firmly. At 28--34~T, on crystals of uncontrolled orientation, it is independent of
field within the absolute accuracy of 5\%, with $C_p/T\propto T^{0.51(4)}$ between 1 and 2~K~\cite{Barthelemy2022}. The pockets, in
contrast, give a coefficient that rises by 21--46\% between 28 and 34~T at 1~K and exceeds the value of the measured fit at
1~K by a factor of 1.3--9 (Appendix~\ref{app:field}). Because the orientation is uncontrolled, however, part of the field
may lie in the plane, and for a field tilted away from c the gap $2m|\sin\theta|$ survives. The specific-heat
comparison is therefore only suggestive, and the limit on coherent pockets rests on the thermal conductivity.

At lower fields, single-crystal specific heat in the two orientations agrees within about 10\% up to 9~T above about 0.8~K and
separates further toward 0.4~K, with the c-axis value the larger in fields of 1~T and above. A gap closing only along c would give
this sign, whereas Han \textit{et al.} consider the low-temperature anisotropy likely to come from impurities \cite{HanChuLee2012}.
The c-axis specific heat has also been read as a signature of disorder. Along c up to 14~T the magnetic specific heat collapses as
a function of $T/H$, which Murayama \textit{et al.} assign to random singlets of orphan spins \cite{Murayama2022}. Huang
\textit{et al.}~\cite{Huang2021}, however, find that a scaling function for disordered spin liquids does not describe their data
well, a difference that Murayama \textit{et al.} attribute to their own subtraction of phonon and Schottky terms. The field
response of herbertsmithite is therefore not that of clean coherent Dirac pockets, in line with the site disorder of
Secs.~\ref{sec:dismat} and \ref{sec:herbdis}, although the oriented low-field specific heat leaves room for a small c-axis effect.

Two measurements could resolve what the free-spinon models leave open. Oxygen NMR relaxation with the field along c and in the
plane, swept through the onset fields of Sec.~\ref{sec:herbgap}, would probe the QSH gap directly, and a determination of the
kagome Zn content to about 0.1\% would test the vacancy description. The momenta of the low-energy neutron weight of YCOB raise a
separate question, which Sec.~\ref{sec:ins} takes up.

\section{The neutron spectrum of YCOB}
\label{sec:ins}

\begin{figure*}
\includegraphics[width=\textwidth]{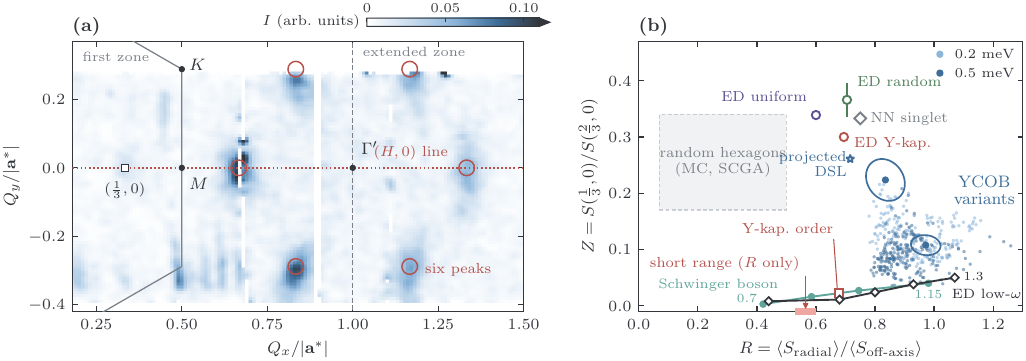}
\caption{(a) The constant-energy map of YCOB at 0.2~meV, from the source data of Zeng \textit{et al.}~\cite{Zeng2024}, shows
the six peaks (open circles) and the line $(H,0)$ through $\Gamma$ and $M$ (dotted), on which every flat-band mode of the
kagome lattice has vanishing weight. The map is smoothed for display with a Gaussian of one pixel (0.01 r.l.u.), and lines mark the first and
extended Brillouin zones. (b) The six-point test compares the ratio $R$ of radial to off-axis intensity and the weight $Z$ of the
first-zone peak between YCOB and the models. Small dots show YCOB for 438 analysis variants at 0.2 and 0.5~meV, and their spread
measures the sensitivity to the analysis. Ellipses show the counting errors, one standard deviation, for the estimator of
Table~\ref{tab:sixpoint} (lower right) and for the published intensities. The open square shows Y-kapellasite (Y-kap.) order
with equal populations of the two handednesses for the couplings of Hering \textit{et al.}~\cite{Hering2022} and Chatterjee
\textit{et al.}~\cite{Chatterjee2023}, and the bar on the $R$ axis shows its short-range correlations at the measured
correlation length, for which only $R$ was determined. Open circles show spin-1/2 exact diagonalization (ED) on 27 sites, and the
open diamond shows nearest-neighbor (NN) singlet coverings, every one of which gives $R=3/4$ and $Z=1/3$. The star marks the
Gutzwiller-projected $[0,\pi]$ DSL on 108 sites. The ED circles, the NN diamond and the star are equal-time ratios over all
energies and serve as qualitative diagnostics for data taken in a narrow window near 0.2~meV. The open black diamonds joined by a line show the
low-energy weight of the 27-site cluster for the Y-kapellasite model with $J'/J=0.18$ and $J_{\rm hex}/J=0.6$, 0.87, 1.0, 1.15
and 1.3, from left to right. The green line shows the Schwinger-boson mean field of the same model at the onset of order for
$J_{\rm hex}/J$ from 0.7 to 1.15 (the text and Table~\ref{tab:sixpoint} give its values for spin 1/2), and the dashed box shows the classical Monte
Carlo (MC) and self-consistent Gaussian (SCGA) results for random alternating hexagons with $\delta\le0.7$, whose maximum lies at
$\Gamma'$.}
\label{fig:momentum}
\end{figure*}

The conical continua in the neutron spectrum of YCOB have been read as Dirac spinons, but their low-energy weight sits on six
momenta that the clean $[0,\pi]$ state cannot reach. An ordered modulation of its exchange brings weight to these momenta only with
intensity ratios far from the measured ones, and in our free-spinon calculations hexagon disorder forms no peaks at them. The
relative intensities of the six peaks therefore provide a quantitative test for any candidate. The antiferromagnet with the bond
pattern of Y-kapellasite, proposed for these crystals before \cite{Zeng2024,Han2025,Li2025CPL,Lu2026}, matches the ratio of radial
to off-axis intensity when its uniform hexagons are 1.0--1.3 times as strong as its strong alternating bonds. Its first-zone peak,
however, is too weak unless an unexplained fall-off of the measured intensity with momentum extends to small momenta. Its spin
waves also supply only a fifth to a quarter of the quadratic specific heat, or 40--70\% if a minority of hexagons is misplaced, and
its ground state orders. None of these shortfalls excludes the antiferromagnet alone, but together they leave it, like the Dirac
spinons, out of agreement with the data, and the test sets what a future description must reproduce.

\subsection{Momentum}

The momenta come from Zeng \textit{et al.}, who measured the low-energy spin excitations of co-aligned deuterated YCOB crystals
with $x\simeq1/3$ at 0.3~K \cite{Zeng2024}. In constant-energy maps at 0.2 and 0.5~meV the spectral weight sits on six peaks
around $\Gamma'=(1,0)$ (Fig.~\ref{fig:momentum}a), each of which broadens with energy into the cross section of a cone. We call
the two peaks on the line from $\Gamma$ through $\Gamma'$, $(2/3,0)$ and $(4/3,0)$, radial, and the other four, $(1,\pm1/3)$,
$(2/3,1/3)$ and $(4/3,-1/3)$, off-axis. A weaker peak appears at $(1/3,0)$ in the first zone. Elsewhere the maps are nearly
empty. No intensity rises above background at the kagome $K$ points or at the two $M$ points they cover, $(1/2,0)$ and
$(3/2,0)$, and $\Gamma'$ carries an excess of only 5--7\% of the peak height. The six points and $(1/3,0)$ are the corners of
the Brillouin zone of a $\sqrt3\times\sqrt3$ supercell of the kagome lattice~\cite{Zeng2024,Li2025CPL}, the structural cell of
Y-kapellasite~\cite{Hering2022,Chatterjee2023}. In Y-kapellasite one hexagon in three carries a uniform exchange $J_{\rm hex}$,
and around each of the other two a strong bond $J$ and a weak bond $J'$ alternate, in one of two mirror-image arrangements that
we call handednesses. Magnetic order at the six points triples this cell, which gives the $3\times3$ period of the kagome
lattice. A candidate for YCOB thus has to put its low-energy weight on these points while leaving the $K$ and $M$ points empty
and $\Gamma'$ nearly so.

The $[0,\pi]$ Dirac spin liquid puts its low-energy weight elsewhere. Every operator of that theory carries crystal momentum
$\Gamma$ or $M$ (Sec.~\ref{sec:theory}), so in the translation-invariant state, and under weak perturbations that preserve
translations, the asymptotic spin spectral weight is confined to $\Gamma$, $\Gamma'$ and the $M$ points. The confinement holds
with or without spin--orbit coupling and with gauge fluctuations included. The free-spinon spectrum of the clean state shows the
same at finite energy. Its two-spinon continuum, the band of energies at which pairs of spinons can absorb momentum $\mathbf{Q}$,
begins at zero energy at $M$ but only at $0.60\,t$ at the six points, which is 0.64~meV at mean field and 1.2~meV with the
projected bandwidth, above both energies of the maps. The Gutzwiller-projected state cannot test the confinement on the tori we
can reach, since on 108 sites its lowest excitation already lies at $0.24\,J$, about 1.2~meV (Appendix~\ref{app:ins}).
Asymptotic weight at the six points therefore needs a strong perturbation or one that breaks translations, such as an ordered
modulation of the exchange or disorder.

An ordered Y-kapellasite modulation of the exchange keeps the Dirac nodes and adds the kagome $K$ vectors to the momenta of the
asymptotic weight. That weight can then appear at $\Gamma$, $K$, $M$ and $M+K$, but still at none of the six points. At finite
energy, however, the modulation lowers the continuum. For the couplings selected below, $J_{\rm hex}/J=1.15$--1.3 and
$J'/J=0.18$, the continuum begins at 0.06--$0.12\,t$ at $(1/3,0)$ and at 0.2--$0.55\,t$ at the six points, within the energies
of the maps at mean field. The modulated state thus reaches the measured momenta, but with the wrong weights. Between 0.2 and
$0.47\,t$ the ratio $R$ of radial to off-axis intensity is 2.2--3.2 and the ratio $Z=S(1/3,0)/S(2/3,0)$ of the first-zone peak
is 0.5--1.3, against $R=0.81$--1.08 and $Z=0.06$--0.18 in 90\% of the analyses of the maps (Sec.~\ref{sec:sixpoint}). The points
$M$ and $\Gamma'$ carry 0.6--1.3 times the radial weight, where the data show little or none (Appendix~\ref{app:ins}). The
modulated state is therefore excluded at the energies of the data by its intensity ratios, and by its momenta only
asymptotically.

Disorder could evade the selection rule, because momentum is not conserved in a single realization and scattering can carry
weight from $\Gamma$ and $M$ to other momenta. The exchange around 70\% of the hexagons is thought to alternate by a fraction
$\delta\simeq0.7$ of its mean~\cite{Liu2022}, far beyond the $\delta\gtrsim0.1$--0.2 at which the Dirac cones of free spinons
already fill in (Sec.~\ref{sec:field}). We therefore computed the free-spinon dynamical structure factor of the $[0,\pi]$ state
with alternations from 0.1 to 0.9 on large tori, for random and for periodic arrangements of the alternating hexagons
(Appendix~\ref{app:ins}). At weak alternation the calculation tests Dirac spinons that scatter, and at the proposed
$\delta\simeq0.7$ it tests a disordered spinon metal without cones. It uses fixed hoppings without projection or gauge
fluctuations, so it concerns free spinons in a disordered background and cannot stand for every disordered descendant of the
Dirac spin liquid. Within these limits disorder carries weight to many momenta, but no arrangement produces peaks on all six
points with the measured $R$, and for random hexagons the intensity at the six points exceeds its surroundings by at most 13\%.

Spinon states built on the ordered pattern do no better. The cell of the pattern holds nine sites, so with one spinon per site
each spin species fills four and a half of nine bands. A state whose hoppings repeat with the cell therefore has a Fermi surface,
which the $[0,\pi]$ state avoids because its flux doubles the cell. The one other state we examined, with zero flux through the
uniform hexagons, reaches the measured ratios when $J'=J$, but it fails in three other ways (Appendix~\ref{app:ins}). Its weight
forms no peaks, its electron and hole pockets give a linear specific heat 1.5 to 3 times the largest measured $C/T$, and with $J'$
a fifth of $J$ its radial weight drops far below the measured value. Other flux states on this cell remain unexplored.

Six sharp peaks at these momenta, with the measured ratios, are therefore not what the $[0,\pi]$ state gives, whether clean or
with an ordered modulation, and in our free-spinon calculations neither disorder nor the zero-flux state on the ordered cell
produces them. States with $2\pi/3$ flux per cell, which break time reversal and have been proposed near the magnetization
plateau at 1/9 of saturation \cite{Zheng2025PNAS,Kumar2026}, lie outside this analysis. The energy dependence of the peaks then
shows whether the weight at these momenta behaves more like spinons or like spin waves.

\subsection{Energy dependence}

The weight of the peaks reaches the lowest measured energies and grows slowly above them. Zeng \textit{et al.} report
excitations down to 0.06~meV~\cite{Zeng2024}, and in their source data the signal at $(2/3,0)$ persists between 0.06 and
0.09~meV. Between 0.2 and 0.5~meV the intensity of the peaks, integrated over the plane, grows as $\omega^{0.2}$ to $\omega^{0.5}$
when it is summed over discs or fitted with Gaussian peaks. Lorentzian peaks, which describe the data slightly less well, give
$\omega^{0.65}$ to $\omega^{0.9}$. These exponents rest on two maps and fixed apertures, so we read them as effective growth rates
(Appendix~\ref{app:ins}).

Critical continua and spin waves predict different growth rates for this weight. A critical continuum centered on a wave vector
fills, at energy $\omega$, a disc of radius proportional to $\omega$, and if the operator that creates the excitations has scaling
dimension $\Delta$ the weight integrated over the disc grows as $\omega^{2\Delta-1}$. For the Dirac spin liquid this gives at
least $\omega^{1.2}$ for the monopoles once the bootstrap bound of Sec.~\ref{sec:theory} is respected and $\omega^{1.5}$ at the
Monte Carlo estimate of their dimension, $\omega^{1.9}$ for the adjoint operators of QED$_3$, and $\omega^3$ for free spinons.
The spin waves of an ordered magnet set the opposite limit, $\omega^0$, because the weight of a Goldstone mode integrated over
its cone does not depend on energy. The measured growth lies between these limits. It is slower than every Dirac value, although
the Lorentzian estimate comes within about 0.3 of the monopoles. Apertures of fixed size, however, capture a falling fraction of
a cone that widens with energy and so lower the apparent exponent. Without a forward model of the apertures the growth therefore
does not weigh against Dirac spinons.

The line shapes separate the two pictures, but only at higher energy. The peak widths grow linearly with energy, and the slope
gives a velocity of 6.0--6.9~meV\,\AA\ if the weight fills each cone, as for spinons, or $10.7\pm0.5$~meV\,\AA\ if it sits on a
ring of radius $\omega/v$ around each point, as for undamped spin waves (Appendix~\ref{app:ins}). Up to 0.6~meV the two shapes
fit the cuts equally well. At 0.8--1.0~meV, however, a ring would be two to three times wider than the measured broadening, and
Zeng \textit{et al.} see no ring at any energy \cite{Zeng2024}. The absence of rings therefore counts against undamped spin
waves, although branches of different velocity would blur a ring.

The two velocities also fix how much of the measured specific heat each kind of excitation accounts for. Four Dirac cones with the cone velocity give a quadratic coefficient of 0.11--0.15~J\,mol-Cu$^{-1}$\,K$^{-3}$,
which overlaps the measured 0.100--0.124. The three Goldstone branches of a noncollinear magnet with the ring velocity
give only 0.022--0.026, a fifth to a quarter of it. The zero-field specific heat thus favors Dirac cones, and the case against them
rests on the momenta and on the field dependence of the specific heat (Sec.~\ref{sec:field}).

\subsection{Six-point intensities}
\label{sec:sixpoint}

\begin{figure*}[t]
\includegraphics[width=\textwidth]{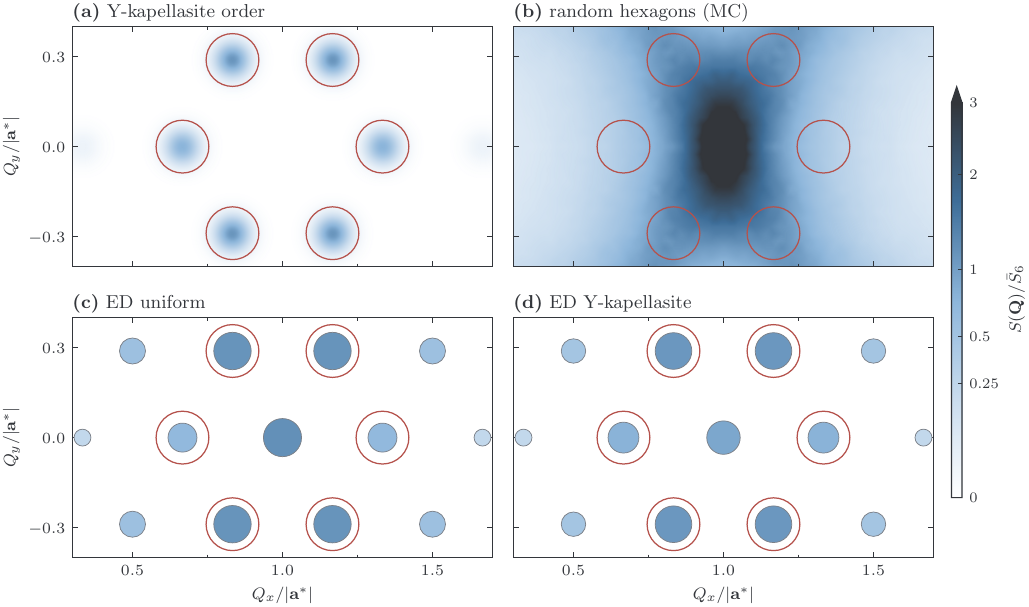}
\caption{Static structure factors in the window of Fig.~\ref{fig:momentum}(a), each normalized to its six-point mean, are
shown for classical Y-kapellasite order with equal populations of the two handednesses, for random alternating hexagons from
classical Monte Carlo ($p=0.7$, $\delta=0.7$, $T=0.01\,J$), and for spin-1/2 exact diagonalization on 27 sites for the uniform
model and for the Y-kapellasite model averaged over handedness (discs on the cluster momenta). Open circles mark the six peaks of the data.}
\label{fig:models}
\end{figure*}

The relative intensities of the peaks discriminate between candidate correlations, and symmetry reduces them to two numbers.
The Cu sites sit at half-integer lattice coordinates measured from the hexagon center, so the equal-time structure factor of any
spin configuration obeys $S(\mathbf{Q})=S(2\mathbf{G}-\mathbf{Q})$ for every reciprocal vector $\mathbf{G}$, and the dynamical
structure factor obeys it whenever inversion or time reversal holds on average. With $\mathbf{G}=\Gamma'$ the two radial peaks
are equivalent, and the four off-axis peaks are equivalent when the two handednesses are equally populated. The pattern therefore
reduces to the two ratios already used for the modulated state, $R$ of the mean radial to the mean off-axis intensity and
$Z=S(1/3,0)/S(2/3,0)$.

\begin{table}[t]
\caption{The upper part lists the six-point intensities of YCOB at 0.2~meV, divided by the squared Cu$^{2+}$ form factor (units of
$10^{-4}$), from two-dimensional Gaussian fits with local backgrounds, a variant that gives $R=0.97$. Peaks marked $^\dagger$ have
their centers just outside the measured region. The lower part lists $R$ and $Z$ for the data and for the models of
Sec.~\ref{sec:ins}. Model values are equal-time or static ratios over all energies, whereas the data cover a narrow window near
0.2~meV. The rows marked low energy give the weight inside the ground-state manifold of the cluster, with $J_{\rm hex}/J$ in
parentheses, and the weight of the Schwinger-boson mean field at $\kappa=1$ for $J_{\rm hex}/J=1.15$--1.40.}
\label{tab:sixpoint}
\begin{ruledtabular}
\footnotesize
\begin{tabular}{lcc}
Peak & $|\mathbf{Q}|$ (\AA$^{-1}$) & $I/f^2$\\
\hline
$(2/3,0)$ & 0.724 & $9.5\pm0.5$\\
$(4/3,0)$ & 1.449 & $7.6\pm0.5$\\
$(1,-1/3)$ & 0.958 & $9.5\pm0.4$\\
$(2/3,1/3)^\dagger$ & 0.958 & $9.2\pm0.7$\\
$(1,1/3)^\dagger$ & 1.306 & $8.1\pm0.7$\\
$(4/3,-1/3)$ & 1.306 & $8.0\pm0.5$\\
$(1/3,0)$ & 0.362 & $1.0\pm0.2$\\
\hline
 & $R$ & $Z$\\
\hline
data & 0.81--1.08$^b$ & 0.06--0.18$^b$\\
$R\bar3$ Lu crystal, 0.3--0.5~meV & 0.7--1.4 & $<0.24$\\
Y-kapellasite order & 0.67 & 0.014--0.03\\
short-range Y-kapellasite & 0.53--0.60 & --\\
random hexagons (classical) & 0.07--0.50$^a$ & 0.17--0.34\\
ED uniform & 0.60 & 0.34\\
ED Y-kapellasite & 0.68--0.71 & 0.30\\
ED random hexagons & 0.69--0.72 & 0.34--0.40\\
ED Y-kap., low energy (1.0) & 0.80 & 0.024\\
ED Y-kap., low energy (1.15) & 0.93 & 0.038\\
ED Y-kap., low energy (1.3) & 1.07 & 0.050\\
Schwinger bosons, low energy & 0.86--1.03 & 0.039--0.052\\
projected $[0,\pi]$ DSL, 108 sites & 0.72 & 0.26\\
\end{tabular}
\end{ruledtabular}
\footnotesize{$^a$For $\delta\le0.7$, rising to 0.78 at $\delta=1$, where $\Gamma'$ dominates.}
\footnotesize{$^b$Range of 90\% of the analysis variants, which include the published intensities. All variants give $R=0.78$--1.26 and $Z=0.04$--0.22.}
\end{table}

We extract $R$ and $Z$ from the maps after division by the Cu$^{2+}$ form factor, with several peak shapes, backgrounds and
treatments of the detector gap through $(2/3,0)$ (Appendix~\ref{app:ins}). Over the 438 combinations, 90\% give $R=0.81$--1.08
and $Z=0.06$--0.18 (Fig.~\ref{fig:momentum}b and Table~\ref{tab:sixpoint}). The spread exceeds the counting errors, typically
0.06 in $R$ and 0.02 in $Z$, so these ranges measure the sensitivity to the analysis. One systematic effect is not understood.
The two radial peaks, which the symmetry requires to be equal, differ by 20\% or more, the one at larger $|\mathbf{Q}|$ being
weaker. A factor that falls with $|\mathbf{Q}|$ beyond the form factor describes the difference, and an anisotropic form factor
of the Cu hole or absorption in the sample assembly could produce it. Because the radial and off-axis peaks have nearly the same
mean $|\mathbf{Q}|$, this fall-off lowers $R$ by only 0.03--0.1, but if it continued into the first zone it would lower $Z$ to
0.04--0.11. The fall-off therefore matters little for $R$ and leaves $Z$ less certain.

\subsection{Candidate correlations}

Measured against these ranges, several correlations fail. Classical order on the Y-kapellasite pattern~\cite{Hering2022} gives
$R=0.67$ and $Z$ below 0.05, whatever the populations of the two handednesses and the orientation of the spin plane. The typical
analysis places the data four counting standard deviations above this value of $R$, but analyses with isotropic peak shapes come
much closer, so we regard classical order as disfavored without excluding it. Random alternating hexagons with the parameters of
Liu \textit{et al.}~\cite{Liu2022} fail more clearly. Classical simulations put the maximum of their structure factor at
$\Gamma'$ for every fraction, alternation strength and temperature studied (Fig.~\ref{fig:models}), where the data show only an
excess of 5--7\% of the peak height.

Classical correlations miss the radial peaks for a simple reason. The soft modes of a classical kagome antiferromagnet are the
flat-band modes, spin configurations that alternate around a single hexagon. The Fourier amplitude of such a mode vanishes on
the whole line $(H,0)$, which contains the radial peaks and $(1/3,0)$, so correlations built from these modes give $R=0$, and
$R$ grows only with the weight outside the flat band. The measured $R\simeq0.8$--1 therefore requires correlations that break
the local constraint of zero spin per triangle more strongly than classical order does.

Short-range singlets break it and fail on the first-zone peak. In any covering of the lattice by nearest-neighbor singlets each
bond direction carries a third of the dimers, so every covering has the same structure factor, with $R=3/4$ and $Z=1/3$. The
measured $Z$ lies below 1/3 in every analysis. The equal-time correlations of spin-1/2 clusters of 27 sites share this defect,
with $Z=0.30$--0.40 for the uniform model, for the Y-kapellasite model and for random hexagons (Fig.~\ref{fig:models}).

Equal-time correlations, however, sum over all energies, whereas the data cover only energies below 1~meV. For the spin-1/2
Y-kapellasite model the low-energy part can be isolated. Zeng \textit{et al.} noted that the six points are the ordering wave
vectors of this model~\cite{Zeng2024}, and it has since been studied with spin waves, classical dynamics and the density-matrix
renormalization group~\cite{Han2025,Lu2026}. On a cluster of 27 sites, the smallest whose momenta include all six points, it has
two degenerate ground states of total spin 1/2, and the next level lies about $0.3\,J$ higher, above the energies of the data.
Below that level the only weight comes from the matrix elements of the spin operator between the two ground states. These matrix
elements transfer the difference of the two ground-state momenta, which is why the weight sits on the six points. In an ordered
magnet such nearly degenerate lowest levels, the tower of states, build the ordered moment, and their matrix elements give the
moment pattern site by site. A spin wave of long wavelength is a slow rotation of that pattern, so near the ordering wave vectors
its intensity is proportional to the squared Fourier amplitude of the pattern. We therefore take the ratios of these matrix
elements as the cluster estimate of the low-energy $R$ and $Z$. The estimate presupposes a state at or near this order, and no
second cluster that contains the six points is within reach to test its dependence on size.

On this estimate the model passes the test in $R$ and fails it in $Z$. The ratio $R$ grows nearly linearly with $J_{\rm hex}/J$,
from 0.44 at 0.6 to 1.07 at 1.3 for $J'/J=0.18$, and depends little on $J'$, so the measured range selects $J_{\rm hex}/J=1.0$--1.3
(Fig.~\ref{fig:momentum}b). Over the same range $Z$ is 0.02--0.05, below the measured 0.06--0.18 unless the unexplained fall-off
extends into the first zone. Jointly in $R$ and $Z$ the typical analysis lies four counting standard deviations from the model,
against six for classical order and eleven for dimer coverings. These distances, however, overstate the significance of the miss
in $Z$, because the spread between analyses is larger than the counting error in $Z$ and the published intensities give
$Z=0.22\pm0.04$.

Both numbers follow from the two inequivalent Cu sites of the pattern, those on the uniform hexagons (Cu1) and those between
them (Cu2). In the classical state the Cu2 moments form a $120^\circ$ pattern of unit vectors $\mathbf{e}$, and every Cu1 moment is
a combination $-\alpha\,\mathbf{e}_J+\beta\,\mathbf{e}_{J'}$ of the two Cu2 moments at the far ends of its $J$ and $J'$ bonds. For
any texture of this form the Cu1 amplitudes cancel at the radial points, and
\begin{equation}
R=\frac{9}{(1+\alpha-\beta)^2+9(\alpha+\beta)^2},\quad Z=\frac{(1-2\alpha+2\beta)^2}{9}.
\label{eq:texture}
\end{equation}
The ratio $R$ thus measures mainly the size of the Cu1 moments relative to the Cu2 moments, and $Z$ mainly their direction. Cu2 moments
10--30\% larger than the Cu1 moments give $R=0.79$--1.08. In the 27-site ground states at $J_{\rm hex}/J=1.15$ the Cu2 moment is
1.20 times the Cu1 moment, within this range, because the Cu1 spins fluctuate more strongly inside their hexagons. The direction is
harder to match. A value of $Z$ near 0.1 needs either $\alpha\simeq\beta$
or $\alpha-\beta\simeq1$. The first arises only for a ferromagnetic $J'$ of the size of $J$, which every published estimate for
these compounds excludes~\cite{Liu2022,Chatterjee2023}. The second arises when the exchange on the uniform hexagons is weak and
each Cu1 moment turns away from both of its Cu2 neighbors. Textures on this branch with Cu1 moments 7--23\% shorter than the
Cu2 moments pass both ratios, but the 27-site cluster moves away from them as $J_{\rm hex}/J$ falls, with $R=0.44$ at 0.6, so no
coupling we studied reaches them.

Schwinger-boson mean-field theory, in which magnetic order appears as the condensation of bosonic spinons, puts the weight on the
same momenta by a different route. Its condensing mode has weight only on the six points, and for spin 1/2 it gives $R=0.86$ at
$J_{\rm hex}/J=1.15$ and 0.93--1.03 at 1.25--1.40, inside the measured range. The theory also places the measured growth of the
weight with energy near the ordering transition (Appendix~\ref{app:ins}). Mean-field theory, however, overestimates the tendency
to order, so this placement is no more than an illustration. The cluster and the mean-field theory both depend only on ratios of
the couplings, so the absolute scale of the exchange has to come from another measurement.

\subsection{Exchange scale, specific heat and order}

The susceptibility of the same crystals sets the overall scale. Zeng \textit{et al.} obtain a Curie--Weiss temperature of about
$-79$~K from a fit above 150~K \cite{Zeng2022}. For the model this window is not yet asymptotic, so we fit the computed inverse
susceptibility in the same way. A linear fit between 150 and 300~K returns 1.4 times the mean exchange $(J_{\rm hex}+J+J')/3$, and
the measured value therefore corresponds to a mean exchange of 54--57~K, within the 50--62~K of Table~\ref{tab:params}, or to
$J\simeq68$--76~K for $J_{\rm hex}/J=1.0$--1.3. Crystals of another composition give $-58$~K~\cite{Liu2022}, which would mean
43--44~K. The scale is therefore uncertain by about 20\%, and quantities that go as $1/J^2$ by about 40\%. Two further quantities
come out close to the measured ones at this scale. Linear spin waves give a velocity of 10.2~meV\,\AA\ for the two slower branches
at $J_{\rm hex}/J=1.15$, against the $10.7\pm0.5$~meV\,\AA\ of the ring, and the plateau at one third of saturation begins at
46~T on 27 sites and at 41~T on 18 sites, against a measured onset near 50~T in crystals of a related composition
\cite{Suetsugu2024,Jeon2024}.

Beyond the exchange scale, the model rests on one structural assumption. When the hexagons are placed at random, our classical
calculations put the maximum at $\Gamma'$, so the model needs the hexagons of the neutron crystals to order in the Y-kapellasite
pattern over the magnetic correlation length. That length is 80--180~\AA\ \cite{Zeng2024}, and the broadening of the peaks may
limit it. The average structure of these crystals shows no such order. Only indirect evidence supports it, from superstructure
reflections of this cell in a related crystal and from the argument of Li \textit{et al.}~\cite{Li2025CPL} that the hexagons are
not random (Secs.~\ref{sec:materials} and \ref{sec:dismat}). Where the hexagons do order, the spins behave in two ways.
Y$_3$Cu$_9$(OH)$_{19}$Br$_8$ shows a magnetic transition near 2.2~K \cite{Kremer2025}. The $R\bar3$ lutetium bromide, whose
hexagon superstructure is seen by diffraction although Br and OH still mix on one site, shows no order down to 0.15~K
\cite{Li2025CPL}, and a constant-energy map of one such crystal \cite{LiPrivate} shows the same six momenta with $R\simeq0.95$,
within a range of 0.7--1.4, and an excess at $\Gamma'$ no smaller than in YCOB (Appendix~\ref{app:ins}). The six momenta thus
appear in a crystal whose hexagons order but whose spins do not.

Earlier calculations have tested the model against the specific heat in two ways, through the shape of $C/T$ and through the
size of its quadratic term. Lu \textit{et al.} found that the ordered phase of the model has a shoulder in $C/T$ that the bromides
lack. They also found a spin-liquid phase without the shoulder, but only for weak bonds at least 0.7 times the strong ones, far
from every estimate of the couplings, and its equal-time structure factor has no sharp peaks~\cite{Lu2026}. Estimates of the
quadratic term used exchange scales well above that of the susceptibility. Zeng \textit{et al.} computed the spin waves of the
ordered state with $J_{\rm hex}=J=39.3$~meV, about six times that scale, and concluded that the low-energy excitations of YCOB lie
beyond small perturbations of that order. Their estimate that magnons give a third of the quadratic specific heat uses the velocity
of the spinon cones~\cite{Zeng2024}. Han \textit{et al.} found the spin-wave specific heat forty times below the measured one for
$J_{\rm hex}=J=30$~meV and noted that this exchange is too large~\cite{Han2025}. Since the coefficient scales as $1/J^2$, the
factor falls to about two at the scale of the susceptibility.

At the scale of the susceptibility and with the measured velocity, we find that spin waves supply a fifth to a quarter of the
quadratic coefficient, or 0.4--0.7 of it if a minority of hexagons is misplaced, and that they give no maximum of $C/T$ near
1.6~K, where the measured $C/T$ has one. Between a fifth and four fifths of the low-temperature entropy, 6.6--7.1\% of $R\ln2$
below 3~K, thus appear to belong to excitations that the model does not contain. The shortfall closes only if the hexagons are
partly misplaced and the exchange lies at the low end of its range. Nor can the missing excitations be Zeeman-split Dirac cones.
Such cones would add 23--28~mJ\,mol-Cu$^{-1}$\,K$^{-2}$ per tesla to $C/T$ at low temperature, whereas the measured gain below
0.8~K is 3 in the same units in the hydrogenated crystal and zero in the deuterated one~\cite{LiPrivate}.

Two further observations are in tension with the model, and a third with the neutron data themselves. The ground state of the
model orders, whereas no magnetic order is detected in YCOB down to 50~mK~\cite{Zeng2022}, and muon spin relaxation shows only
partial freezing below about 1.6~K in crystals of a neighboring composition~\cite{LeeYCOB2024}. Misplaced hexagons could turn
order into such freezing, but the lutetium bromides point the other way. There the $R\bar3$ crystals, whose hexagons order, show
no magnetic order, while the $P\bar3m1$ crystals order near 1.5~K~\cite{Li2025CPL}. The polarization of the fluctuations raises a
second difficulty. Polarized neutrons find in-plane fluctuations 1.5 times the out-of-plane ones~\cite{Han2025}, whereas spin
waves with the spins in the kagome plane, the plane that $D_z$ favors, give 0.17, and spin planes of random orientation give 1.0
(Appendix~\ref{app:ins}). The ratio thus disfavors order pinned to the kagome plane, but $D_z$ in YCOB is unknown. The third
observation concerns the data alone. The Cu nuclear relaxation rate of the crystals studied by muon spin relaxation falls as
$T^{1.35}$ below 8~K~\cite{LeeYCOB2024}. A local response that grows as $\omega^{a}$ gives a rate proportional to $T^{a}$, so the
neutron exponents of 0.2--0.9 imply a slower fall, a mismatch that no candidate considered here explains.

\subsection{Consequences for the bromides}

The six-point pattern of YCOB is thus not that of the $[0,\pi]$ Dirac spin liquid, whether clean, modulated or, in free-spinon
calculations, disordered. The Y-kapellasite antiferromagnet, the one candidate we found that reproduces $R$, falls short in three
ways. It misses $Z$ unless the unexplained fall-off of the intensity with momentum continues into the first zone, it supplies too
little of the specific heat unless its hexagons are partly misplaced and its exchange is low, and it orders where YCOB does not.
Each shortfall depends on an assumption, but the model needs all of them to be favorable at once. A description that succeeds must
keep what the model gets right and supply what it lacks. Within textures of the form of Eq.~(\ref{eq:texture}), it must give Cu2
moments, or their dynamical counterpart, 10--30\% larger than the Cu1 moments and a first-zone weight of 0.04--0.22 of the radial
one, and it needs between 1.4 and 5 times the low-energy states of the Goldstone modes.

Within the Y-kapellasite model the ratio $R$ points to $J_{\rm hex}/J$ between 1.0 and 1.3. That range lies above the
first-principles value 0.87 for the chloride~\cite{Hering2022} and near the $J_{\rm hex}\simeq J$ that spin waves give for
Y-kapellasite itself~\cite{Chatterjee2023}. It lies well above the 0.59 implied by the parametrization of Liu
\textit{et al.}~\cite{Liu2022}, in which the uniform hexagons carry the mean exchange and the strong bonds $1+\delta$ times as
much. That last comparison bears on the rest of the paper, because Secs.~\ref{sec:field} and \ref{sec:disorder} use this
parametrization with random hexagons, whereas this section needs ordered ones. The two premises are alternatives, and a
diffraction search for hexagon order in the neutron crystals would decide between them. If the hexagons order, neither the
neutron maps nor the specific heat shows measurable Dirac weight in these crystals, since the six peaks follow the ordered
pattern and the deuterated crystals show no field-induced gain of $C/T$ below 0.8~K. The question for the bromides then becomes
which excitations carry much of the low-temperature entropy of a magnet that sits at the edge of order without ordering.
\section{Conclusions and outlook}
\label{sec:conclusions}

Treated together under the symmetry of the refined structures, spin--orbit coupling, stacking and disorder reach only a few
operators of the kagome Dirac spin liquid, and these operators obey two selection rules that rest on symmetry alone. One concerns momentum. Every
operator of the clean $[0,\pi]$ state sits at $\Gamma$ or $M$ in the Brillouin zone, so the state puts no low-energy neutron
weight elsewhere. The other concerns the field. The only allowed mass, the QSH mass produced by $D_z$, has its spin axis pinned
to c by the three-fold axis, so with the mean-field state held fixed a weak magnetic field removes the spinon gap only if applied
along c. Stacking and disorder can undo these rules only under limited conditions.

Stacking undoes the rules only if $D_z$ is small. The monopoles of neighboring planes couple relevantly for $\Delta_\Phi<3/2$,
which the Monte Carlo estimate satisfies and the bootstrap bound does not ensure, but with the tunneling amplitudes of
Sec.~\ref{sec:stack} the QSH mass gaps the planes first. The monopole amplitude itself is not determined, and neural-network
correlations that decay as $r^{-3}$~\cite{Sun2026} would, if asymptotic, make the tunneling marginal. Disorder undoes them only
if it is strong. In the continuum, random exchange and random DM can fill a uniform QSH gap of 0.6~K only for variances above
about 0.07--0.09 and 0.3--0.4, respectively. These thresholds lie beyond the controlled flow and count only the random masses that
commute with the uniform one. An alternating hexagon, by its $B_2$ symmetry, feeds no random masses at linear order, and none at
any order in the continuum. At the alternation of YCOB, however, the lattice terms of second order lift this protection, and
random hexagons there lie outside the weak-disorder analysis. Unless $D_z$ is small or the disorder strong, the single-plane rules
therefore carry over to the stacked and disordered crystals.

Applied to YCOB, the rules and the measured weights show that neither the specific heat nor the neutron continua requires Dirac
spinons, within the assumptions of Secs.~\ref{sec:field} and \ref{sec:ins}, and the momenta of the neutron weight speak against
the $[0,\pi]$ state. The bromides do not fit the nearest alternative either. A Heisenberg antiferromagnet on the Y-kapellasite
pattern reproduces the intensity ratio of the two kinds of peaks, through moments about 20\% larger on the sites between the
uniform hexagons. It misses the first-zone peak if the measured intensities are taken at face value, its spin waves leave
30--80\% of the $T^2$ term of the specific heat unexplained, and it orders where YCOB does not. No single shortfall excludes it,
but it needs all of them resolved at once. The measured intensities and specific heat thus set what a successful description must
do. The main question that the bromides leave open is the origin of much of the low-temperature entropy, which responds weakly to
a field and appears in the lutetium crystal as well.

The specific heat does not yet fix the QSH mass of YCOB. The crystal measured in both field directions rules out no QSH mass on its
own. It limits a field-induced term below the size measured in a different crystal for $J=56$--62~K, but not for $J=50$--54~K. A
bound on the mass therefore needs two further conditions, that the term of that other crystal carries over and that disorder
suppresses the Landau levels but leaves the cones intact. Our alternating-bond model does not achieve the second. Even with both
conditions, the strength of the bound for masses of 1--2~K depends on the calorimetric error model. The two-direction data and
nanocalorimetry also disagree at 9--12~T, and masses of 0.6~K or less, or none, remain untested. Some data lie outside this
analysis. We do not address the plateau specific heat~\cite{Zheng2025PRX} or the oscillations near the
plateau~\cite{Zheng2025PNAS}, and the Cu relaxation rate~\cite{LeeYCOB2024} falls faster than the neutron weight grows, a mismatch
that no candidate considered here explains.

\begin{table*}[t]
\caption{For each probe, we list the predictions of this work, the status of the existing data and the measurements that would address the question.}
\label{tab:probes}
\begin{ruledtabular}
\footnotesize
\begin{tabular}{p{2.2cm}p{4.6cm}p{5.0cm}p{4.6cm}}
Probe & Prediction & Status & Proposed measurement\\
\hline
Specific heat in a field & on a fixed ansatz, linear term above $g_c\mu_BB_0=2m$ only for $\mathbf{B}\parallel c$ &
YCOB: both directions agree within 2--3\% at 9--14~T \cite{LiPrivate}, conditional test of Sec.~\ref{sec:field}; nanocalorimetry
13--20\% higher in plane at 9--12~T \cite{Zheng2025PRX}; $R\bar3$ Lu: c-axis onsets of 2 and 4~T \cite{Li2025CPL} &
both directions on characterized crystals of YCOB and the Lu compound\\
Neutron scattering, momenta & clean $[0,\pi]$ DSL weight only at $\Gamma$, $\Gamma'$, $M$ & weight on the six $(1/3,0)$-family points \cite{Zeng2024} &
--\\
Neutron scattering, intensities & $R$, $Z$ of candidate correlations & $R=0.81$--1.08, $Z=0.06$--0.18 for 90\% of the analyses ($P\bar3m1$);
$R\simeq0.95$ (0.7--1.4), $Z<0.24$ ($R\bar3$ Lu) \cite{LiPrivate} & exchange couplings of the bromides\\
Neutron diffraction & for $\lambda_{\rm cell}>0$: $(1,0,\tfrac12)$ in YCOB, $(1,1,L)$ odd $L$ in Zn-barlowite, $(0,1,\tfrac12)$ in herbertsmithite &
no order; YCu$_3$(OH)$_6$Cl$_3$ orders with $(0,0,\tfrac12)$ \cite{Zorko2019} & Bragg search in samples with reduced site mixing\\
NMR, NQR, $\mu$SR & random VBS fields give short-range singlets; clean QSH: in-plane O Knight shift 0.16--0.61\% as $T\to0$ &
singlets in YCOB, Zn-barlowite and herbertsmithite \cite{LeeYCOB2024,Wang2021}; herbertsmithite: gapless, spin shift 0.10--0.15\% at
1.3~K and rising linearly with $T$ \cite{Khuntia2020} & nuclear relaxation in both field directions through the onset, on crystals with characterized kagome Zn\\
Thermal conductivity & $\kappa_0/T$ finite above $B_0$ (Fermi pockets) & consistent with zero in YCOB \cite{Hong2022} and in
herbertsmithite to 15~T, $k_Fl\lesssim1$--4 \cite{Huang2021,Murayama2022} & --\\
ESR & sets $D_z$, hence $m$ and $B_0$ & herbertsmithite \cite{Zorko2008,ElShawish2010}, much smaller in embedded clusters
\cite{HeullyAlary2025}; no useful signal in YCOB \cite{LiPrivate} & $D_z$ in YCOB and Zn-barlowite\\
\end{tabular}
\end{ruledtabular}
\end{table*}

In herbertsmithite the Knight shift disfavors the clean QSH state at the ESR value of $D_z$ (Sec.~\ref{sec:herbknight}), and our
lattice calculations of site disorder, the first candidate for the gapless response, do not account for it. Interlayer Cu at the
15\% occupation of anomalous x-ray scattering leaves most of the gap open for the larger ESR mass. Kagome Zn binds a nearly free
spin at each vacancy, which shifts the neighboring oxygens far more than the line assigned to them. These free-spinon models
therefore leave the gapless response unexplained.

These results single out a few measurements, which Table~\ref{tab:probes} lists by probe. Most of them test the field rule,
under which only a field along c removes the spinon gap. In YCOB the specific heat below 3~T and 0.1~K is dominated by the
nuclear term, and the existing thermal-conductivity data cannot separate the field directions. Nuclear relaxation with the field
along c and in the plane, swept through the expected onset, is therefore the more direct test of a QSH gap. The specific-heat
data also disagree at 9--12~T, so both directions should be measured on characterized crystals. The same pair of directions in
the $R\bar3$ lutetium bromide, whose hexagons order, would test the selection rule without random hexagons. In herbertsmithite,
oxygen relaxation in both directions through the predicted onset fields, on crystals with characterized kagome Zn, would probe
the gap and the vacancy description together. The onset fields depend on the bare QSH mass, which an ESR value of $D_z$ in YCOB
and Zn-barlowite would fix. The neutron weight and the stacking call for other probes. The exchange couplings of the bromides and
a diffraction search for hexagon order in the neutron crystals would decide whether an antiferromagnet accounts for the neutron
weight. A search for the predicted interlayer Bragg peaks in samples with reduced site mixing would test for the stacking phase.

Power laws in the specific heat and continua in neutron scattering are the main evidence for many spin-liquid candidates. The
kagome materials show that such data identify a Dirac spin liquid only after the perturbations of the actual crystal have been
traced to the operators they reach. That tracing starts from the refined structure, which determines the operators each
perturbation reaches. Those operators fix which field direction can close the spin--orbit mass, and the parent theory fixes the
momenta at which it allows low-energy weight. Symmetry alone does not guarantee that a different spin-liquid theory has the same
mass matrix or the same field rule, so our results need not carry over to other candidates. The procedure does carry over. It
applies to the triangular-lattice Yb compounds~\cite{IqbalYbLetter,IqbalYbPRB,IqbalEfield}, to the Shastry--Sutherland compound
SrCu$_2$(BO$_3$)$_2$~\cite{IqbalSSDM,IqbalSSGauge}, and to other candidates in which spin--orbit coupling and site disorder
accompany a critical parent state.

\begin{acknowledgments}
The author thanks Shiliang Li for sharing the crystallographic information files of the yttrium bromides and unpublished
specific-heat, neutron-scattering and diffraction data, and for discussions, and Haifeng Li for the specific-heat
measurements in fields along and perpendicular to c. The work of Y.I. was performed, in part, at the Aspen
Center for Physics, which is supported by a grant from the Simons Foundation (1161654, Troyer). This research was also supported in
part by grant NSF PHY-2309135 to the Kavli Institute for Theoretical Physics (KITP). Y.I. acknowledges support from the Abdus Salam
International Centre for Theoretical Physics (ICTP) through the Associates Programme, from the Simons Foundation through Grant
No. 284558FY19, and from IIT Madras through the Institute of Eminence (IoE) program for establishing QuCenDiEM (Project
No. SP22231244CPETWOQCDHOC). This research was supported in part by the International Centre for Theoretical Sciences (ICTS)
for participating in the program -- Second ICTS-ICTP Advanced School and Conference on Quantum Matter -- Correlated gapless
phases 2026 (code: ICTS/QMCGP2026/12). The author acknowledges the use of the AI tool
Claude Opus 5.5 (Anthropic) to assist in developing code, performing and cross-checking calculations, analyzing data and preparing
parts of the manuscript. The author reviewed all results and changes and takes full responsibility for the content.
\end{acknowledgments}

\section*{Data availability}
All code used in this work is openly available~\cite{KagomeRepro}, together with the inputs and random seeds of each calculation and the data behind each figure. A manifest in the same package names the script and the inputs that produce every number in the text. The source data of Ref.~\cite{Zeng2024} can be obtained from its publisher, and the crystal structures of Refs.~\cite{Smaha2020,Chen2020} from the Cambridge Crystallographic Data Centre. S.~Li~\cite{LiPrivate} shared the specific heat of YCOB and of the $R\bar3$ lutetium bromide, the neutron map of the lutetium crystal and the refined structures of the crystals of Ref.~\cite{Zeng2022}. These data are unpublished and therefore not public, but they are available from S.~Li upon reasonable request.
\appendix
\providecommand{\appcell}{\raggedright\let\\\tabularnewline}

\section{Conventions and conversions}
\label{app:conventions}

The papers we compare with differ from ours, and from one another, in the unit cell, the normalization and sign of the
couplings, the composition formula and the mean-field decoupling, so we collect the conversions in one place.

\paragraph*{Lattice.} We use the hexagonal cell with $\mathbf{a}=a(1,0)$ and $\mathbf{b}=a(-1/2,\sqrt3/2)$, with $x\parallel\mathbf{a}$ and
$z\parallel c$. The Cu sites of a cell lie at $\mathbf{R}$, $\mathbf{R}+\mathbf{a}_1/2$ and $\mathbf{R}+\mathbf{a}_2/2$, where
$\mathbf{a}_1=\mathbf{a}$ and $\mathbf{a}_2=\mathbf{a}+\mathbf{b}$, so neighboring Cu sites are $a/2$ apart. We take the hexagon center
$\mathbf{R}+(\mathbf{a}_1+\mathbf{a}_2)/2$ as the symmetry origin. Table~\ref{tab:cells} converts the momentum labels of the cited data and
calculations to our units. For the two inequivalent Cu sites of the Y-kapellasite pattern, Cu1 on the uniform hexagons and Cu2
between them, Ref.~\cite{Li2025CPL} uses the opposite labels.

\begin{table}[t]
\caption{The table converts the momentum labels of other cells and of the analyzed maps to our units $(H,K)$.}
\label{tab:cells}
\begin{ruledtabular}
\footnotesize
\begin{tabular}{p{2.8cm}p{2.0cm}p{2.3cm}}
\appcell Source & \appcell Their label & \appcell Our $(H,K)$\\
\hline
\appcell Y-kapellasite $\sqrt3\times\sqrt3$ cell~\cite{Hering2022,Chatterjee2023} & \appcell $(h,k)$ & \appcell $\bigl((2h+k)/3,\,(k-h)/3\bigr)$\\
 & \appcell $(1/3,1/3)$ & \appcell $(1/3,0)$\\
\appcell Kagome cell of Ref.~\cite{Zeng2024}, phase discussed there & \appcell $(1/3,1/3)$ & \appcell $(1/3,0)$\\
\appcell Map pixel of Ref.~\cite{Zeng2024} & \appcell $(H,K)$ & \appcell $(H-K/2,\,K)$\\
\appcell $R\bar3$ cell of the lutetium map~\cite{LiPrivate} & \appcell $x(1,1)_R+{}$ $y(-1,1)_R$ & \appcell $(x-y/3,\,2y/3)$\\
\end{tabular}
\end{ruledtabular}
\end{table}

\paragraph*{Hamiltonian.} Coupling constants in the literature differ in normalization and in the sign of the DM interaction. A coupling $J'$
multiplying $\bm\sigma_i\cdot\bm\sigma_j$ corresponds to $J=4J'$ in Eq.~\eqref{eq:H}, and a coupling written as a sum over ordered
pairs corresponds to $J=2J'$. We read the DM signs of the cited papers from their figures. Relative to the orientation of
Sec.~\ref{sec:materials}, $D_z$ has the opposite sign in Refs.~\cite{Elhajal2002,Hermele2008,Cepas2008,Lee2018} and the same
sign in Refs.~\cite{Zorko2019,Arh2020}. Ref.~\cite{Ferrari2023} quotes $-D_z$.

\paragraph*{Locked rotation.} The spin factor of the locked six-fold operation is a rotation by $240^\circ$ about $z$. Eq.~(60) of
Ref.~\cite{Hermele2008} uses the opposite handedness, a difference that does not affect the classification of masses.

\paragraph*{Composition.} We write YCOB as \YCOB{}, with $x$ the interlayer Br fraction. Other papers write YCu$_3$(OH)$_{6+x'}$Br$_{3-x'}$
with $x'=1-x$. In our notation the crystals of Refs.~\cite{Zeng2022,Zeng2024} have $x\simeq1/3$, and the ordered end member
Y$_3$Cu$_9$(OH)$_{19}$Br$_8$ \cite{Kremer2025} has $x=2/3$.

\paragraph*{Mean field.} Two decouplings of the exchange are in common use, $J\mathbf{S}_i\cdot\mathbf{S}_j\to-J\chi(f_j^\dagger f_i+\mathrm{h.c.})$
and $-\tfrac34J\chi(f_j^\dagger f_i+\mathrm{h.c.})$, with $\chi=0.221$ the self-consistent amplitude per spin. The first gives
$t=\chi J$, and we use it for all dimensional estimates in the main text, with the spinon velocity $v=ta/\sqrt2$. The second gives
$t_0=0.166\,J$, and we use it for the disorder matching, whose results are dimensionless. Passing to the second decoupling multiplies $t$, $v$, the in-plane closing field $2t$ and the mean-field thresholds $0.602\,t$ and $0.717\,t$
by $3/4$. The QSH mass does not follow this scaling. It changes by at most a factor $4/3$, depending on how the DM interaction
is decoupled, and this change lies well inside the range spanned by the mean-field and projected values of $m$. Class weights,
ratios and RG eigenvalues do not depend on the choice. The variance of random DM interactions, however, scales by 16/9.

\section{Locked symmetry group and operator content}
\label{app:psg}

To classify the perturbations of the Dirac spin liquid, we need the action of the symmetries on the low-energy fermions.
We therefore construct the projective representation of the generators of the locked group of Sec.~\ref{sec:theory} on the eight
zero modes of $L\times L$ tori with $L\equiv0\pmod 4$, namely $L=8$ and 12. For each generator we solve for the gauge
transformation, the unitary that maps the transformed hopping matrix onto the original one. Its action on the zero modes, written
in the Dirac--valley--spin basis, gives the representation.

\paragraph*{Bilinears.} Under the Heisenberg group the four masses transform as found by Hermele \textit{et al.}~\cite{Hermele2008}.
Of the 64 bilinears, 28 are even under time reversal, namely the density, nine spin--valley densities, six valley currents, six spin
currents, three valence-bond masses and three QSH masses (Table~\ref{tab:filter}). Among them, only the spin-$z$ component of the QSH mass, $N_B^z$, is invariant under the locked group. The in-plane DM
component does not reach it at linear order, because there it only rotates the spins of each sublattice about the local two-fold
axis, by the angle $D_p/(\sqrt3J)$. At second order it shifts the mass as in Sec.~\ref{sec:theory} and generates symmetric
anisotropies.

\paragraph*{Monopoles.} For the monopoles we take the transformations from Table~3 of Ref.~\cite{Song2019}. Under the Heisenberg group no single monopole is allowed, and the
invariants are one charge-two term and one composite of a monopole with a mass. The locked group with time reversal adds two charge-two terms and one composite, but still no single monopole. Removing time
reversal changes that. In terms of the helicity combinations $\Phi_\pm=(\Phi_4\mp\ii\Phi_5)/\sqrt2$ of the spin-triplet monopoles,
written in the basis of Song \textit{et al.}~\cite{Song2019}, the single term $\ii\Phi_-^\dagger+\mathrm{h.c.}$ becomes allowed,
and it corresponds to the tangential $q=0$ pattern. A field along c breaks time reversal but preserves $TC_2'$, and with
$g_{\perp z}\neq0$ it couples linearly to the orthogonal in-plane $q=0$ pattern.

\paragraph*{Valence-bond monopoles.} The valence-bond monopoles $\Phi_a$, $a=1,2,3$, form six real time-reversal-even combinations
$\sum_a(c_a\Phi_a^\dagger+c_a^*\Phi_a)$. On the classes $(E,2C_6,2C_3,C_2,3\sigma_v,3\sigma_d)$ of the hexagon-centered point group
$C_{6v}$ their characters are $(6,0,0,6,0,0)$. The two-fold rotation acts trivially because the $C_6$ Berry phase found by
Song \textit{et al.}~\cite{Song2019} satisfies $e^{3\ii\theta_C}=1$, and both mirror characters vanish because mirrors reverse the
monopole charge. The combinations therefore decompose as $A_1\oplus A_2\oplus2E_2$.

\section{Field response}
\label{app:field}

Here we compute the spinon spectrum of the QSH state in a magnetic field. It underlies the field rule and the specific-heat
predictions of Sec.~\ref{sec:field}, the competition with gauge flux and Landau levels, and the Knight shift of
Sec.~\ref{sec:herbknight}. In the continuum the spinons of the QSH state are described in each valley by
$\mathcal{H}(\mathbf{k})=v(\tau^xk_x+\tau^yk_y)+m\,\tau^z\sigma^z+\tfrac12h(\sin\theta\,\sigma^x+\cos\theta\,\sigma^z)$. Here
$h=g\mu_BB$, the sign of the Zeeman term is that of Eq.~\eqref{eq:H}, and $\theta$ is the angle of the field from c. At half
filling and for $\theta=0$ the particle--hole gap is $2m-h$, which closes at $h=2m$. A tilted field acts differently. For
$\theta\neq0$ the minimum over momentum of the lowest particle--hole energy decreases from $2m$ at $h=0$ to $2m|\sin\theta|$, so
that for an in-plane field it remains $2m$. The in-plane gap can therefore close only through the lattice bands, and we
diagonalize the lattice mean-field Hamiltonian with $D_z$, $D_p$ and the Zeeman term on large tori. The in-plane gap closes near
$h\simeq2t$. For a field along c with $D_p\neq0$ the gap closes at a field $h_c$ below $2m$. For $D_z/J=0.1$ and $D_p/J=0.1$, 0.2
and 0.3 we find $h_c/2m=0.99$, 0.95 and 0.88, and for $D_z/J=0.05$ we find 0.97, 0.89 and 0.75. To identify the state that
reopens above $h_c$, we compute its Chern numbers with the non-Abelian Fukui--Hatsugai--Suzuki method on grids of up to
$1200\times1200$ points, defined with the Berry connection $\ii\langle u|\nabla u\rangle$ and $z\parallel c$ for $D_z>0$.

\paragraph*{Flux and planar thermal Hall response.} The gauge flux and the thermal Hall signal transform like the scalar spin chirality, so they can
respond only to field polynomials of the same symmetry. These are $h_z$, $h_z^3$, $h_zh_\perp^2$ and $h_\perp^3\sin3\phi$, with
$\phi$ measured from the a axis. Only the last survives for an in-plane field, so both responses are cubic in the field and vanish
along the two-fold axes.

\paragraph*{Projected bandwidth.} Gutzwiller projection widens the spinon bands of the $[0,\pi]$ state, and we take the factor from Hermele
\textit{et al.}~\cite{Hermele2008}. They computed the energies of projected particle--hole excitations on $8\times8$
unit cells (192 sites) with periodic boundary conditions and fitted the low-energy bands with the mean-field band
structure. The fit gives a hopping $\chi=0.40\pm0.04$, which is $1.81\pm0.18$ times the self-consistent mean-field value
$\chi=0.221$~\cite{Hastings2000}. Because $m=\tfrac12(1+\sqrt3)\chi D_z$, a DM phase that multiplies the projected hopping
scales $m$, $t$ and $v$ by this same factor. For the projected state we therefore use $t=0.40\,J$, which is 72.8~K for
herbertsmithite and 22.4~K for YCOB.

\paragraph*{In-plane lattice gap.} We diagonalize the Bloch Hamiltonian of the six-site cell with $t=0.221J$, the DM
phase of $D_z$ and the Zeeman term $-\tfrac12h\sigma^x$. The particle--hole gap is the minimum of the seventh band minus the maximum of the sixth. We locate these
extrema on $161\times161$ grids around the two nodes, refine them with a simplex minimization and compare the result with a
$120\times120$ mesh of the zone. Bisection in $h$ then gives the closing field. For $D_z/J=0.02$, 0.05 and 0.1 the gap at
$h=0.2J$ is 0.874, 0.873 and 0.870 of its zero-field value, and it closes at $h=0.442$--$0.447J$, or 2.00--$2.02\,t$. At
$D_z/J=0.2$ the ratio is 0.855 and the closing field $2.10\,t$. A second code gives 0.870--0.876 at $0.2J$ and a closing field
near $0.44J$. In tesla, with the in-plane $g$ factors of about 2.15 in YCOB and 2.12 in herbertsmithite, the closing field is
15--19~T in YCOB for $J=50$--62~K and about 56~T in herbertsmithite for $J=182$~K.

\paragraph*{In-plane flux threshold.} In the continuum we place four two-component cones with mass $m$ and a Zeeman term in a uniform flux $b$,
write their Landau levels in closed form and regularize the Dirac sea with the Euler--Maclaurin formula. For a field along c
the code gives $|b|=3mh/2v^2$ at small $h$. For an in-plane field the minimum of $F(b)-F(0)$ at $T=0$ stays at $b=0$ up to
$h=5.5m$ and jumps to $b\simeq9.5\,m^2/v^2$ at $h=6m$. A second code places the jump between the same two fields. On the
lattice at $D_z/J=0.1$, where $m=0.137\,t$, we compare magnetic Bloch bands for $\phi/2\pi$ between 1/80 and 1/4 with the
zero-flux bands in the thermodynamic limit. The optimal flux raises the energy by $7.9\times10^{-4}t$ and $3.3\times10^{-4}t$
per cell at $h=m$ and $2m$ and lowers it by $6.6\times10^{-4}t$ at $h=4m$, so the lattice threshold lies between $2m$ and $4m$,
below the continuum value.

\paragraph*{Landau-level state and alternating bonds.} We compare uniform flux with the zero-flux ansatz in the lattice
mean field with $D_p=0$, $g=2.2$, the field along c and $t=12.4$~K ($J=56$~K) or the projected 22.4~K. In the clean
model we use magnetic Bloch bands for $\phi/2\pi=1/30$--1/4 per cell. At 9~T and $m=0$ the flux lowers the free energy up to
4~K for $t=12.4$~K and up to 2.2--2.5~K for $t=22.4$~K, and at 14~T it does so for both values up to 4~K, the end of the grid.
Disorder enters through the hexagons. With probability 0.7 each hexagon carries bonds $t(1\pm\delta)$ alternating around it, in
random orientation~\cite{Liu2022}. On tori of $12^2$--$24^2$ cells with 4--8 samples we average $F(\phi)-F(0)$ for
$\phi/2\pi=k/36$ and take the gap at the Fermi level at the optimal flux. At 9~T and $t=12.4$~K this gap is 4.1--6.0~K at
$\delta=0$, 1.6--2.3~K at $\delta=0.3$ for $m\le0.6$~K and 0.1--0.5~K at $\delta=0.5$, against a level spacing of 0.04--0.11~K.
The same bonds also fill in the cones. The energy $E^*$ at which the clean cone reaches the disordered density of states at the
Fermi level, obtained from twisted-boundary spectra at zero field, exceeds 0.5~K for $\delta\gtrsim0.1$--0.2. On the zero-flux
ansatz the two-direction contrast at $m=0.6$~K, 9~T and 0.9~K falls from 2.7--3.6\% at $\delta=0$ to 0.8--0.9\% at
$\delta=0.3$, and its magnitude stays below 0.35\% at $\delta=0.7$. No strength of this disorder therefore removes the
Landau-level state and keeps the cones.

\paragraph*{Reopened gap.} Above $h_c$ the gap reopens, and we compute its size on the lattice. We diagonalize the Bloch Hamiltonian of
the six-site cell with hoppings $-ts_{ij}U_{ij}$, where $U_{ij}=\exp(\ii\mathbf{D}_{ij}\cdot\bm\sigma/2J)$ or its linearization,
$t=0.221J$ and the Zeeman term along c. We take $h_c$ at the minimum of the direct gap in a field scan near $2m$ and compute the
gaps on polar momentum grids of radius $3h/v$ around both nodes, refined three times. The ratio of the gap to
$(D_z/J)(D_p/J)(h-h_c)$ is 0.52--0.77 at $h=1.15h_c$ for $D_z/J=0.05$--0.1 and $D_p/J=0.1$--0.3, and it grows to 0.71--1.04 at
$2h_c$. The two forms of $U_{ij}$ agree within 0.03. For herbertsmithite we take $D_z=D_p=15$~K, $J=182$~K and $g_c=2.25$. Then
$m=4.5$~K and $h_c/2m=0.994$, and at $2h_c$, or 11.9~T, the indirect gap is 62~mK, a prefactor of 1.0. With the projected
hopping, 1.81 times larger, the gap is 112~mK at 21.6~T.

\paragraph*{Fermi pockets in herbertsmithite.} Above $B_0$ each of the four cones, two nodes for each spin, has a
pocket at $|E_F|=h/2$ with density of states $|E|/2\pi v^2$ per area, independent of $m$. With $v=ta/\sqrt2$ the
pockets give $\gamma=(\pi/\sqrt3)N_Ak_B^2h/t^2$ per formula unit. The Boltzmann equation with a constant mean free path
then gives $\kappa/T=\tfrac12\gamma_{\rm vol}v_Fl$. For layers spaced by $d=c/3=4.70$~\AA{} this is the formula of
Sec.~\ref{sec:herbhf}, 0.040~mW\,K$^{-2}$\,cm$^{-1}$ per unit $k_Fl$. We then compute $C/T$ at fixed particle number at
0.5--4~K, in the continuum and on the lattice with up to $1500^2$ momenta, for $J=182$~K, $g_c=2.25$, $m=0$ or the ESR mass,
and the mean-field and projected hoppings $t=40.2$ and 72.8~K. From 28 to 34~T it rises by 21\% in the continuum and by 25\%
and 25--46\% on the lattice for the two bandwidths at 1--2~K. At 1~K it is 0.39--0.78~J\,mol$^{-1}$\,K$^{-2}$ for $t=40.2$~K
and 0.12--0.16~J\,mol$^{-1}$\,K$^{-2}$ for $t=72.8$~K, or 4.4--8.7 and 1.3--1.8 times the value
0.09~J\,mol$^{-1}$\,K$^{-2}$ of the fit $C_p/T=0.09\,T^{0.51}$ of Ref.~\cite{Barthelemy2022}.

\paragraph*{Knight shift of the clean state.} We compute the in-plane susceptibility of the clean $[0,\pi]$ state with
the DM phase $\arcsin[m/(1+\sqrt3)t]$ for $m/t=0$, 0.060 and 0.108, the ends of the ESR range, and $t=40.2$ or 72.8~K.
All calculations are at half filling, with $192\times384$ momenta in the zone of the doubled cell. At zero field we use the
Kubo formula with the intraband term and the interband Van Vleck term between the spin species. At 6.6~T we diagonalize the
Bloch Hamiltonian with the Zeeman term along $x$ and take $\chi=M/B$. We convert $\chi$ into $K$ as in
Appendix~\ref{app:disorder} and characterize its temperature dependence at 0 and 6.6~T by the slope
$[K(4.2\,{\rm K})-K(1.3\,{\rm K})]/2.9$~K and the ratio $K(1.3\,{\rm K})/K(4.2\,{\rm K})$. For the data we read the main-line
shift below 4.3~K from Ref.~\cite{Khuntia2020} and fit it linearly, at each field and with all fields pooled. We evaluate the
measured ratio for chemical shifts of $-0.04$ to 0.12\%. The model susceptibility peaks at $0.068\,(g\mu_B)^2/t$ per Cu at
$T=0.80\,t$ for every $m$. That peak is 1.48 times (projected) and 2.69 times (mean field) the $1.07\times10^{-3}$~emu/mol\,Cu
implied by the maximum measured shift of 1.52\%.

\section{Specific-heat likelihood}
\label{app:likelihood}

Here we test whether the specific heat of YCOB measured with the field along and perpendicular to c bounds a QSH mass
(Sec.~\ref{sec:field}), and we characterize the field-induced change of the c-axis specific heat that any explanation must
reproduce.

\paragraph*{Data and covariance.} At each of 9, 12 and 14~T the data vector $d_{B,i}$ holds 36 differences between the in-plane and the c-axis
$C/T$ between 0.4 and 2.6~K. The c-axis values are interpolated to the in-plane temperatures with three-point Lagrange
polynomials. Averaged between 0.4 and 1.2~K, the in-plane value lies below the c-axis value by 1.1--1.5\% at 9 and 12~T,
depending on how the points are weighted. At 14~T the difference is at most 0.5\%, consistent with zero. Above 1.6~K the in-plane
value lies higher by 1--2\%, and by $3\pm1$\% at 14~T between 2 and 2.6~K. We treat the statistical covariance of $d_{B,i}$ as known. It follows from the local scatter
of each curve, obtained from leave-one-out quadratic fits in $\ln T$ pooled over nine neighboring points, and is propagated through
the interpolation. Correlated systematics enter as a Gaussian process with covariance
$f^2\bar y_i\bar y_j\exp[-(\ln T_i-\ln T_j)^2/2\ell^2]$, where $\bar y$ is the smoothed c-axis $C/T$, multiplied by $\rho$ between
different fields. Table~\ref{tab:nuisance} gives $f$, $\ell$ and $\rho$. Profiling $f$ at $m=0$ gives about 0.005, below both values we assume.

\paragraph*{Model.} The mean of $d_{B,i}$ is
\begin{equation}
\mu=w\,Q(m,r)+(r-1)\,G+\sum_k\theta_kA_k ,
\end{equation}
and it has three parts. The spinon contrast $wQ$ has weight $w$ and $Q=D_{ab}(m,rh)-D_c(m,h)-(r-1)\,h\,\partial_hD_c(m,h)$, where
$D$ is the free-spinon $C/T$ of the QSH state per unit weight in the continuum or on the lattice, $h=g_c\mu_BB$ and $g_c=2.19$.
The anisotropy of the $g$ factor, $r=g_{ab}/g_c$, contributes $(r-1)G$, where $G$ is $B\,\partial_B$ of the smoothed c-axis $C/T$
without the nuclear term. The columns $A_k$ are a calibration, a thermometer scale and a nuclear term for each field. Their
coefficients $\theta_k$ and the ratio $r$ carry the priors of Table~\ref{tab:nuisance}.

\begin{table}[t]
\caption{The table lists the nuisance terms of the specific-heat likelihood, their form and their priors. Each field has its own
calibration, thermometer and nuclear terms.}
\label{tab:nuisance}
\begin{ruledtabular}
\footnotesize
\begin{tabular}{p{1.9cm}p{2.6cm}p{2.6cm}}
\appcell Term & \appcell Form & \appcell Prior or range\\
\hline
\appcell Ratio $r=g_{ab}/g_c$ & \appcell enters $Q$ and $(r-1)\,G$ & \appcell Gaussian, $0.98\pm0.02$, profiled on a grid from 0.90 to 1.04\\
\appcell Calibration & \appcell $\bar y$ & \appcell Gaussian, 2\%\\
\appcell Thermometer scale & \appcell $-(2\bar y+T\,d\bar y/dT)$ & \appcell Gaussian, 1\%\\
\appcell Nuclear term & \appcell $aB^2/T^3$ & \appcell coefficient difference between $-0.5$ and 0.5\\
\appcell Correlated systematics & \appcell Gaussian process with $\ell=0.3$ in $\ln T$ and $\rho=0.5$ between fields & \appcell $f=0.01$ (E5) or 0.02 (E6)\\
\end{tabular}
\end{ruledtabular}
\end{table}

\paragraph*{Test statistic.} We minimize $-2\ln L=(d-\mu)^{T}C^{-1}(d-\mu)$ plus the Gaussian penalties over all nuisances by
bounded least squares and call the profiled minimum $\lambda$. The mass test uses
$q(m)=\lambda(m,w_{\rm other})-\min_{m'}\lambda(m',w_{\rm other})$ on the grid $m'=0$, 0.3, 0.6, 1, 1.5, 2, 3 and 4.6~K.
One-sided limits on $w\ge0$ use $\Delta\lambda=2.71$. With the weight of the other crystal and the continuum prediction, the
penalty $\Delta(-2\ln L)$ relative to $m=0$ is 9--23 at $m=1$~K, 12--35 at 1.5--2~K, 58--189 at 3~K and 179--553 at 4.6~K.
The smaller values hold for correlated systematics of 2\% and the larger for 1\%. With the lattice prediction at $J=56$~K, the
baseline of Sec.~\ref{sec:field}, the same four penalties are 2.9--8.3, 9.8--47, 38--112 and 56--185. The test depends little
on the bandwidth. At a hopping of 17.6~K, between the mean-field and the projected values, the four penalties are 5.5--14,
12--32, 36--117 and 194--666. At this hopping the penalty exceeds 5.99 above 0.7--1.0~K, and the crystal measured in both
directions carries no more than 0.4--0.5 of $w_{\rm other}$. Two independent implementations agree on these values. The uncertainty of $w_{\rm other}$ and the interpolation error are
not propagated.

\paragraph*{Calibration.} To calibrate $q$, we generate pseudo-data from the smoothed c-axis curves and the model at the tested mass with
$w=w_{\rm other}$. Each data set draws the calibration, the thermometer scale and $r$ from their priors, sets the nuclear terms to
their best fit, and adds a Gaussian-process draw and independent noise at the measured scatter. We then repeat the full analysis,
including the estimation of the scatter, for $10^5$ to $2\times10^5$ data sets per mass. The distribution of $q$ follows
$\chi^2(1)$ to within a factor of 1.5 down to tail probabilities of $10^{-4}$, and lies below it beyond $q\simeq4$. In these
simulations, run with the continuum prediction and the tested mass true, $\sqrt{\Delta(-2\ln L)}$ gives the significance to within
0.3 up to about four standard deviations. We use it for the lattice prediction as well. For systematics of 1\% the lattice
significances exceed four from 1.5~K upward and reach 2.9 at 1~K. The continuum prediction gives 3.2--3.9 standard deviations for
1--2~K with systematics of 2\%, more than 4.3 with 1\%, and 1.3--2.3 for 0.6~K.

Two further tests vary the treatment of the nuclear terms. With the nuclear terms at the center of their range, a second
implementation gives the same significances within 0.1, except at 2~K, where it gives 3.7 standard deviations for systematics of
2\% against 3.3 with the terms at their bound (Table~\ref{tab:cvtest}). The coverage of the weight limits also depends on them.
With the nuclear terms at their bound the limits cover 95\% at $m=0.6$ and 1~K and only 85--87\% at 3~K, where the fitted weight
is biased low. With the terms at the center they cover 96\%.

\paragraph*{Pinned profile.} The field-induced change of the c-axis $C/T$ has a fixed temperature profile whose amplitude grows
with field (Sec.~\ref{sec:field}). We extract this profile to test whether independent magnetic units can produce it. For the
hydrogenated (H), deuterated (D) and lutetium (Lu) crystals~\cite{LiPrivate} we subtract the computed nuclear Zeeman term and
the zero-field curve from the c-axis $C/T$ and interpolate the change onto 120 temperatures between 0.40 and 2.95~K at 2--9~T.
The leading singular component carries 98.5, 98.0 and 99.1\% of the squared norm, so a single temperature profile describes the
change at all fields. Its position does not move with field. From 3 to 9~T the zero crossing $T_x$ of the profile lies at
0.99--1.07~K in H and 1.28--1.35~K in Lu, and a fit $T_x\propto B^p$ gives $p\le0.07$. We fit $C/T$ at 1--9~T and 0.30--3~K,
with a free nuclear scale, by spin-1/2 defects in distributions of internal fields, singlet pairs with four forms of the gap
distribution, Dirac spinons and pairwise sums of these. None of them reproduces the profile. The lowest $\chi^2$ per degree of
freedom is 5.5, 11 and 29 for D, H and Lu, and 155--254 for Dirac spinons alone. Several fits also need a zero-field specific
heat above the measured one. Only below 0.95~K in H does one model succeed. There singlet pairs give a $\chi^2$ per degree of
freedom of 0.8--1.3, with 0.9--1.4\% of the Cu in pairs with gaps below $g\mu_B(9\,{\rm T})/k_B=13.3$~K and the nuclear term
scaled by 0.80--0.90.

\section{Disorder matching and replica renormalization group}
\label{app:disorder}

\paragraph*{Matching.} The replica flow needs the disorder covariance in the basis of Dirac bilinears, and we obtain it from the lattice. We decouple a random exchange $\delta J_{ij}$ as $\delta J_{ij}/J$ times the mean-field bond term. This modulation must carry the
gauge signs of the $[0,\pi]$ hopping, because an unsigned modulation of the hexagon gives a spurious valence-bond component. A DM
vector is decoupled as $\tfrac{\ii}{2}[\chi_{ij}f_j^\dagger(\mathbf{D}\cdot\bm\sigma)f_i-\mathrm{h.c.}]$. We then project a local
perturbation $\delta H$ onto the zero modes and expand it in the trace-normalized bilinears $X_k$, $P\,\delta H\,P=\sum_kc_kX_k$.
For zero modes normalized on the $N_c$ cells of the torus, the dimensionless covariance per independent source is
$\mathcal{W}_{kl}=N_c^2\,\overline{c_kc_l}\,A_{\rm cell}/v^2$, and we evaluate it on tori of up to $12\times12$ cells.

\paragraph*{Flow.} The covariance $\mathcal{W}_{kl}$ sets the initial condition of the one-loop replica flow,
\begin{equation}
\frac{d\mathcal{W}_{ij}}{d\ell}=(4-\Delta_i-\Delta_j)\mathcal{W}_{ij}+\frac{1}{2\pi}\left[B_{ij}(\mathcal{W})+T_{ij}(\mathcal{W})\right],
\end{equation}
The diagrams in $B$ are the ladder, crossed and vertex diagrams, together with the frequency renormalization, and $T$ is the photon
triangle (Fig.~\ref{fig:diagrams}). The triangle is built from the photon propagator $16/(N_f|q|)$ and the parity-odd polarization of a massive fermion loop. The gauge field absorbs the U(1) density and
currents, so for isotropic disorder the flow closes on five total variances: $w_C$ of the valence-bond masses, $w_v$ of the valley currents, $w_B$ of
the QSH masses, $w_s$ of the spin currents and $w_d$ of the spin--valley densities,
\begin{align}
\pi\dot w_C&=\pi y\,w_C+\tfrac13w_C^2-w_Cw_v-w_Cw_B+w_Cw_s\nonumber\\
&\quad+\tfrac13w_Cw_d+\tfrac13w_sw_d,\nonumber\\
\pi\dot w_v&=\tfrac23w_C^2+\tfrac23w_v^2+\tfrac23w_Bw_d+\tfrac29w_d^2,\nonumber\\
\pi\dot w_B&=\pi y\,w_B+\tfrac13w_B^2-w_Bw_s-w_Cw_B+w_vw_B\nonumber\\
&\quad+\tfrac13w_Bw_d+\tfrac13w_vw_d,\nonumber\\
\pi\dot w_s&=\tfrac23w_B^2+\tfrac23w_s^2+\tfrac23w_Cw_d+\tfrac29w_d^2,\nonumber\\
\pi\dot w_d&=\tfrac19w_d^2+w_Cw_s-\tfrac13w_Cw_d+w_vw_B\nonumber\\
&\quad+\tfrac13w_vw_d-\tfrac13w_Bw_d+\tfrac13w_sw_d,
\label{eq:flow5}
\end{align}
with $y=4-2\Delta_{\rm adj}=32/(3\pi^2)\simeq1.08$. The photon triangle changes only two coefficients. Without it, the terms $w_Cw_v$ and
$w_Bw_s$ would carry $+1/3$.
We integrate the flow with the full $64\times64$ covariance matrix, and Eq.~(\ref{eq:flow5}) follows from it for isotropic disorder. For pure
valley currents it reduces to $\pi\dot w_v=\tfrac23w_v^2$, so $w_v$ reaches unity at $\ell^*=(3\pi/2)(1/w_v^0-1)$. In general the disorder becomes
strong at the length $\xi^*$ where $\mathrm{tr}\,\mathcal{W}=1$.
With the bare projection, bond variances $(\delta J/J)^2=10^{-4}$, $10^{-3}$ and $10^{-2}$ give $\xi^*\simeq1900$, 225 and 27 lattice constants.
The constraint $\langle n_i\rangle=1/2$ lowers the VBS share of a random bond. Extrapolated to infinite size, the same variances then give
$\xi^*\simeq8700$, 1050 and 130, about five times longer.
Random DM taken isotropic in spin space gives $\xi^*\simeq4500$, 540 and 62 at the same values of $\langle|\mathbf D|^2\rangle/J^2$, and a random
$D_z$ alone gives 7200, 860 and 100. Uniform hexagon modulations, which grow into random masses, give $\xi^*\simeq560$ to 8 for
$p(1-p)(\delta J/J)^2=10^{-3}$ to $10^{-1}$.

\paragraph*{Valley-symmetric limit.} The random-bond sector of our flow can be compared directly with Ref.~\cite{Thomson2017}. In terms
of the couplings of that work, the total variances of the VBS masses and the valley currents are $w_C=3g_t$ and $w_v=6g_A$, and with
these identifications the sector coincides with Eq.~(50) of Ref.~\cite{Thomson2017}.
For random DM the two flows differ, because the fixed line found there for random $D_z$ assumes valley symmetry, whereas our matching
puts half of the DM variance into spin--valley densities. On that line the spin--valley densities, together with an equal admixture
of valley currents, grow with the eigenvalue $2y$, so the flow leaves the line.
A random $D_z$ alone approaches the line beyond $\mathrm{tr}\,\mathcal{W}\simeq2$, stays near it for up to two units of $\ell$ and
then runs away into valley currents and spin--valley densities. An in-plane component $D_p/D_z\simeq0.13$ removes this stall and
sends the runaway mainly into spin currents. In neither case does the flow end on the fixed line.

\paragraph*{Uniform masses.} The thresholds compare the length $\xi^*$ with the length at which a uniform mass becomes strong, so we
also need the flow of a uniform mass in the presence of disorder. A uniform coupling $mX_k$ obeys
$d(m/v)/d\ell=(3-\Delta_k)(m/v)+C_{kk}(\mathcal{W})(m/v)/2\pi$, where $C$ is the vertex dressing.
The frequency renormalization rescales $m$ and $v$ alike and therefore drops out of $m/v$. It enters only through
$z-1=\mathrm{tr}\,\mathcal{W}/2\pi$, which sets the scale of the vertex dressing.
Current disorder dresses a mass by $+(z-1)$ if the mass commutes with the flavor matrix of the current and by $-(z-1)$ if it
anticommutes. A valence-bond mass commutes with one of the three valley matrices and anticommutes with the other two, so the vertex
gives it $-(z-1)/3$. The photon triangle adds a further $-\tfrac43(z-1)$.
Both terms are negative, so current disorder lowers the scaling eigenvalue of a valence-bond mass.

\paragraph*{Thresholds.} The thresholds of Sec.~\ref{sec:disorder} for a uniform QSH gap of 0.6~K depend on three inputs, the
matching, the strong-disorder criterion and $\Delta_{\rm adj}$, and we vary each in turn. With the criterion on the total variance,
$\mathrm{tr}\,\mathcal{W}=1$, the random-bond threshold is $(\delta J/J)^2\simeq0.04$, or 0.08 with $\langle n_i\rangle=1/2$, and the
threshold for a random $D_z$ alone is $\langle D_z^2\rangle/J^2\simeq0.11$--0.12. Setting the criterion to $\mathrm{tr}\,\mathcal{W}=0.5$
lowers these thresholds by a factor of two, and setting it to 2 raises them by a factor of 1.7--2. In herbertsmithite the random-bond
threshold of the bare projection, $(\delta J/J)^2\simeq0.05$--0.06, becomes 0.09 with $\langle n_i\rangle=1/2$.
Near the thresholds, however, the masses carry only 50--65\% of the variance for random bonds and random DM, and 12--18\% for random
bonds with $\langle n_i\rangle=1/2$. Valley currents carry the rest for random bonds, and spin currents and spin--valley densities for
random DM. Of the random masses, only those that commute with the uniform mass can close its gap (Sec.~\ref{sec:disorder}), so we
also apply the criterion to the commuting masses alone.
The three VBS masses, the singlet, $\mu^v\sigma^z$ and $N_B^z$ itself commute with the uniform mass $N_B^z$, while $N_B^{x,y}$ and the
time-reversal-odd $\mu^v\sigma^{x,y}$ anticommute. For bare random bonds the commuting criterion $\mathrm{tr}=0.5$, 1 and 2 gives
$(\delta J/J)^2\simeq0.032$--0.037, 0.074--0.091 and no solution, and with $\langle n_i\rangle=1/2$ it has no solution at all. For a
random $D_z$ it gives $\langle D_z^2\rangle/J^2\simeq0.11$--0.12, 0.29--0.32 and 0.54--0.59, and for isotropic DM
$\langle|\mathbf D|^2\rangle/J^2\simeq0.19$--0.22, 0.35--0.39 and 0.58--0.65.
Over $\Delta_{\rm adj}=1.2$--1.6 the commuting thresholds at $\mathrm{tr}=1$ span 0.04 to 0.5. In herbertsmithite the commuting
criterion at $\mathrm{tr}=1$ gives 0.10--0.19 for bare bonds, 0.34--0.46 for a random $D_z$ and 0.42--0.60 for isotropic DM. Counting
only the commuting masses therefore raises the thresholds at $\mathrm{tr}=1$, for random bonds and for a random $D_z$.

\paragraph*{Lattice model for herbertsmithite.} The lattice calculations of Sec.~\ref{sec:herbdis} start from the mean-field
Hamiltonian of one spin species in the $[0,\pi]$ state, with hoppings $-ts_{ij}$ and the DM phase $\phi=D_z/2J$. We diagonalize it
on $L\times L$ cells with periodic boundaries and $L=24$--96.
\begin{table}[t]
\caption{The table lists the linear sizes $L$ and the numbers of disorder samples of the lattice runs for herbertsmithite.}
\label{tab:hbruns}
\begin{ruledtabular}
\footnotesize
\begin{tabular}{p{3.5cm}p{4.0cm}}
\appcell Runs & \appcell $L$ and samples per size\\
\hline
\appcell Interlayer Cu, densities of states & \appcell 24--48 with 20--200 samples, 72 with 6--12\\
\appcell Kernel-polynomial densities of states, line widths and vacancy tests & \appcell 96\\
\appcell Kagome Zn, density of states at the Fermi level & \appcell 18--36 with 10--40 samples\\
\appcell NMR observables, 0.5--7~K, zero field and 6.6~T & \appcell 18 with 4--6 samples, 24 with 2--3 and 36 with one\\
\appcell Hartree term, $U=2$--$3t$ & \appcell 18 and 24\\
\appcell Bott index & \appcell 24, and 36 for 0.5--3\% kagome Zn\\
\end{tabular}
\end{ruledtabular}
\end{table}

The DM phase opens a gap $2m$ at the node $E=(\sqrt3-1)t$, with $m=(1+\sqrt3)\,t\sin\phi$. The ends of the ESR range, $D_z/J=0.044$
and 0.079, give $m=0.060t$ and $0.108t$ and hence $v/m=11.8$ and 6.6 lattice constants.
The two defects of herbertsmithite then enter this clean model. An interlayer Cu caps each triangle with probability $x$, and a
capped triangle carries the bonds computed by Heully-Alary \textit{et al.}~\cite{HeullyAlary2025} in a random orientation, with
$\chi$ fixed and the same phase $\phi$ on all bonds. A Zn ion on the kagome plane removes the site it occupies.

\paragraph*{Runs and constraint.} Table~\ref{tab:hbruns} lists the sizes and sample counts of each set of runs. The local constraint
is treated differently for the two defects. We treat interlayer Cu without it. In the runs with vacancies we impose
$\langle n_i\rangle=1/2$ for each spin separately, through self-consistent site potentials and with random boundary twists. The
density of states at the Fermi level is then evaluated with the thermal broadening at 0.5~K.
For the NMR observables we solve the constraint again at each temperature between 0.5 and 7~K, at zero field and in the in-plane
field of 6.6~T, with residuals below $2\times10^{-4}$. Because the Zeeman term $(h/2)\sigma_x$ of the in-plane field couples the two
spin species, both species share the same periodic or antiperiodic boundaries.
In a second treatment we add a Hartree term $Un_\uparrow n_\downarrow$ with $U=2$--$3t$ and solve it self-consistently. With the
multiplier term included in the free energy, the constraint for each spin and the total constraint give the same saddle, and a state
with aligned vacancy moments lies 0.02--$0.05t$ per vacancy above that saddle.

\paragraph*{Vacancy saddle points.} The way the constraint is imposed decides what a vacancy does to the gap. With a single chemical
potential the vacancy binds no level in the gap, so the missing spinon empties a state of the lower band and the Fermi level leaves
the gap. With the constraint imposed for each spin separately, each vacancy carries a half-filled level that the constraint pins to
the Fermi level.
The physical constraint fixes only $n_\uparrow+n_\downarrow=1$, and the constraint for each spin is a spin-symmetric choice of saddle
point. Relaxing it to the total constraint and allowing the two spin species to differ changes nothing, because with a
spin-independent multiplier the down spins are the complex conjugates of the up spins. The half-filled vacancy level therefore
remains under the total constraint as well.

\paragraph*{NMR observables.} We compute the two quantities that NMR measures, the oxygen shift and the relaxation rate. For the
shift we convert the spin susceptibility per spinon into emu per mole of Cu with $g_{ab}=2.124$ and use $K=A(\chi_a+\chi_b)$ with
$A=6.9$~(emu/mol\,Cu)$^{-1}$ of Khuntia \textit{et al.}~\cite{Khuntia2020}. Here $\chi$ is the in-plane spin susceptibility for the
field in the plane, including its Van Vleck part.
For the relaxation of an oxygen bonded to Cu sites $c$ and $d$ we use
$1/T_1\propto\int dE\,f(1-f)\sum_{\alpha=y,z}\tfrac12\sum_{c',d'\in\{c,d\}}|\rho^\alpha_{c'd'}(E)|^2$, where $\rho^\alpha$ are the
spin-resolved local spectral functions. The formula keeps the interference of the two Cu sites and the transverse channels
$\alpha=y,z$. We take the limit of vanishing nuclear frequency and a Gaussian broadening of 0.0015--$0.012t$.
The exponents are stable under the broadening, whereas the absolute rate at low temperature scales roughly as its inverse, so we
compare only the exponents with the measurements.

\paragraph*{Topology and momentum grids.} Disorder may fill the gap while the spin Hall topology survives, so we also characterize
the topology. We use the local Chern marker of one spin species~\cite{BiancoResta2011}, averaged over all sites of the torus, with
the commutators of the ground-state projector and the position taken in the minimum image. As a second measure we use the Bott
index~\cite{LoringHastings2010}.
The finite torus also affects the NMR runs, because its momentum grid contains the Dirac points only for some sizes and boundaries.
They lie on the grid for periodic boundaries with $L$ a multiple of 4 and for antiperiodic boundaries in both directions at $L=18$.
The $L=36$ runs and some of the others meet this condition. The main-line shifts of the $L=36$ runs lie within the range of the
others, so whether the grid contains the Dirac points does not change the shifts beyond that range.

\section{Conformal mean field and the monopole amplitude}
\label{app:cmf}

\paragraph*{Interlayer instability.} The ordering temperature of Eq.~\eqref{eq:Tperp} follows from a mean-field treatment of the
monopole coupling between planes. Following Luo, Seifert and Balents~\cite{Luo2022}, we couple mean fields $\phi_n$ to the monopoles
of plane $n$. The free energy of the stack is then bounded by the variational free energy
$F_{\rm var}=F_{\rm mf}+\langle S-S_{\rm mf}\rangle_{\rm mf}$, whose stationarity gives
$\phi_n=-\lambda(\langle\Phi_{n+1}\rangle+\langle\Phi_{n-1}\rangle)$.
At linear order $\langle\Phi_n\rangle=\Pi(T)\phi_n$, with $\Pi(T)=A_\Phi(v/a)^{-1}(Ta/v)^{2\Delta_\Phi-3}$, so in Fourier space
$F=\sum_k\Pi|\phi_k|^2(1+2\lambda\Pi\cos k)$. The stack becomes unstable at $2|\lambda|\Pi=1$, with $k=\pi$ for $\lambda>0$. In the
bilayer limit this instability gives the antiparallel alignment that Luo \textit{et al.}~\cite{Luo2022} find for positive tunneling.
With the dimensionless coupling $\tilde\lambda=\lambda/(v/a)$ and $\lambda=c_\Phi^2\lambda_{\rm cell}/A_{\rm cell}$, the instability
condition becomes $T_\perp=(v/a)(2A_\Phi\tilde\lambda)^{1/(3-2\Delta_\Phi)}$, which is Eq.~\eqref{eq:Tperp}. At equal $\eta_\perp$ and
the large-$N_f$ value $\Delta_\Phi=1.02$, the ordering temperatures of YCOB, herbertsmithite and Zn-barlowite stand in the ratio
$0.19:1:3.4$, for the central $\lambda_{\rm cell}$ of YCOB and Zn-barlowite and $|\lambda_{\rm cell}|=11$~K for herbertsmithite. In
the local strong-coupling form of Luo \textit{et al.} the coupling sets an ordered moment, which scales as
$\lambda^{\Delta_\Phi/(3-2\Delta_\Phi)}$.
Section~\ref{sec:stack} also quotes ordering temperatures at the lattice Monte Carlo estimate $\Delta_\Phi=1.26(8)$ of
Sec.~\ref{sec:theory}. That estimate combines the difference $\Delta_\Phi(4)/4-\Delta_\Phi(12)/12=0.053(6)$ with
$\Delta_\Phi(12)/12=0.261(19)$, computed for 4 and 12 flavors of two-component fermions~\cite{KarthikNarayanan2019}, so that
$\Delta_\Phi(4)=4(0.261+0.053)\simeq1.26$.

\paragraph*{Amplitude $A_\Phi$.} The exponent of $\Pi(T)$ follows from scale invariance, but the amplitude $A_\Phi$ depends on the
thermal correlator of the interacting theory, which is not known. We estimate it as Luo \textit{et al.}~\cite{Luo2022} do, by
integrating the zero-temperature correlator $|x|^{-2\Delta_\Phi}$ over a ball of radius $R=\alpha v/T$, which gives
$A_\Phi=4\pi\alpha^{3-2\Delta_\Phi}/(3-2\Delta_\Phi)$. The radius stands in for the thermal regularization of the correlator, so the
choice of $\alpha$ sets the uncertainty of the amplitude. The two choices $\alpha=1$ and $\alpha=1/2\pi$ give
$(2A_\Phi)^{1/(3-2\Delta_\Phi)}\simeq30$ and 5 for $\Delta_\Phi=1.02$, and these two values bound the range quoted in
Sec.~\ref{sec:stack}.

\paragraph*{Thresholds for other amplitudes.} The thresholds of Sec.~\ref{sec:stack} use $c_\Phi^2=2\times10^{-3}$, the largest of the
illustrative amplitudes, and here we vary the amplitude and the monopole dimension. For $c_\Phi^2=2\times10^{-3}$ every threshold
between the bootstrap bound and $\Delta_\Phi=1.4$ lies below its value at 1.02.
A lattice-scale amplitude $c_\Phi^2\sim10^{-2}$ raises $\eta_\perp$ and $T_\perp$ about fivefold at $\Delta_\Phi=1.02$. The thresholds
$D_z/J$ below which $T_\perp>T_m$ rise about thirteenfold, to roughly $8\times10^{-3}$, $2\times10^{-2}$ and 0.1 for YCOB,
herbertsmithite and Zn-barlowite. In Zn-barlowite, however, $T_\perp$ then reaches half of $v/a$. At $\Delta_\Phi=1.26$ the same
amplitude gives about $10^{-3}$ and $10^{-2}$ for YCOB and herbertsmithite, while in Zn-barlowite $T_\perp$ approaches $v/a$ and
Eq.~\eqref{eq:Tperp} no longer applies.
With $c_\Phi^2\sim10^{-2}$, every threshold between the bootstrap bound and $\Delta_\Phi=1.4$ still lies below its value at 1.02
wherever the conformal treatment applies. The two exceptions are Zn-barlowite at the bootstrap bound and herbertsmithite at 1.4,
whose thresholds exceed their values at 1.02 by 9\% and 60\%.

\paragraph*{Coupling to a mass.} The QSH mass selects the helicity of the interlayer order (Sec.~\ref{sec:stack}) through its
coupling to the monopoles, which is governed by the three-point function $\langle\Phi_a\Phi_b^\dagger N_B^z\rangle$. The three-point
function admits a single SU(4) structure, proportional to the generator $\sigma^z$ in the six-dimensional representation. That
generator rotates $(\Phi_4,\Phi_5)$ and annihilates $\Phi_6$ and $\Phi_{1,2,3}$. In the helicity basis
$\Phi_\pm=(\Phi_4\mp\ii\Phi_5)/\sqrt2$ it is therefore diagonal, with opposite signs on the two helicities, so the mass lowers one
helicity and raises the other. The composites defined by Song \textit{et al.}~\cite{Song2019} transform like the corresponding
masses under all lattice operations and time reversal, so no symmetry forces the coefficient of this structure to vanish.

\paragraph*{Monopole amplitude.} The prefactor $\eta_\perp$ contains the monopole amplitude $c_\Phi$ (Sec.~\ref{sec:stack}), which
we estimate from the Gutzwiller-projected $[0,\pi]$ state. We study that state on $L\times L$ tori with $L=6$--12 and a boundary
twist that produces a closed shell, and at $L=12$ its energy per site is $-0.42865\,J$. We write
$\mathbf{S}_i=c_\Phi(e^{\ii\theta_i}\bm\Phi+\mathrm{h.c.})$, with $\langle\Phi_a(x)\Phi_b^\dagger(0)\rangle=\delta_{ab}|x|^{-2\Delta_\Phi}$,
so the correlation $C(r)=\langle\mathbf{S}_i\cdot\mathbf{S}_j\rangle/\cos(\theta_i-\theta_j)$ takes the form
$C(r)=6c_\Phi^2r^{-2\Delta_\Phi}$.
In the projected state $C(r)$ decays approximately as $r^{-4}$ out to four lattice constants. Table~\ref{tab:cphi} lists the
estimates of $c_\Phi^2$ that tail fits to this decay give, together with those from the neural-network state~\cite{Sun2026}. If
$\Delta_\Phi\simeq1.5$, as the neural-network state suggests, a tail $r^{-3}$ is harder to separate from the $r^{-4}$ decay, and the
estimate from the size dependence of the structure factor is weaker.
Even then, the spatial structure of the correlations differs from that of a monopole tail. Along straight lines of the kagome
lattice the correlations remain positive and exceed those of the unprojected state at four to six lattice constants, whereas off
these lines they are smaller and can change sign.
Setting the correlation at $r=a$ equal to the monopole form therefore gives only a lattice-scale estimate, $c_\Phi^2\simeq5\times10^{-3}$
for the projected state and about $10^{-2}$ for the neural-network state. These values set the lattice-scale amplitude
$c_\Phi^2\sim10^{-2}$ used for the thresholds above.

\begin{table}[t]
\caption{The table lists the estimates of the squared monopole amplitude $c_\Phi^2$ from the correlations of the projected $[0,\pi]$
state and of the neural-network state~\cite{Sun2026}. The tail fits to the projected state use $\Delta_\Phi=1.02$, and with $\Delta_\Phi=1.26$ they give about twice these values.}
\label{tab:cphi}
\begin{ruledtabular}
\footnotesize
\begin{tabular}{p{5.0cm}p{2.5cm}}
\appcell Estimate & \appcell $c_\Phi^2$\\
\hline
\appcell Tail fits from four lattice constants, depending on the sizes included & \appcell $(0.7$--$1.3)\times10^{-4}$\\
\appcell Tail fits as the shortest distance included moves from five to two lattice constants & \appcell $0.3\times10^{-4}$ to $6.5\times10^{-4}$\\
\appcell Size dependence of the $q=0$ structure factor, $L=6$--12 & \appcell $(5$--$9)\times10^{-4}$\\
\appcell Correlation at $r=a$, projected state & \appcell $\simeq5\times10^{-3}$\\
\appcell Correlation at $r=a$, neural-network state & \appcell about $1\times10^{-2}$\\
\appcell Neural-network state at four to five lattice constants on a 300-site torus, $2\Delta_\Phi\simeq2$ & \appcell $\simeq2\times10^{-3}$\\
\appcell The same, with the decay exponent near 3 found there & \appcell about $10^{-2}$\\
\end{tabular}
\end{ruledtabular}
\end{table}

\paragraph*{VBS monopoles.} The competition between the random VBS field and the random masses depends on the lattice amplitude of
the VBS monopole (Sec.~\ref{sec:disorder}), and the same wave function constrains it. A bond modulation $\delta J_b$ couples to
$D_b=c_V(n_b\Phi_V+\mathrm{h.c.})$, where $n_b=\pm1$ is the four-bond pattern of a VBS monopole at an $M$ point. We project the
bond--bond correlations onto the six bond patterns at each $M$ point and remove the $q=0$ and other-$M$ contributions with a local
filter.
The bond correlations of the projected state exceed the unprojected ones by factors of two to seven, but the excess is confined to
the first few neighbor shells. At $L=10$ and 12 we therefore resolve no $r^{-2\Delta_\Phi}$ tail in any channel. For
$\Delta_\Phi=1.02$ the fits give $c_V^2$ of order $3\times10^{-4}$ or less, with the same dependence on the fit window as for
$c_\Phi$.

\paragraph*{Br NMR.} Bromine NMR finds no order in YCOB (Sec.~\ref{sec:dismat}), but it may be blind to the interlayer
order of Sec.~\ref{sec:stack}. No Cu site lies on the threefold axis of either Br site of YCOB, so every shell of Cu neighbors that
the site symmetry relates contains the three kagome sublattices equally. The three sublattice moments of the $q=0$ pattern sum to
zero, so the isotropic transferred hyperfine field cancels for both chiralities and for any stacking of the planes. Only
anisotropic transferred and dipolar fields, which we do not compute, can make Br NMR sensitive to this order. Through the isotropic
coupling, therefore, the absence of order in Br NMR does not exclude it.

\section{Neutron data and model calculations}
\label{app:ins}

This appendix gives the extraction of the six-point intensities from the two neutron data sets and their computation for the models.

\paragraph*{Data.} We analyze the constant-energy maps of Zeng \textit{et al.}~\cite{Zeng2024} (0.3~K, 0.2 and 0.5~meV) from the
source data, with the pixel conversion of Table~\ref{tab:cells}. Each peak is either integrated over a disc with a local background
or fitted with a two-dimensional peak shape, elongated tangentially by the mosaic of the co-aligned crystals. In both cases we
divide the result by $\langle j_0\rangle^2$, the squared spherical form factor of Cu$^{2+}$, with the tabulated
coefficients~\cite{BrownFF}.
The maps call for the elongated shape. Local fits reproduce them only with widths that differ along and across $\mathbf{Q}$, and the
tangential width grows with $|\mathbf{Q}|$ for every peak, as a mosaic spread would produce. Isotropic Gaussians describe the maps
less well and lower the ratio $R$ of Sec.~\ref{sec:ins} by about three counting standard deviations.

\paragraph*{Partly covered peaks.} The centers of the two off-axis peaks at $K=1/3$ lie just outside the measured region, so in the 0.2~meV map only
about a third of each peak is covered. For these peaks we fix the widths to those of the fully covered peak at the same
$|\mathbf{Q}|$. Our preferred estimate of $R$ uses only the two fully covered off-axis peaks. They represent both off-axis classes,
so leaving out the partly covered peaks loses neither class.

\paragraph*{Analysis variants.} To separate counting noise from the analysis choices, we evaluate $R$ and $Z$ (Sec.~\ref{sec:ins})
for every combination of the choices in Table~\ref{tab:variants}, together with the published intensities, 438 variants in all. The
range of $R$ quoted in Sec.~\ref{sec:ins} covers the variation between these choices.
Counting errors follow Poisson statistics. We obtain the counting covariance of each variant by linear propagation of the pixel
errors, by a Poisson bootstrap or from the inverse Fisher matrix, and the correlation of $R$ and $Z$ lies between $-0.6$ and $+0.3$.
Fits with separate widths for each peak give the same ranges at 0.2~meV.
Before the corrections described below, two-dimensional fits with mosaic-broadened peaks give $R=0.88\pm0.08$ at 0.2~meV, and disc
integration with isotropic peaks gives $R=0.92$. Between analysis choices these two estimators span 0.80--1.01. At 0.5~meV the same
analyses give $R=0.87$--0.99, or down to 0.73 if the peaks are taken as Lorentzians.

\begin{table}[t]
\caption{The table lists the analysis choices that combine into the 438 variants of the six-point ratios of YCOB.}
\label{tab:variants}
\begin{ruledtabular}
\footnotesize
\begin{tabular}{p{2.3cm}p{5.2cm}}
\appcell Choice & \appcell Options\\
\hline
\appcell Disc integration & \appcell radius 0.05--0.08~\AA$^{-1}$ and background annulus\\
\appcell Detector gap & \appcell omitted with rescaling by the covered area, or interpolated\\
\appcell Local fits & \appcell Gaussian or Lorentzian peaks in windows of 0.15--0.2~\AA$^{-1}$\\
\appcell Global Poisson fits & \appcell mosaic or shared widths, background polynomials of order 0--2\\
\appcell Fall-off correction & \appcell none, a power law, or an exponential fixed by the radial pair\\
\appcell Energy & \appcell 0.2 or 0.5~meV\\
\end{tabular}
\end{ruledtabular}
\end{table}

\paragraph*{Corrections.} Three corrections act on the extracted intensities. A detector gap runs through the center of $(2/3,0)$,
and interpolating across it raises $R$ by 0.05--0.09 compared with rescaling by the covered area. The out-of-plane momentum is not
recorded, but the energy dependence of the coverage edges and detector gaps fixes the orientation of the sample and places the
peaks at $L\simeq-0.3$ to $-0.5$ at 0.2~meV. Evaluating the form factor at this total momentum changes $R$ by less than 0.1\% and
$Z$ by about 1\%, so this correction is negligible.
The third correction is an additional fall-off with $|\mathbf{Q}|$. The radial pair $(2/3,0)$, $(4/3,0)$, which symmetry requires
to be equal, falls off beyond the form factor as $|\mathbf{Q}|^{-\alpha}$, with $\alpha\simeq0.4$--1 depending on the peak model.
The symmetry partners of the two fully covered off-axis peaks lie at the edge of the map, so the off-axis sector cannot test this
symmetry on its own, and we take the fall-off from the radial pair. Because the radial and off-axis peaks have nearly the same mean
$|\mathbf{Q}|$, correcting for it lowers $R$ by only 0.03--0.1.

\paragraph*{Distances from the models.} With counting errors alone, and with $R$ and $Z$ taken jointly, the individual analyses lie
1.7 to 12 standard deviations from the point $R=0.67$ of classical Y-kapellasite order, with a median of 6. In $R$ alone the median
distance from this order is 4. For the low-energy weight of the 27-site cluster of the Y-kapellasite model at $J_{\rm hex}/J=1.15$,
the median joint distance is 4, of which 1 comes from $R$. For nearest-neighbor dimer coverings it is 11.

\paragraph*{Energy dependence.} We follow the intensity, height and width of the peaks with energy in two independent analyses of
the source data, one with local backgrounds and one with Poisson fits of the cuts along $[H,0]$. Each quantity depends on the
assumed line shape. The Gaussian shape has the lower deviance, although the data do not settle the line shape, so we quote results
for sums without a line shape, Gaussians and Lorentzians.
Between 0.10 and 0.60~meV the intensity of the two radial peaks integrated along $H$ grows with an exponent of $0.22\pm0.08$ when it
is summed without a line shape, $0.20\pm0.07$ for Gaussian peaks and $0.36\pm0.08$ for Lorentzian peaks. Integrated over the plane,
the intensity of the peaks at 0.5~meV is 1.25--1.43 times that at 0.2~meV for discs, 1.46--1.61 times for two-dimensional Gaussians
and 1.81--2.35 times for Lorentzian-type shapes, and these ratios give the exponents of Sec.~\ref{sec:ins}.
For Gaussian peaks the height falls with energy, with an exponent of $-0.33\pm0.09$ at $(2/3,0)$. The full width at half maximum
grows with a slope of $0.148\pm0.017$~\AA$^{-1}$\,meV$^{-1}$ from an intercept of $0.038\pm0.005$~\AA$^{-1}$ for Gaussian peaks, and
with a slope of 0.161--0.182~\AA$^{-1}$\,meV$^{-1}$ from an intercept of 0.003--0.016~\AA$^{-1}$ for Lorentzian peaks. At $\Gamma'$
the intensity exceeds the level at the $M$ points by 5.4--6.5\% of the peak height, four to five standard deviations, and by
2.8--9.7\% with reference regions farther from the peaks.
The exponents describe growth inside fixed apertures. Turning them into scaling dimensions would require a forward model of the
detector mask, apertures and energy resolution for each theory.

\paragraph*{Cone velocity.} The velocity follows from the width of line cuts, and the relation between the two depends on the line
shape. For the two-spinon continuum of free Dirac spinons the full width of a cut through the center of the cone is
$\sqrt3\,\omega/\hbar v$, and for a uniformly filled cone or a ring it is $2\omega/\hbar v$. The measured cuts integrate over a strip
of $\pm0.047$~\AA$^{-1}$ across the cone, which lowers these factors, and for the free Dirac shape a Lorentzian fit returns 0.79--0.86 of the width.
We therefore fit the cuts through $(2/3,0)$ and $(4/3,0)$ at energies from 0.1 to 0.6~meV with each shape, including the strip, the
mosaic and the energy window. The fits need an energy-independent width of 0.06~\AA$^{-1}$, three times the stated momentum
resolution. They give the velocities of Sec.~\ref{sec:ins} and describe the data equally well for the filled cone and the ring.
The velocities also fix the quadratic specific heat of each kind of excitation (Sec.~\ref{sec:ins}). For one linear boson branch we
use $C/A=(3\zeta(3)/\pi)\,k_B(k_BT/\hbar c)^2$ per area $A$, for one two-component Dirac cone 3/2 of this value, and the area
$\sqrt3a^2/6$ per Cu.

\begin{table*}[t]
\caption{The table lists the model calculations compared with the neutron data, with the method and the system size of each.}
\label{tab:models}
\begin{ruledtabular}
\footnotesize
\begin{tabular}{p{3.2cm}p{8.8cm}p{4.4cm}}
\appcell Model & \appcell Method & \appcell System\\
\hline
\appcell Y-kapellasite, classical order & \appcell minimization, with linear spin-wave weights integrated over 0.1--1~meV & \appcell clusters of up to 243 sites\\
\appcell Y-kapellasite, short range & \appcell heat-bath and over-relaxation Monte Carlo & \appcell $L=36$ and 48\\
\appcell Random alternating hexagons & \appcell Monte Carlo, with parallel tempering, and the self-consistent Gaussian
approximation with site-dependent Lagrange multipliers & \appcell $L=36$ and 48, parallel tempering on $L=12$, Gaussian approximation on
$L=24$ and 36\\
\appcell Valence-bond states & \appcell nearest-neighbor dimer coverings with and without triplon hopping, and local cluster states & \appcell cells with up to
54 sites, clusters up to 12 sites\\
\appcell Y-kapellasite, Schwinger bosons & \appcell decoupling of Sachdev~\cite{Sachdev1992}, dynamical structure factor from the two-spinon
Bogoliubov spectrum & \appcell nine-site cell\\
\appcell Spin-1/2 clusters & \appcell exact diagonalization with and without translation symmetry, dynamical structure factors by continued fractions
from every state of the ground manifold & \appcell 27 sites, $S^z=1/2$ sector of dimension $2.0\times10^7$\\
\appcell Projected $[0,\pi]$ DSL & \appcell variational Monte Carlo in the basis of projected particle--hole excitations & \appcell $6\times6$ torus, 108 sites\\
\appcell Spinons with hexagon disorder & \appcell free-spinon dynamical structure factor of mean-field states with modulated hoppings & \appcell tori of $18\times18$ and $24\times24$ cells\\
\appcell Y-kapellasite, low-energy weight & \appcell matrix elements inside the ground-state manifold, two codes & \appcell 27 sites\\
\appcell Y-kapellasite, thermodynamics & \appcell finite-temperature Lanczos method, high-temperature series to fifth order, lowest energy of every spin sector & \appcell 18 and 27 sites\\
\appcell Y-kapellasite with defects & \appcell classical spin dynamics and real-space spin waves of relaxed configurations & \appcell nearly ordered and random patterns\\
\appcell Y-kapellasite, classical thermodynamics & \appcell heat-bath and over-relaxation Monte Carlo with a field along c & \appcell $9L^2$ sites, $L\le36$\\
\end{tabular}
\end{ruledtabular}
\end{table*}

\paragraph*{$R\bar3$ map.} The second neutron data set is a map of a deuterated $R\bar3$ lutetium crystal~\cite{LiPrivate}, whose
hexagons order and whose low-energy weight, like that of YCOB, lies on the six momenta of the $3\times3$ superstructure. The map was
measured at 0.3~K with $E_i=5$~meV, integrated over 0.3--0.5~meV and over $L$, and smoothed. The map is given in the $R\bar3$ cell
(Table~\ref{tab:cells}), and the lengths of its two axes give $a=6.615$~\AA, which matches $a_R/\sqrt3$ of the $R\bar3$ lutetium
compound~\cite{Li2025CPL}. We analyze all symmetry copies of the six peaks and of $(1/3,0)$ by disc integration and by local and
global fits with shared, class-resolved and peak-resolved widths.

Stripes and smoothing set how we take intensities and errors. Narrow stripes of excess intensity run along the vertical axis of the
map, two of them under off-axis peaks. Left untreated they lower $R$ by 6--19\% in test maps built with a known $R$, so we model or
mask them. Because the map is smoothed, we take the errors from the scatter of discs at empty positions, which is 4--6 times the
errors supplied with the map.

The intensity also varies across the map. After division by $\langle j_0\rangle^2$ it still falls with $|\mathbf{Q}|$, with
$(4/3,0)/(2/3,0)=0.34$--0.60 where symmetry requires 1. The fall-off does not depend on the out-of-plane momentum $L$, and it changes
$R$ by a few percent because the radial and off-axis peaks bracket each other in $|\mathbf{Q}|$. The overall level of the map drops by
a factor of 2--3 near the map coordinate $x\simeq1.5$ for $|y|\lesssim0.5$, and by less at larger $|y|$. The map also shows weak,
broad intensity at $\Gamma'=(1,0)$, 0.1--0.36 of the six-point mean depending on the analysis, but it covers only one copy of
$\Gamma'$. At $M$ and $\Gamma$ it shows no such intensity.

The off-axis peaks are 10--40\% broader tangentially than the radial peaks, a broadening that neither the stripes nor the mosaic
produce. The range of $R$ quoted in Sec.~\ref{sec:ins} covers the analyses that treat the broadening as intrinsic and those that
treat it as an artifact.

\paragraph*{Models.} The two fully covered off-axis peaks exclude a single handedness of the Y-kapellasite order. A single
handedness distributes its weight over the three classes of six-point peaks in the ratio $1:0.41:0.22$, and since the two peaks
belong to the first and third classes, it would make them differ by a factor of about 4.5. They differ by about 20\%, even before
the fall-off correction. A classical order must therefore be the equal mixture of the two handednesses, which gives $R=0.67$ for any
orientation of the spin plane, the reference point of the distances above.
Beyond the classical order, we compare the data with the model calculations of Table~\ref{tab:models}, which lists the method and
the system size of each. We study random alternating hexagons with fractions $p=0.5$--1, alternations $\delta=0.3$--1 and
temperatures down to $0.005\,J$, as well as positions of the uniform hexagons correlated over a few lattice spacings. In these states
the maximum of the structure factor lies at $\Gamma'$, with 1.8--37 times the six-point mean, whereas the maps show at most weak
intensity there.

Among valence-bond states we enumerate nearest-neighbor dimer coverings, with and without triplon hopping, and local cluster states of
the Y-kapellasite pattern, namely singlets on the strong bonds, resonating uniform hexagons, Cu1--Cu2--Cu1 trimers and larger
clusters. The closest to the data is a crystal of nine-site clusters that tiles the $3\times3$ cell. Its lowest excitation gives $R=0.94$,
but also $Z=0.20$ and weight at $M$. Moreover, its energy ranking rests on an expansion that is not controlled, because the couplings between clusters exceed
the cluster gap, and the free spin-1/2 of each cluster would put low-energy weight at $\Gamma'$, where the data show only a weak excess.

For the Schwinger-boson calculations we use the decoupling of Sachdev~\cite{Sachdev1992}, with singlet pairing fields on all
inequivalent bonds of the nine-site cell and one Lagrange multiplier per sublattice. For the Y-kapellasite model the lowest state carries pairing flux $\pi$ on the uniform hexagon and zero on the alternating hexagons,
and the critical boson density is $\kappa_c=0.69$ for the first-principles couplings. At the onset of order the ratio of Cu2 to Cu1 moments is
0.78, 1.06 and 1.24 for $J_{\rm hex}/J=0.70$, 1.0 and 1.15. With $J=56$~K, we compute the dynamical structure factor from the
two-spinon Bogoliubov spectrum with full matrix elements for $J'=0.2J$, $J_{\rm hex}/J=0.87$, 1.0 and 1.15, and two-spinon thresholds
of 0.02--0.2~meV just below $\kappa_c$. To compare with the data, we convolve the maps with a momentum resolution of
0.02~\AA$^{-1}$ and the mosaic of the data, average them over the two handednesses, multiply them by the squared Cu$^{2+}$ form factor and analyze them with
the windows and integration regions used for the data. Just below $\kappa_c$ the six-point intensity grows as $\omega^{0.9}$ to $\omega^{1.7}$. Adding a condensate above $\kappa_c$
flattens this growth, but it opens a dip at the peak center and adds Bragg weight at the six points.

On the ordered side the critical density falls from $\kappa_c=0.70$ at $J_{\rm hex}/J=0.6$ to 0.50 at 1.5. Between 0.2 and
0.5~meV the six-point intensity at $J_{\rm hex}/J=1.15$ grows with exponents of 0.72, 0.47, 0.34 and 0.20 at
$\kappa-\kappa_c=0.01$, 0.03, 0.05 and 0.10, and of 0.05 at $\kappa=1$, where the ordered moments are 0.20--0.21 on Cu1 and
0.24--0.26 on Cu2, in units in which the full moment is 1/2. The same theory describes the measured peak widths if the exchange and a correlation length are adjusted. For $J'/J=0.2$,
$J_{\rm hex}/J=1.25$, $J=41.4$~K and a correlation length of 60~\AA, the full widths along $H$ between 0.12 and 0.5~meV are 0.039,
0.047, 0.062, 0.083 and 0.109 reciprocal-lattice units, against the measured 0.038, 0.047, 0.064, 0.079 and 0.101. At
$J_{\rm hex}/J=1.40$ the fit gives $J=41.8$~K. The fitted exchange lies below the 65--69~K of the susceptibility because the mean
field overestimates the velocity, and the correlation length is an input, to be compared with the 83~\AA\ that Zeng
\textit{et al.} obtain from the energy-integrated peak \cite{Zeng2024}. For the uniform kagome antiferromagnet the same
decoupling gives $\kappa_c\simeq0.5$. At $\kappa=1$ the boson velocity
exceeds the linear spin-wave velocities at the same couplings by factors of 1.45 and 1.93, and in the limit of large $\kappa$ by
1.23 and 1.65. Two independent codes agree to three digits on the critical densities, the moments and the ratios $R$ and $Z$.
The exponents and the widths come from one code.

\paragraph*{Spinons with hexagon disorder.} We compute the free-spinon dynamical structure factor of mean-field states on tori of
$18\times18$ cells, with hoppings modulated by the arrangement of the hexagons. We compare the weight in the window 0.1--$0.3\,t$,
which corresponds to 0.11--0.32~meV at mean field and to 0.19--0.58~meV with the projected bandwidth. The 152 parameter sets fall
into four families: (i) random alternating hexagons with fractions 0.3--0.9 and alternations 0.1--0.9, (ii) alternating hexagons on
the $\sqrt3\times\sqrt3$ positions with random orientation, (iii) 32 orientation patterns with the $3\times3$ period at $\delta=0.3$
and 0.7, and (iv) the Y-kapellasite exchange pattern, with flux $\pi$ through every hexagon or with zero flux through the uniform
ones. We measure the sharpness of a peak by the ratio of its intensity to that of its surroundings.

In families (i) and (ii) this ratio is at most 1.13 at the six points, and their exponents run from 0.5 upward, with 30 of the 40
sets above 1.1. In family (iii) the pattern closest to the data has a ratio of 0.6 and more weight at $K$ than at the six points.
The largest ratio, 1.85, belongs to a pattern with $R=0.013$, whose weight sits on the off-axis points alone.

The Y-kapellasite pattern with flux $\pi$ keeps its weight at $M$. For $J_{\rm hex}:J:J'=1.15:1:0.18$ and $1.3:1:0.18$, on tori of
$12\times12$ and $24\times24$ cells, it keeps the density of states of the Dirac nodes. Its continuum, taken where the cumulative
weight reaches $10^{-3}$, begins at 0.057--$0.122\,t$ at $(1/3,0)$. At the six points it begins, on the $24\times24$ torus, at 0.29--$0.55\,t$ when the two
alternating hexagons of the cell have the same handedness, as inversion requires, and at 0.17--$0.23\,t$ when they have opposite
handedness. Two independent codes give the thresholds at $(1/3,0)$. Between 0.19 and $0.47\,t$ the six-point ratios are $R=2.2$--3.2 and
$Z=0.5$--1.3, and $M$ and $\Gamma'$ carry 0.6--1.3 times the radial weight.

With zero flux through the uniform hexagons the weight vanishes at $\Gamma'$ and $K$, and for $J'=J$ and $J_{\rm hex}/J=1.15$ the
state gives $R=0.93$, $Z=0.10$ and an exponent of 0.12. It forms no peaks, however, with a ratio of 0.9--1.0 on tori of
$24\times24$ cells with twist averaging, and it has electron and hole pockets. The pockets leave a finite density of states,
0.15--0.17 per site, spin and $t$ for $J'/J=0.2$. That density gives the linear specific heat of Sec.~\ref{sec:ins},
$\gamma=(2\pi^2/3)N_Ak_B\,g/t$ per mole of Cu with $g$ this density of states, for hoppings of 12.4--22.4~K.

\paragraph*{Low-energy weight of the 27-site cluster.} The 27-site cluster of the Y-kapellasite model supplies the low-energy weight
that we compare with the neutron data. Its lowest level is twofold in the sector $S^z=1/2$, and its two states carry the momenta of
the zone corners of the $\sqrt3\times\sqrt3$ cell and have $S=1/2$. The next level, the $S=3/2$ member of the tower of states, lies
at 0.30--0.33\,$J$ for $J_{\rm hex}/J=1.0$--1.3.
We define the low-energy weight at $\mathbf{Q}$ as the sum of the squared matrix elements of
$S^z_{\mathbf{Q}}=N^{-1/2}\sum_je^{i\mathbf{Q}\cdot\mathbf{r}_j}S^z_j$ between the four states of this manifold, averaged over the
initial state. Two independent codes give the same weights to three digits.
Along $J_{\rm hex}/J=1.15$ the first-zone ratio is $Z=0.038$, 0.047, 0.065, 0.094 and 0.118 for $J'/J=0.18$, 0, $-0.4$, $-1.0$ and
$-1.5$, while $R$ stays at 0.89--0.94. The Cu1 sites contribute no amplitude at the radial points for any coupling. The
site-resolved amplitudes between the two momenta give Cu1 moments of 0.83 times the Cu2 moments at $J'/J=0.18$, at $157^\circ$ from
the Cu2 moment on the $J$ bond and at $37^\circ$ from that on the $J'$ bond.

\paragraph*{Moment texture.} The coefficients of Eq.~\eqref{eq:texture} follow from the classical ground state, in which all
uniform hexagons carry the same angle $\theta$. The energy per site is
$\tfrac23\min_\theta[\tfrac12(J+J')\cos\theta+\tfrac{\sqrt3}{2}(J-J')\sin\theta+J_{\rm hex}\cos2\theta]$, and the coefficients are
$\alpha=-\cos\theta-\sin\theta/\sqrt3$ and $\beta=\cos\theta-\sin\theta/\sqrt3$. For any texture of this form the Cu1 amplitude is
proportional to $(\beta-\alpha)[\cos\pi H+\cos\pi K+\cos\pi(H+K)]$, which vanishes at the radial points.
For $J'/J=0.2$ the classical values are $(\alpha,\beta)=(0.76,0.37)$, $(0.71,0.43)$, $(0.69,0.46)$ and $(0.66,0.49)$ at
$J_{\rm hex}/J=0.59$, 0.87, 1.15 and 1.5. In the opposite limit of weak uniform hexagons, an isolated trimer in its doublet state,
with $(\alpha,\beta)=(2,0)$, gives $R=0.20$ and $Z=1$, so that regime fails on both ratios.
For Cu2 moments 1.17 times the Cu1 moments, a Dzyaloshinskii--Moriya component along c of $0.1\,J$ on any class of bonds changes the
mean Cu1 direction by less than $0.2^\circ$ and leaves $Z$ at 0.043--0.046, against 0.043 without it. The texture is therefore
insensitive to DM interactions of this size.

\paragraph*{Spin waves and pattern defects.} Linear spin waves about the classical state have three Goldstone branches, two
polarized out of the spin plane and one within it. For $J=95$~K and $J'/J=0.18$ the cone velocity is 12.3, 12.9 and
13.5~meV\,\AA\ at $J_{\rm hex}/J=0.87$, 1.0 and 1.15. It scales with $J$, so at the exchange scale of the susceptibility, $J=72$~K
for $J_{\rm hex}/J=1.15$, it is 10.2~meV\,\AA. The zero-point reduction of the moments is 0.61 on Cu1 and 0.70 on Cu2 at
$J_{\rm hex}/J=0.59$, 0.52 and 0.50 at 0.87, and 0.49 and 0.41 at 1.15. For $J_{\rm hex}/J$ above 0.8 the reduction is thus larger
on Cu1, as on the cluster, but it approaches or exceeds the spin length on at least one site, so at this order the theory gives no
reliable moment.

For patterns with defects we relax classical configurations, compute their spin waves in real space and compare with the classical
equations of motion. In a nearly ordered pattern with 30--36\% uniform hexagons and unit moments, the six peaks keep $R=0.67$--0.69
and $Z=0.02$--0.05. Their width at 0.5~meV is 0.107--0.130~\AA$^{-1}$, and the diffuse intensity at $\Gamma'$ is 6--9\% of the peak
height. The defects soften the cone by about 27\% and double the number of low-energy modes, which raises the quadratic coefficient
of the specific heat from 0.013--0.016 to 0.028--0.040~J\,mol-Cu$^{-1}$\,K$^{-3}$ at $J=95$~K, a factor of 2.2--2.6. For hexagons
placed at random, by contrast, the intensity at $\Gamma'$ is 1.8--2.6 times that of the six points, far above the weak intensity of
the maps.

\paragraph*{Exchange scale.} We fix the exchange scale by matching the Curie--Weiss temperature. The uniform susceptibility of the
Y-kapellasite model follows from an 18-site torus and from the high-temperature series, which we carry to fifth order in $J/T$, and
above 120~K the two agree to $10^{-5}$ in $\chi T$. A linear fit of $1/\chi$ between 150 and 300~K returns the $-79$~K of Zeng
\textit{et al.}~\cite{Zeng2022} for $J=80.8$, 76.4, 71.8 and 67.7~K at $J_{\rm hex}/J=0.87$, 1.0, 1.15 and 1.3 with $J'/J=0.18$, and
for $J=74.7$~K at $J_{\rm hex}/J=1.15$ and $J'=0$.
The mean exchange is then 54--56~K, and 55--57~K if the window extends to 350~K. The fitted Curie--Weiss temperature is 1.41--1.48
times the mean exchange, and the fitted Curie constant exceeds the free-spin value by a few percent. For $-58$~K between 120 and
350~K~\cite{Liu2022} the same procedure gives a mean exchange of 43--44~K, and for $-65$ and $-77$~K above 150~K~\cite{Suetsugu2024}
it gives 48 and 54--55~K. The choice of temperature points inside the window moves the fitted exchange by 0.1--0.3~K for evenly
spaced points and by up to 0.7~K for points evenly spaced in $1/T$.

For the magnetization we compute the lowest energy in every sector of total spin on 18 and 27 sites. For $J_{\rm hex}/J=1.15$,
$J=72$~K and $g=2.2$ the step at one third of saturation extends from 46 to 70~T on 27 sites and from 41 to 71~T on 18 sites, about
2.5 times the width of its neighbors on both clusters. The step at one ninth is the first step of the tower of states on 27 sites.
Its lower edge moves from 9 to 15~T between the two clusters, so we draw no conclusion from it.

\paragraph*{Specific heat.} We analyze the specific heat of a hydrogenated, a deuterated and a lutetium crystal in fields up to
9~T~\cite{LiPrivate}. Between 0.3 and 1.0~K the quadratic coefficient is 104~mJ\,mol-Cu$^{-1}$\,K$^{-3}$ for the hydrogenated
crystal, 124 for the deuterated one and 84--89 for the lutetium crystal. Only the deuterated crystal follows a clean quadratic law.
In the same order, the maximum of $C/T$ is 200~mJ\,mol-Cu$^{-1}$\,K$^{-2}$ at 1.61--1.67~K, 176 at 1.57--1.62~K and 237--239 at
1.81--1.91~K, and the entropy at 3~K is 7.1\%, 6.65\% and 7.7\% of $R\ln2$.
In a field the change of $C/T$ keeps a fixed temperature profile, whose amplitude grows linearly above 0.5--1.1~T. At low
temperature $C/T$ gains 3.0~mJ\,mol-Cu$^{-1}$\,K$^{-2}$ per tesla in the hydrogenated crystal, nothing in the deuterated one and
4.5--5.2 in the lutetium crystal, and at 9~T the maximum is lower by 43--70~mJ\,mol-Cu$^{-1}$\,K$^{-2}$. Dirac cones split by the
Zeeman energy would acquire a linear term $\gamma=0.2247\,\alpha B$~K\,T$^{-1}$ for $g=2.2$, with $\alpha$ the zero-field quadratic
coefficient, that is 23--28~mJ\,mol-Cu$^{-1}$\,K$^{-2}$ per tesla, far above the measured gains.
Spin waves with the velocity of the neutron cone, added to any bosonic density of states, do not fit the zero-field curves. A
continuum with a density of states linear in energy up to 10--17~K, holding 0.13--0.26 states per Cu, together with a Gaussian
component centered at 1.5, 1.3 and 1.8~K for the three crystals, describes them to 1.5--1.9\%.

\paragraph*{Classical simulation.} To test whether a classical crossover of the Y-kapellasite pattern accounts for the Gaussian
component of the specific heat, we simulate classical unit spins on that pattern with heat-bath and over-relaxation updates on
$9L^2$ sites up to $L=36$. As benchmarks, the code reproduces the crossover of the triangular Heisenberg antiferromagnet and, at
0.512--0.515\,$J$, the chirality transition of the triangular XY antiferromagnet.
For $J_{\rm hex}/J=1.15$ and $J'/J=0.18$ the specific heat has a rounded maximum at 0.113--0.118\,$J$, 0.20\,$k_B$ above a
background of 1.05\,$k_B$ per spin. At the maximum the density of $Z_2$ vortices rises most steeply and the correlation length is
11--16 lattice constants. The entropy under the maximum is 0.060--0.075\,$k_B$ per spin, 3 to 10 times that of the Gaussian
component of the data, and relative to its position the maximum is 2.4--3.4 times narrower.
A field along c that corresponds to 9~T for $J=60$~K raises the anomaly 3.2-fold and moves it up by 11--13\%, whereas the
measured maximum is lower at 9~T. The classical anomaly is therefore larger and sharper than the measured component and responds to
a field in the opposite sense. An easy-plane anisotropy turns the crossover into an Ising chirality transition at 0.15--0.21\,$J$.

\paragraph*{Polarization.} The polarization of the fluctuations constrains the spin-plane orientation of the ordered
candidate (Sec.~\ref{sec:ins}). For the spin waves of the Y-kapellasite model at $(2/3,0)$ and 0.2~meV, the ratio of in-plane to
out-of-plane fluctuations is 0.17 when the spins lie in the kagome plane, 3.5 when the spin plane contains the $c$ axis and 1.00 for
an isotropic distribution of spin planes. Between these limits the ratio depends on the mean squared $c$ component of the spin-plane
normal, which is 1, 0 and 1/3 in the three cases. The measured ratio of about 1.5~\cite{Han2025} corresponds to a value of
0.20, below the isotropic 1/3, so the spin planes would mostly contain the $c$ axis, far from the in-plane order that $D_z$
favors.

\paragraph*{Projected DSL.} Section~\ref{sec:ins} uses the dynamical structure factor of the projected $[0,\pi]$ state, which we
compute with the variational Monte Carlo method of Li and Yang and of Ferrari and Becca~\cite{LiYang2010,FerrariBecca2018}. At each
momentum the basis consists of the Gutzwiller-projected particle--hole excitations $|q,I\rangle$ of the mean-field state. We estimate
their overlap and Hamiltonian matrices for the nearest-neighbor Heisenberg model on a $6\times6$ torus with boundary conditions that
give a closed shell, and then solve the generalized eigenvalue problem. We sample configurations $x$ from
$P_g(x)=\sum_{\sigma ij}|\langle x|c^\dagger_{i\sigma}c_{j\sigma}|\Phi\rangle|^2$, whose support contains that of every basis
state, reweight each sample by $1/P_g$, and evaluate the Hamiltonian on all connected configurations. Amplitudes on configurations
with a singular Slater matrix follow from its singular-value decomposition.

The sampling distribution matters. Sampling from $|\Psi_0|^2$, as in the original method, drops the configurations on which the
projected ground state vanishes, together with the weight that the excitations carry there. On 12 sites, where both estimators can
be enumerated, these configurations hold 5--11\% of the summed weight $P_g$. Dropping them raises the lowest pole at $(1/2,1/2)$
from $0.250\,J$, with weight 0.089, to $0.528\,J$, with weight 0.009, and at $(1,0)$ from $0.320\,J$ to $0.457\,J$, although both
bases satisfy the equal-time sum rule. On 48 and 108 sites these configurations carry only $10^{-3}$ and $2\times10^{-4}$ of the
norm of the basis states, and the two estimators give the same poles. The restricted estimator, however, has a variance with heavy
tails, which scatters the lowest poles of single chains by more than $0.1\,J$.

With $4\times10^6$ samples in four chains on 108 sites the jackknife errors of the poles are about $0.001\,J$. The overlap matrix
has rank 81 at every momentum, the number of unprojected particle--hole pairs, and the poles do not depend on the truncation of its
small eigenvalues. On 12 sites the method reproduces complete enumeration, on 108 sites it gives $E/N=-0.42876\,J$, and at each
momentum the spectral weights sum to the equal-time structure factor. On 108 sites no momentum has weight below $0.2\,J$. The
strongest low-lying pole lies at $\Gamma'$, at $0.24\,J$, followed by the off-axis six points at 0.25--$0.28\,J$. Because the
radial points carry little weight, the intensity ratios below $0.5\,J$ are $R=0.30$ and $Z=0.03$. The lowest energy at $\Gamma'$ is
$0.32\,J$ on 12 sites, $0.28\,J$ on 48 and $0.24\,J$ on 108, so the gap of the projected state falls with system size and these
tori cannot decide whether the weight at the six points survives at low energy.
\bibliography{arXiv_v1_kagomeDSL}
\end{document}